\documentclass[reprint,prc,onecolumn,preprintnumbers,superscriptaddress,longbibliography]{revtex4-2}

\usepackage{orcidlink}
\usepackage{graphicx}
\usepackage{dcolumn}
\usepackage{bm}
\usepackage{placeins}
\usepackage{braket}
\usepackage{physics}
\usepackage{amssymb}
\usepackage{amsmath}
\usepackage{xcolor,ulem}

\graphicspath{{figures/}}

\begin{document}

\title{Systematic Uncertainties in Real-Time Lattice Simulations of Continuum Gauge Theories}

\author{Anthony N. Ciavarella\,\orcidlink{0000-0003-3918-4110}}
\email{anciavarella@lbl.gov}
\affiliation{Applied Math and Computational Research Division, Lawrence Berkeley National Laboratory, Berkeley, California 94720, USA}

\author{Sebastian Grieninger\,\orcidlink{0000-0002-9523-5819}}
\email{segrie@uw.edu}
\affiliation{InQubator for Quantum Simulation (IQuS), Department of Physics, University of Washington, Seattle, WA 98195, USA}

\author{Christian W. Bauer\,\orcidlink{0000-0001-9820-5810}}
\email{cwbauer@lbl.gov}
\affiliation{Physics Division, Lawrence Berkeley National Laboratory, Berkeley, CA 94720, USA}
\affiliation{Department of Physics, University of California, Berkeley, CA 94720, USA}

\begin{abstract}
Simulating the dynamics of lattice gauge theories requires an expansion in a small lattice spacing $a$, a large lattice volume $L$, a truncation $\Lambda$ of bosonic degrees of freedom, and in most cases a small Trotter step size. 
To obtain continuum predictions, the resulting systematic uncertainties from these approximations must be estimated from the simulation data alone. 
In this work, a procedure for such an estimate is developed and tested on the massless Schwinger model, where results are known analytically. 
Extracting the temporal and spatial scales directly from dynamical simulations allows us to determine the parameters directly from the Trotterized Hamiltonian. 
We develop improved expressions for the measured observables, and for the charge density they give lattice artifacts that vanish quadratically in the lattice spacing. 
Our results demonstrate that qualitative measurements with ${\mathcal O}(10\%)$ systematic uncertainties are possible with as few as 24 qubits.

\end{abstract}
\preprint{IQuS@UW-21-143}
\maketitle

\tableofcontents

\section{Introduction}
\label{sec:intro}
Many open problems in nuclear and high-energy physics involve the real-time dynamics of gauge theories. 
The only way to perform systematically improvable non-perturbative calculations in such theories is with lattice gauge theory (LGT)~\cite{Wilson:1974sk}.
Monte Carlo methods can be used to perform calculations in Euclidean time.
However, the real-time path integral has a sign problem that makes these methods impractical for dynamics~\cite{Troyer:2004ge,deForcrand:2009zkb,Endres:2011jm,Alexandru:2016gsd,Alexandru:2020wrj}. 
An alternative approach to real-time simulation is the Hamiltonian formulation of LGT~\cite{Kogut:1974ag,Banks:1975gq,Susskind:1976jm,Banks:1976ia}. 
The Hilbert space required for a simulation using Hamiltonian lattice gauge theory (HLGT) grows exponentially with the lattice volume, which limits state-vector-based simulations to trivial system sizes.
Tensor network techniques can enable an efficient classical representation of states with low entanglement, but still have computational costs that grow exponentially with the amount of evolution time~\cite{Schollwoeck:2010uqf,Banuls:2019bmf}.
Quantum computers, on the other hand, are able to perform dynamical simulations using HLGT exponentially more efficient than the best known classical algorithm~\cite{Feynman:1981tf,Wiese:2013uua,Byrnes:2005qx,Jordan:2011ci,Jordan:2012xnu,Jordan:2014tma,Lamm:2019bik,Banuls:2018jag,Banuls:2019bmf,Aidelsburger:2021mia,Bauer:2022hpo,Davoudi:2022bnl,DiMeglio:2023nsa,Halimeh:2023lid,Magnifico:2024eiy,Cataldi:2025pja,Halimeh:2025vvp,Davoudi:2025kxb,Bauer:2023qgm,Catterall:2022wjq,Klco:2021lap,Dalmonte:2016alw,Zohar:2015hwa,Humble:2022klb,Beck:2023xhh}. Simulations of this kind have been used to study string breaking~\cite{Hebenstreit:2013baa,Pichler:2015yqa,Kuhn:2015zqa,Buyens:2015tea,Verdel:2019chj,Surace:2019dtp,Lee:2023urk,Ciavarella:2024lsp,Cochran:2024rwe,Crippa:2024hso,Liu:2024lut,Cobos:2025krn,Alexandrou:2025vaj,Grieninger:2025rdi,Xu:2025abo,Cataldi:2025cyo,Grieninger:2026bdq,Grieninger:2026fcr,Ciavarella:2026tau}, hadronization and jet production~\cite{Barata:2023jgd,Florio:2024aix,Farrell:2024mgu,Li:2025sgo,Florio:2025hoc,Bauer:2026rvd}, scattering~\cite{Surace:2020ycc,Belyansky:2023rgh,Jha:2024jan,Zemlevskiy:2024vxt,Davoudi:2025rdv,Schuhmacher:2025ehh,Chai:2025qhf,Farrell:2025nkx,Ingoldby:2025bdb}, and thermalization~\cite{deJong:2021wsd,Zhou:2021kdl,Mueller:2022xbg,Yao:2023gnm,Chen:2026tvd,Hayata:2026rmv}. Quantum algorithms have also been developed for parton showers and collider physics more broadly~\cite{Provasoli:2019tzz,Bauer:2019qxa,Bepari:2020xqi,Bauer:2021gup,Bepari:2021kwv,Gustafson:2022dsq,Chigusa:2022act,Deliyannis:2022uyh,Bauer:2023ujy,Alvi:2022fkk,Bauer:2025nzf,Cai:2026qod}.

While the above results have shown the ability of quantum computers to simulate dynamics in HLGTs, less emphasis has been put on characterizing the systematic uncertainties from the various approximations to the continuum field theories one ultimately seeks the answers to. 
Systematic uncertainties arise from the following effects: 
First, the lattice Hamiltonian differs from the Hamiltonian of the continuum theory by corrections that vanish as the spacing between lattice points $a$ is taken to zero, and the size of the lattice $L$ is taken to infinity, which includes systematic corrections from both effects. 
Furthermore, the lattice spacing is not a quantity that is a direct input to the calculation, but must be set from quantities that can be computed in the same simulation, as is done in Euclidean LGT~\cite{Sommer:2014mea}.
This can be understood through Symanzik effective theory, in which the lattice theory at energies well below the cutoff $1/a$ is described by a continuum effective Lagrangian, with lattice artifacts appearing as irrelevant operators suppressed by powers of $a$~\cite{Symanzik:1983dc,Steffens:2026doc}. 
The parameters of the lattice Hamiltonian are bare parameters which depend on the UV cutoff, such that varying the lattice spacing to take the continuum limit requires determining the corresponding lattice parameters~\cite{Carena:2021ltu,Carena:2022hpz,Clemente:2022cka,Crippa:2024cqr,Kane:2025ybw}.
Second, the time evolution operator is approximated by a product of Trotter steps~\cite{Trotter:1959ytf,Suzuki:1991jtk,Childs:2019hts,Heyl:2019rtj,Tong:2021rfv,Mizuta:2025aoi,Ostmeyer:2026ckx,Lloyd:1996aai,Shaw:2020udc,Davoudi:2022xmb,Hariprakash:2023tla,Kane:2025ybw}. 
One can view the Trotterized Hamiltonian again as an effective Hamiltonian, such that changing the Trotter step size requires changing the lattice parameters again~\cite{Carena:2021ltu,Kane:2025ybw}. 
Third, the gauge field on each link has an infinite-dimensional Hilbert space, which must be truncated to be encoded in a finite number of qubits, and many truncations and digitizations have been developed for this purpose~\cite{Chandrasekharan:1996ih,Brower:1997ha,Hackett:2018cel,Alexandru:2019nsa,Raychowdhury:2019iki,Ciavarella:2021nmj,Bauer:2021gek,Grabowska:2022uos,Kane:2022ejm,DAndrea:2023qnr,Grabowska:2024emw,Ji:2022qvr,Ciavarella:2024fzw,Ciavarella:2024cyt,Assi:2024pdn,Fontana:2024rux,Ciavarella:2025bsg,Balaji:2025yua,Jakobs:2025rvz,Draper:2026kxu,Ciavarella:2025tdl,Modi:2026syn,Burbano:2024uvn,Raychowdhury:2018osk,Kane:2022rlr,Zohar:2014qma,Haase:2020kaj,Kaplan:2018vnj,Unmuth-Yockey:2018xak,Bender:2020ztu,Davoudi:2020yln,Liang:2026jta,Pasztor:2026pte}. 

It is the goal of this paper to develop a procedure to determine systematic uncertainties for continuum-level observables computed using HLGTs, carefully considering all three approximations discussed above. 
We focus in this work on the Schwinger model, which describes quantum electrodynamics in $1+1D$~\cite{Schwinger:1962tp}. 
It is the most widely used test model for Hamiltonian simulations of LGTs, and its dynamics has been simulated on quantum hardware and with tensor networks~\cite{Banuls:2013jaa,Hauke:2013jga,Hebenstreit:2013baa,Buyens:2013yza,Pichler:2015yqa,Buyens:2015tea,Buyens:2016hhu,Magnifico:2019kyj,Chakraborty:2020uhf,Martinez:2016yna,Klco:2018kyo,Lu:2018pjk,Mil:2019pbt,Yang:2020yer,Nguyen:2021hyk,Thompson:2021eze,deJong:2021wsd,Belyansky:2023rgh,Farrell:2023fgd,Angelides:2023noe,Sakamoto:2023cxs,Florio:2024aix,Farrell:2024fit,Gustafson:2024bww,Guo:2024tnb,Florio:2025hoc,Grieninger:2025mbm,Grieninger:2026pai,Barata:2026hjk,Dempsey:2026yut,Muschik:2016tws,Kokail:2018eiw,Kharzeev:2020kgc,Nagano:2023uaq}. 
With massless fermions, this theory can be solved analytically. 
It is equivalent to a free boson of mass~\cite{Schwinger:1962tp,Coleman:1975pw} 
\begin{align}
\label{eq:Mdef}
    M = g/\sqrt{\pi}
    \,,
\end{align}
and many observables can be calculated in closed form.
This means that the systematic uncertainties arising from the procedure developed in this work can be directly evaluated against the known analytical results. 
Note that none of the steps of the procedure developed uses the exact solution, so it can be applied without change to theories where no exact solution exists.

Arriving at our final procedure for determining systematic uncertainties required developing a variety of other techniques that improve HLGT predictions for continuum observables. 
The lattice Hamiltonian of the massless Schwinger model is parameterized by a single dimensionless parameter $\hat g$. 
Note that this dimensionless lattice parameter is not the same as the dimensionful coupling $g$ of the continuum theory, and rather has to be determined numerically through a renormalization procedure to reproduce the continuum theory with a given value of $g$, or equivalently $M$, as we discuss shortly.
This is no different from any other bare parameter in a QFT that must be fixed by matching to experimental observables.
First, we show that naive lattice versions of continuum observables one aims to measure typically introduce lattice spacing artifacts that imply a worse continuum scaling than the Hamiltonian used for the simulation. 
We show that an improved charge density and space-time smearing ensure that the lattice spacing artifacts of the charge density vanish quadratically in the continuum limit, while for several other observables the error does not decrease regularly with the lattice spacing (Appendix~\ref{sec:observables}). 
Second, we show that setting the two relevant scales, namely the spatial and temporal scales $a_x$ and $a_t$ (equivalently $a_x$ and the lattice speed of light $\hat c$), by fitting dispersion relations obtained from dynamical simulations significantly reduces the uncertainties for larger Trotter steps. 
This is because it uses the Trotterized Hamiltonian, and therefore takes into account Trotterization effects, which a scale set from static properties of the Hamiltonian misses (see Appendix~\ref{sec:static_scale}).

The numerical simulations used in this work were all performed using tensor network simulations, using the Julia~\cite{Julia-2017} version of ITensor~\cite{Fishman:2020gel}. 
We performed simulations at 10 different values of the dimensionless coupling constant $\hat g$, ranging from roughly $\hat g = 0.07$ to $\hat g = 1.24$.
Assuming no higher-order corrections from finite lattice spacings, the speed of light is the same as in the continuum (unity in natural units), and using the known continuum expression $M = (\hat g/a) / \sqrt{\pi}$ one finds the lattice spacing in units of $1/M$, $Ma = \hat g / \sqrt{\pi}$.
The coupling constants were chosen such that $Ma$ ranges from $0.04$ to $0.7$, and for each value of the coupling constant, we choose 3 different lattice volumes, corresponding to roughly $ML = 10$, $15$, and $20$, where $L=Na_x$ is the length of the lattice, fixing the number of lattice sites. The dependence of the results on the volume is discussed in Appendix~\ref{sec:volume}.

In order to get reliable lattice results, however, higher-order corrections need to be taken into account, and the lattice spacing and the speed of light have to be extracted from the lattice simulations. Note that $\hat c$ and $Ma_t$ depend on the lattice spacing (Table~\ref{tab:ms_a}). 
A value of the speed of light that differs from unity implies that we have two different length scales, one space-like ($a_x$) and one time-like ($a_t$). 
In this work we choose to extract the precise values of these parameters from fits to a lattice dispersion relation extracted from dynamical observations, described in more detail in Section~\ref{sec:scale}, and we provide all values of the parameters for the various simulations performed in Table~\ref{tab:ms_a}. 
\begin{table}
\centering
\begin{tabular}{cc|ccc|cc}
\hline\hline
 $\hat g$ & $\hat g/\sqrt{\pi}$ & $N$ ($ML=10$) & $N$ ($ML=15$) & $N$ ($ML=20$) & $M \, a_t$ & $\hat c$ \\
\hline
$0.07$ & $0.04$ & 254 & 380 & 508 & $0.03937$ & $0.9999$  \\
$0.11$ & $0.06$ & 162 & 242 & 322 & $0.06201$ & $0.9988$  \\
$0.14$ & $0.08$ & 126 & 190 & 252 & $0.0789$ & $0.9978$  \\
$0.18$ & $0.10$ & 98 & 148 & 196 & $0.10142$ & $0.9961$  \\
$0.35$ & $0.20$ & 50 & 76 & 100 & $0.1969$ & $0.9887$  \\
$0.53$ & $0.30$ & 32 & 50 & 66 & $0.2976$ & $0.977$  \\
$0.71$ & $0.40$ & 24 & 36 & 48 & $0.3984$ & $0.960$  \\
$0.89$ & $0.50$ & 18 & 28 & 38 & $0.5006$ & $0.940$  \\
$1.06$ & $0.60$ & 16 & 22 & 30 & $0.6000$ & $0.920$  \\
$1.24$ & $0.70$ & 12 & 18 & 26 & $0.7106$ & $0.897$  \\
\hline\hline
\end{tabular}
\caption{List of the different simulations performed. In total there are 10 different values of the dimensionless coupling constant, giving temporal scales ranging from about $Ma_t = 0.04$ to $Ma_t = 0.7$, and for each coupling we choose 3 different lattice volumes, corresponding to roughly $ML = 10$, $ML = 15$ and $ML = 20$. The spatial scale is given by $Ma_x = Ma_t/\hat c$. The precise values of the temporal scale and speed of light are determined from fits to the dispersion relation.}
\label{tab:ms_a}
\end{table}

The main result of this work can be summarized as follows: Using the systematic uncertainty estimates developed in this work, one can determine the lattice choices required to obtain a given desired level of accuracy. We study the dynamic charge density developing in the presence of two static charges at positions $\mp x_{\rm c}$ with $Mx_{\rm c}=1$, i.e.\ separated by $2/M$, in each of the three volumes. 
We define the accuracy as the root mean square (RMS) of the estimated systematic uncertainty of the continuum extrapolation inside the light cones of the static charges, in $\%$ of the peak of the static screening profile (Section~\ref{sec:method}), rounded to one significant digit, and choose as targets the three decades $0.1\%$, $1\%$ and $10\%$. 
Since the exact solution is known here, the same RMS of the difference to the smeared exact result can be computed as well, and it is of the same size or smaller in most of the selected windows (Table~\ref{tab:accuracy_windows}). 
Table~\ref{tab:accuracy} summarizes our results. 
Reaching a target accuracy of $0.1\%$ in the largest volume $ML = 20$ requires simulations with more than 300 lattice sites and a coupling $\hat g = 0.11$, using a Trotter step size of $d\hat t = 0.4$ and a truncation of $\Lambda = 3$. 
In a smaller volume of $ML = 10$, and for a much larger target uncertainty of $10\%$, however still sufficient to see qualitative effects, one requires much cheaper simulations, with no more than 24 lattice sites, a smallest coupling of $\hat g = 0.71$, a Trotter step of $d\hat t = 0.8$ and a truncation with $\Lambda = 1$.
Note that in the volume $ML=10$ the required value of $d\hat t$ is smaller for a target accuracy of $10\%$ than for $1\%$. 
This is because at $d\hat t=1.6$ the boson line is too broad to set the scale for $\hat g\ge0.89$ (Appendix~\ref{sec:dt}).
Note that the temporal scale $a_t$ and the Trotter step size $d\hat t$ are distinct quantities.

The rest of the paper will explain this result in more detail, and is organized as follows. In Section~\ref{sec:model} we describe the Schwinger model and provide details of our simulation. The scale-setting procedure using the dispersion relation is discussed in Section~\ref{sec:scale} and Section~\ref{sec:method} describes the continuum extrapolation used. In Section~\ref{sec:untruncated} we discuss the simulations retaining the full untruncated gauge field, while its truncation is discussed in Section~\ref{sec:truncated}. We end with a discussion of our results in Section~\ref{sec:discussion}.
In the appendices, we provide many of the technical details of this work, and in Appendix~\ref{sec:observables} the procedure is applied to eight additional observables.
\begin{table*}
\centering
\begin{tabular}{c|cccc|cccc|cccc}
\hline\hline
 & \multicolumn{4}{c|}{$ML=10$} & \multicolumn{4}{c|}{$ML=15$} & \multicolumn{4}{c}{$ML=20$} \\
\cline{2-13}
Target & $\hat g$ & N & $d{\hat t}$ & $\Lambda$ & $\hat g$ & N & $d{\hat t}$ & $\Lambda$ & $\hat g$ & N & $d{\hat t}$ & $\Lambda$ \\
\hline
$0.1\%$ & (0.18, 0.35, 0.53) & (98, 50, 32) & 0.8 & 3 & -- & -- & -- & -- & (0.11, 0.14, 0.18) & (322, 252, 196) & 0.4 & 3 \\
$1\%$ & (0.35, 0.53, 0.71) & (48, 30, 22) & 1.6 & 2 & (0.18, 0.35, 0.53) & (140, 70, 46) & 1.6 & 3 & (0.18, 0.35, 0.53) & (186, 94, 62) & 1.6 & 3 \\
$10\%$ & (0.71, 0.89, 1.06) & (24, 18, 16) & 0.8 & 1 & (0.35, 0.53, 0.71) & (70, 46, 34) & 1.6 & 2 & (0.35, 0.53, 0.71) & (94, 62, 44) & 1.6 & 2 \\
\hline\hline
\end{tabular}
\caption{Lattices required for a target accuracy of the charge density $\rho$ for static charges at $\mp x_{\rm c}$ with $Mx_{\rm c}=1$. For each of the three different simulation volumes $ML = 10$, $15$, and $20$, we show the sets of $\hat g$ values and the corresponding number of lattice sites $N$, the Trotter step size $d\hat t$ and truncation required to reach the given target accuracy. Each set is the window of three lattices (Section~\ref{sec:method}) with the largest coupling $\hat g_{\rm fine}$ of its finest lattice, then the largest $d\hat t$, and then the smallest $\Lambda$, whose estimated systematic uncertainty $\delta_{\rm sys}$ of Section~\ref{sec:method}, rounded to one significant digit, does not exceed the target. On each lattice, the truncation is the smallest $\Lambda\le3$ whose convergence estimate $\delta_\Lambda$ of Eq.~\eqref{eq:delta_lambda} does not exceed the target, or the untruncated theory if none does, and the largest $\Lambda$ of the window is listed. In the volume $ML=15$, no window reaches $0.1\%$. The estimate $\delta_{\rm sys}$ and the selection use only the lattice results. The values of $\delta_{\rm sys}$ and of the true error $\delta_{\rm true}$ of Section~\ref{sec:method} of each selected window are listed in Table~\ref{tab:accuracy_windows} of Appendix~\ref{sec:volume}. Note that verifying truncation convergence requires performing a simulation at one truncation above what is listed in this table.}
\label{tab:accuracy}
\end{table*}

\section{Model and Simulation Details}
\label{sec:model}

The model used in this work is the Schwinger model, describing quantum electrodynamics in $1+1D$~\cite{Schwinger:1962tp} with dimensionful gauge coupling $g$. 
With massless fermions it can be solved exactly, and it is equivalent to a free scalar field with mass given by Eq.~\eqref{eq:Mdef}. 
This boson mass $M$ is the only scale of the massless theory, and all continuum results in this work are given in units of this mass. 
Positions and times are therefore expressed through the dimensionless variables 
\begin{align}
	\xi\equiv Mx\,, \qquad \tau\equiv Mt
\end{align}
In the following we describe the various ingredients of the simulation, namely the lattice Hamiltonian used in the simulation, the initial state, and the time-evolution protocol chosen, as well as the observables measured.

\subsection{Lattice Hamiltonian}
\label{sec:model_hamiltonian}
The lattice theory is the Kogut--Susskind Hamiltonian with staggered fermions~\cite{Kogut:1974ag,Banks:1975gq,Susskind:1976jm,Banks:1976ia} on $N$ sites with spacing $a$ and open boundary conditions. Utilizing a Jordan--Wigner transformation to impose the anti-commutation relation of the fermions, the dimensionless Hamiltonian can be written as
\begin{align}
\hat H & = \hat H_{\rm Kin} + \hat H_{\rm m} + \hat H_{\rm E} \nonumber \\
& = \frac{1}{4}\sum_{n=1}^{N-1}\left(X_n X_{n+1}+Y_nY_{n+1}\right) + \frac{\hat m_{\rm lat}}{2}\sum_{n=1}^{N} s\,(-1)^n Z_n + \frac{\hat g^2}{2}\sum_{n=1}^{N-1}L_n^2 \,,
\label{eq:H}
\end{align}
where $X_n$, $Y_n$, and $Z_n$ are Pauli operators on site $n$, $\hat m_{\rm lat}$ is the dimensionless lattice fermion mass, $\hat g$ the dimensionless lattice coupling and $s=\pm1$ is the staggering sign.  
For the massless Schwinger model one often considers a lattice Hamiltonian with $\hat m_{\rm lat} = 0$, but as we discuss shortly, we will choose $\hat m_{\rm lat} = -\hat g^2/8$ in our simulations.
By Gauss's law, the electric field is sourced by the charges of the fermions, and the electric field on the link between sites $n$ and $n+1$ can therefore be written in terms of the charges on lattice sites $n' \leq n$. 
Taking into account a possible background electric field, one can write
\begin{equation}
L_n = \ell^{\rm bg}_n + \sum_{n'=1}^{n}Q_{n'} \,, \qquad Q_n = \frac{1}{2}\left[Z_n + s\,(-1)^n\right] \,,
\label{eq:gauss}
\end{equation}
where $Q_n$ is the fermion charge on site $n$ and $\ell^{\rm bg}_n$ is the background field produced by the static charges. A constant is dropped from $\hat H_{\rm E}$ so that the vacuum energy at $\ell^{\rm bg}=0$ is unchanged by the electric term.

The lattice spacing is not an input to the calculation, but has to be determined by demanding that the dimensionless lattice Hamiltonian reproduces the dimensionful continuum theory, and to leading order in the lattice spacing one finds the relation
\begin{align}
    Ma=\hat g/\sqrt{\pi}
    \,.
\end{align}
This relation receives corrections from higher-order terms in $a$, requiring a more careful scale setting procedure discussed later. 
The Hamiltonian as written approaches the continuum Hamiltonian with corrections scaling linearly in the lattice spacing $a$. 
To reduce the systematic uncertainties from finite lattice spacing, we will work with an improved version of the Hamiltonian~\cite{Symanzik:1983dc,Carena:2022kpg,Ciavarella:2023mfc} with $\mathcal{O}(a^2)$ corrections from the continuum. 
Two sources of artifacts in Eq.~\eqref{eq:H} would spoil a regular approach to the continuum with $\mathcal{O}(a^2)$ corrections and must be removed. The first is the fermion mass. The staggered discretization shifts the fermion mass, and the lattice theory with $\hat m_{\rm lat}=0$ corresponds to a continuum theory with fermion mass $\hat m_f=\hat g^2/8$ in lattice units~\cite{Dempsey:2022nys}. 
By choosing the value $\hat m_{\rm lat}=-\hat g^2/8$ mentioned above, one cancels this shift.
The second source is a coupling of the static charges to the chiral condensate whose sign depends on $s$ (see Appendix~\ref{sec:artifacts}).
Its effect is $\mathcal{O}(a^2)$, but it changes irregularly from one lattice to the next, and it is removed at first order by performing every simulation with both values of $s$ and averaging all observables over the two signs, $\langle O\rangle\to\tfrac12\sum_{s=\pm1}\langle O\rangle_s$.
For $\hat m_{\rm lat}=-\hat g^2/8$ and without the static charges, a translation by one site maps the lattice Hamiltonian onto itself up to a shift of the $\theta$ angle, so the operators of odd dimension in the Symanzik effective Hamiltonian have vanishing coefficients~\cite{Symanzik:1983dc,Dempsey:2022nys}. 

As already mentioned, this formulation of the Schwinger model has no dynamical gauge degrees of freedom, since they are inferred from the fermions on the lattice. 
For theories in more than a single spatial dimension, the dynamical gauge field can no longer be removed from the Hamiltonian. 
This requires an explicit bosonic degree of freedom at the links of the lattice, and the infinite-dimensional Hilbert space of the gauge boson has to be truncated to a finite number of values~\cite{Chandrasekharan:1996ih,Hackett:2018cel,Alexandru:2019nsa,Raychowdhury:2019iki,Ciavarella:2021nmj,Bauer:2021gek,Ji:2022qvr,Ciavarella:2024fzw,Fontana:2024rux,Ciavarella:2025bsg,Draper:2026kxu,Ciavarella:2025tdl,Modi:2026syn}. 
In order to study the systematic uncertainties arising from such a truncation, we study a truncated version of the Schwinger model~\cite{Buyens:2013yza,Pichler:2015yqa,Buyens:2015tea,Buyens:2016hhu,Magnifico:2019kyj,Zache:2021ggw,Halimeh:2021ufh,Grieninger:2026fcr} as well. 
In this work, a cutoff $|\ell_n|\le\Lambda$ is imposed on the dynamical part of the field, $\ell_n=\sum_{n'\le n}Q_{n'}$, directly in the fermionic representation by writing
\begin{align}
    \hat H_{\rm trunc} = P_\Lambda \, \hat H\,P_\Lambda+W(1-P_\Lambda)
    \,,
\end{align}
where $P_\Lambda$ projects onto states satisfying the cutoff and $W$ is a penalty that removes the other states from the low-energy spectrum~\cite{Hauke:2013jga,Halimeh:2021lnv,Halimeh:2022mct}. Truncations $\Lambda=1$, $2$, $3$, and $4$ were simulated, and the background field is not truncated. 

\subsection{Quench Protocol and Time Evolution}
\label{sec:model_quench}
The initial state of the simulations performed in this work is the ground state of Eq.~\eqref{eq:H} with vanishing background electric field $\ell^{\rm bg}=0$. It is computed with the density matrix renormalization group (DMRG)~\cite{White:1992zz,Schollwoeck:2010uqf} using the Julia~\cite{Julia-2017} version of ITensor~\cite{Fishman:2020gel}. 
The DMRG starts from the product state with $\langle Q_n\rangle=0$ on every site, conserves the total charge $\sum_n Q_n=0$, and performs $30$ sweeps with the bond dimension increasing up to $400$ and a singular value cutoff of $10^{-10}$. On a quantum computer, several algorithms for state preparation exist~\cite{Klco:2019xro,Farrell:2023fgd,Kane:2023jdo}. 

\begin{figure}
    \centering
    \includegraphics[width=\linewidth]{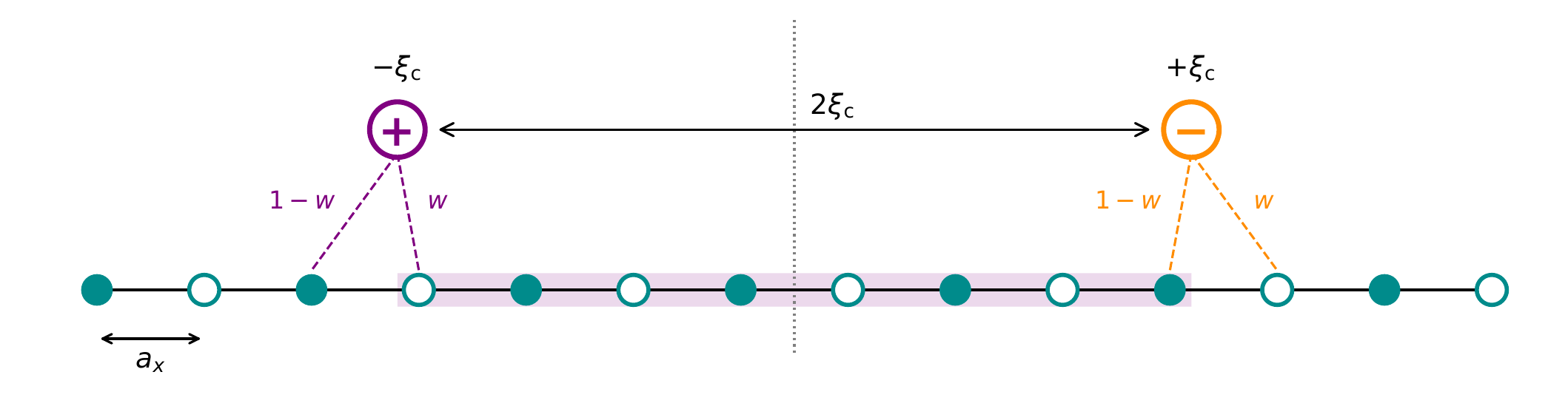}
    \caption{Schematic of the lattice setup. The circles are the sites of the staggered lattice with spacing $a_x$, and filled and open circles denote the two sublattices. Static charges $+1$ and $-1$ are inserted at time $\tau=0$ at positions $\xi=-\xi_{\rm c}$ and $\xi=+\xi_{\rm c}$, where $\xi$ and $\tau$ are position and time in units of $1/M$, relative to the center of the chain (dotted line). Each static charge lies between two sites and is distributed over them with weights $1-w$ and $w$, where $w$ is its fractional distance from the site on its left. The shaded region marks the links that carry the background electric field $\ell^{\rm bg}$ sourced by the two static charges.}
    \label{fig:setup}
\end{figure}

Positions and times are given in units of $1/M$, $\xi = Mx$ and $\tau = Mt$. At $\tau=0$, static charges $\pm1$ are inserted at positions $\xi=\mp\xi_{\rm c}$ relative to the center of the chain, where $\xi_{\rm c}\equiv Mx_{\rm c}$ and $x_{\rm c}$ is half the distance between the charges, so that they are separated by $2\xi_{\rm c}$. 
In general, the resulting positions do not coincide with lattice sites. 
A static charge at a position between sites $n$ and $n+1$ is therefore distributed over the two sites with weights $1-w$ and $w$, where $w$ is its fractional distance from site $n$.
The static charges determine the corresponding background field $\ell^{\rm bg}$, which is included in the Hamiltonian $\hat{H}$ when evolving the initial state in time. 
Quenches with static charges have been used in previous studies of string formation and string breaking in the Schwinger model~\cite{Hebenstreit:2013baa,Buyens:2013yza,Pichler:2015yqa,Buyens:2015tea,Magnifico:2019kyj,Liu:2024lut,Grieninger:2025rdi,Grieninger:2026fcr,Grieninger:2026bdq}. 
We also perform evolutions of the pure vacuum, corresponding to a Hamiltonian with $\ell^{\rm bg} = 0$, and this charge-free evolution is subtracted from every observable at every time step, such that $\langle O\rangle \equiv \langle O\rangle_{\ell^{\rm bg}} - \langle O\rangle_{\ell^{\rm bg}=0}$. A graphic of our setup is shown in Fig.~\ref{fig:setup}.

The time evolution uses a second-order Trotter decomposition~\cite{Trotter:1959ytf,Suzuki:1991jtk,Childs:2019hts,Ostmeyer:2026ckx,Hariprakash:2023tla} with a dimensionless Trotter step of size $d{\hat t}$. The Hamiltonian is divided into $\hat{H}_{\rm E}$, $\hat{H}_{\rm m}$, and the hopping terms $\hat{H}_{\rm Kin}^{\rm odd}$ and $\hat{H}_{\rm Kin}^{\rm even}$, containing the links $(1,2),(3,4),\dots$ and $(2,3),(4,5),\dots$, respectively.
There are various ways one can arrange these terms into a second-order Trotter formula, and we use
\begin{equation}
U(d\hat t) = e^{-i\hat H_{\rm E}\frac{d\hat t}{2}}\,e^{-i\hat{H}_{\rm m}\frac{d\hat t}{2}}\,e^{-i\hat{H}_{\rm Kin}^{\rm odd}\frac{d\hat t}{2}}\,e^{-i\hat{H}_{\rm Kin}^{\rm even}d\hat t}\,e^{-i\hat{H}_{\rm Kin}^{\rm odd}\frac{d\hat t}{2}}\,e^{-i\hat{H}_{\rm m}\frac{d\hat t}{2}}\,e^{-i\hat{H}_{\rm E}\frac{d\hat t}{2}} \,,
\label{eq:trotter}
\end{equation}
which gave the smallest errors among all orderings we compared.
The terms $\hat{H}_{\rm E}$ and $\hat{H}_{\rm m}$ are diagonal in the computational basis, and their exponentials are applied exactly to the matrix product state (MPS)~\cite{Schollwoeck:2010uqf,Banuls:2018jag} without truncation. 
The hopping exponentials are products of two-site gates that are applied with the time-evolving block decimation (TEBD) algorithm~\cite{Vidal:2003lvx}, with a maximum bond dimension of $\chi=100$ and a truncation cutoff of $10^{-12}$. 
The bond dimension required to represent the state grows with the number of sites inside the light cone, so the finest lattice is the one most affected by this limit.
Increasing the bond dimension to $\chi=200$ and $400$ on the finest lattice at $d\hat t=0.8$ changes the results by about an order of magnitude less than the error from the finite lattice spacing (see Appendix~\ref{sec:chi}), and we therefore use $\chi=100$ for all lattices.
Dimensionless Trotter steps of $d\hat t=0.2$, $0.4$, $0.8$, and $1.6$, in lattice units, were simulated. 
Only $d\hat t=0.2$ is used in the main text, and the other steps are discussed in Appendix~\ref{sec:dt}. Each simulation is run until the light cone from the static charges reaches the boundaries of the lattice.

\subsection{Observable and Continuum Prediction}
\label{sec:model_observable}
The observable studied in the main text is the charge density. The naive charge density $\langle Q_n\rangle$ contains a component that alternates from site to site and is of the same size as the physical signal. 
In this work we consider the improved charge density
\begin{equation}
\rho_n = \frac{1}{2}\langle Q_n\rangle + \frac{1}{4}\left(\langle Q_{n-1}\rangle+\langle Q_{n+1}\rangle\right) \, ,
\label{eq:rho_imp_model}
\end{equation}
with $\langle Q_0\rangle=\langle Q_{N+1}\rangle=0$.
As shown in Appendix~\ref{sec:artifacts}, the symmetric weights in Eq.~\eqref{eq:rho_imp_model} remove this alternating component and introduce no $\mathcal{O}(a)$ correction to the smooth part, leaving only artifacts scaling as $\mathcal{O}(a^2)$. 
Since $\rho_n$ is a charge per site, it is further normalized by dividing by $M a_x$, the spatial lattice spacing in units of $1/M$ defined in Section~\ref{sec:scale}, such that it corresponds to a charge distribution in terms of $\xi$. 

The obtained charge distribution can be compared to the dimensionless continuum charge distribution. 
It is given by~\cite{Iso:1988zi}
\begin{equation}
\rho_{\rm cont}(\xi,\tau) = \frac{1}{2}\left[F(\xi-\xi_{\rm c},\tau)-F(\xi+\xi_{\rm c},\tau)\right]\,,
\label{eq:continuum_density}
\end{equation}
with
\begin{equation}
F(\zeta,\tau) = \Theta(\tau-|\zeta|)\int_{|\zeta|}^{\tau}d\tau'\,J_0\!\left(\sqrt{\tau'^2-\zeta^2}\right)\,,
\label{eq:iso_murayama}
\end{equation}
where $\Theta$ is the step function and $J_0$ is a Bessel function of the first kind. 
The induced charge vanishes outside the light cones of the two static charges. 
Since $\int_{|\zeta|}^{\infty}d\tau'\,J_0(\sqrt{\tau'^2-\zeta^2})=e^{-|\zeta|}$, the density approaches the static screening profile
\begin{equation}
\rho_{\rm cont}(\xi,\tau\to\infty) = \frac{1}{2}\left[e^{-|\xi-\xi_{\rm c}|}-e^{-|\xi+\xi_{\rm c}|}\right]
\label{eq:static_screening}
\end{equation}
at late times. Note that the normalization of Eq.~\eqref{eq:iso_murayama} differs by a factor of $1/\pi$ from Eq.~(4.15) of Ref.~\cite{Iso:1988zi}. 

\section{Scale Setting from the Dispersion Relation}
\label{sec:scale}

In the massless Schwinger model, the only scale is the boson mass $M=g /\sqrt{\pi}$, where $g$ is the coupling of the continuum theory. 
The lattice theory is defined with the lattice spacing providing a UV cutoff, and all parameters of the Hamiltonian therefore need to be renormalized and depend on the lattice spacing. 
A Hamiltonian lattice formulation treats space and time differently, such that two scales are required to convert lattice results to the dimensionless coordinates, namely a spatial scale, chosen to be the lattice spacing $a_x$, and a time scale $a_t$, which converts the eigenvalues of $\hat H$ to physical energies, $\hat{\mathcal{E}} = a_t \mathcal{E}$. Note that we choose $\mathcal{E}$ for the energies, in order not to confuse them with the electric field value. 
These scales are determined by comparing measured dimensionless quantities on the lattice to the corresponding dimensionful quantities of the continuum theory. 
So for example, one could define the scale $a_t$ by comparing the difference between the two lowest-lying eigenvalues of the Hamiltonian $\Delta \hat{\mathcal{E}}$ with the mass of the Schwinger boson, giving 
\begin{align}
    a_t = \Delta \hat{\mathcal{E}} / M
    \,.
\end{align}

In this work we determine the scales $a_x$ and $a_t$ from the dispersion relation of the boson, measured through time-dependent correlators that depend both on the time $\hat t$ in lattice units and on the site index.
The main reason why we advocate for setting the scale from a time-dependent observable is that the Trotterized Hamiltonian is a lattice discretization of the same continuum theory, with $d \hat t$ acting as a temporal lattice spacing. 
The corrections shift the renormalized boson mass and the speed of light, so the time direction is renormalized independently of the spatial direction, as on an anisotropic Euclidean lattice~\cite{Morningstar:1999rf,Carena:2021ltu,Carena:2022hpz}. 
The evolution of the Trotterized Hamiltonian by a single Trotter step given in Eq.~\eqref{eq:trotter} can be written as $U(d\hat t)=e^{-i\hat{H}_{\rm{eff}}d\hat t}$, where the effective Hamiltonian is
\begin{equation}
\hat{H}_{\rm{eff}} = \hat{H} + \mathcal{O}(d\hat t^2) \,.
\label{eq:H_eff}
\end{equation}
The corrections are nested commutators of $\hat{H}_{\rm Kin}$, $\hat{H}_{\rm m}$, and $\hat{H}_{\rm E}$~\cite{Suzuki:1991jtk,Childs:2019hts}, which are either irrelevant operators or rescale the relevant terms in the lattice Hamiltonian. 
Since the dispersion relation is measured from the Trotterized evolution itself, the renormalization and scale-setting procedure includes these $d\hat t$-dependent renormalizations, and no separate correction for the Trotter step is required. 

Note that the evolution by a single Trotter step $d\hat t$ evolves the system by the dimensionless time
\begin{align}
    d\tau = M a_t \,d\hat t
    \,.
\end{align}
This implies that the physical time corresponding to a single Trotter step goes to zero as we take the continuum limit $Ma_t \to 0$.  
From this perspective, the Trotter error is one more contribution to the lattice discretization error~\cite{Carena:2021ltu,Kane:2025ybw}. 
This is tested in Appendix~\ref{sec:dt}, where the analysis of the untruncated theory is repeated for several Trotter steps.

The continuum dispersion relation of the Schwinger boson is given by 
\begin{align}
    \mathcal{E}(p)^2 = M^2 + p^2
    \,.
\end{align}
We can define unitless quantities as
\begin{align}
    \hat{\mathcal{E}} = \mathcal{E} \,a_t\,, \qquad \hat m = M \,a_t \,, \qquad \hat p = p \, a_x
    \,,
\end{align}
which allows us to write the dispersion relation as
\begin{align}
    \hat{\mathcal{E}}^2 = \hat m^2 + \left( \frac{a_t}{a_x}\right)^2 \hat p^2 \equiv \hat m^2 + \hat c^2 \, \hat p^2 
    \,,
\end{align}
where we have defined the dimensionless speed of light 
\begin{align}
\label{eq:axatconv}
    \hat c = \frac{a_t}{a_x}
    \,.
\end{align}
On the lattice, the corresponding equation reads as
\begin{align}
\label{eq:disrel}
    \hat{\mathcal{E}}_k^2 =  \hat m^2 + \hat c^2 \, \hat p_k^2 + \hat b \,  \hat p_k^4 + \ldots\,.
\end{align}
Here the discretized lattice momenta are given by
\begin{align}
\label{eq:pn}
    \hat p_k = \frac{\pi k}{N}\,,
\end{align}
with $N$ being the total number of lattice sites and $0 \leq k < N$ is an integer, and $\hat{\mathcal{E}}_k$ is the energy of the lowest-lying lattice state with momentum $\hat p_k$\footnote{Note that in this notation, $\hat{\mathcal{E}}_0$ denotes the energy of the first excited state, corresponding to a boson with zero momentum, not the ground state energy.}.
The higher-order terms in $\hat p_k$ in the lattice dispersion relation arise due to the presence of higher-order operators in the Symanzik EFT. 
For a free lattice field theory, the dispersion relation would read
\begin{align}
    \hat{\mathcal{E}}_k^2 =  \hat m^2 + 4 \hat c^2 \sin^2\left(\hat p_k / 2\right) \,.
\end{align}
Expanding this in powers of $\hat p_k^2$, one can get an estimate of the size of the higher-order coefficients. 
One finds that for $\hat p_k \le 0.65$, the range of momenta used in the nominal fit, the terms beyond $\hat p_k^4$ in Eq.~\eqref{eq:disrel} are expected to be of order $10^{-4}$ or less.
From this lattice dispersion relation one can therefore determine the values $\hat m$ and $\hat c$ from a fit to the data pairs $\{\hat{\mathcal{E}}_k, \hat p_k\}$. The value of $\hat m$ can be converted to $a_t$ via
\begin{align}
    \hat m = M a_t
    \,,
\end{align}
and the spatial scale $a_x$ can then be obtained via Eq.~\eqref{eq:axatconv}, $Ma_x = Ma_t/\hat c$.
Here $Ma_x$ and $Ma_t$ are the spatial and temporal lattice spacings in units of $1/M$. Since $\hat c$ approaches its continuum value $1$ as the lattice spacing is reduced, $a_x$ and $a_t$ vanish together, and the continuum limit can be taken equivalently as $a_x\to0$ or $a_t\to0$. We express the lattice artifacts and the continuum extrapolation in terms of $Ma_t$.

Setting the scale through the dispersion relation requires extracting the lowest-lying energy $\hat{\mathcal{E}}_k$ of the eigenstates with fixed momentum $\hat p_k$. 
In this work, these energy levels were measured by computing the two-point correlator between lattice points labeled by $n$ and $N/2$
\begin{equation}
    C(n,\hat t) = \bra{\Omega} e^{i \hat{H} \hat t} L_n e^{-i \hat{H} \hat t} L_{N/2} \ket{\Omega} - \bra{\Omega} L_n \ket{\Omega} \bra{\Omega} L_{N/2} \ket{\Omega} \, ,
\end{equation}
where $\ket{\Omega}$ is the vacuum state and $L_n$ is the electric field operator at link $n$ defined in Eq.~\eqref{eq:gauss}. 
The correlator is computed in a separate simulation of the vacuum on a chain of $N=300$ sites, for every $\hat g$, Trotter step, and truncation, and this chain is not one of the lattices of Table~\ref{tab:ms_a}.
The momentum space correlator is defined by
\begin{equation}
    C(\hat p,\hat t) = \sum_n \cos\left(\hat p (n-N/2)\right) C(n,\hat t) \,,
\end{equation}
where we have omitted the subscript on the discrete momentum $\hat p$ (and will continue to do so).
Note that the relation~\eqref{eq:pn} for $\hat p_k$ is only correct in a theory with translational invariance or periodic boundary conditions.  
With open boundary conditions, as used in this work, translation invariance is not a symmetry of the lattice theory, giving deviations from Eq.~\eqref{eq:pn}. However, as long as one keeps the evolution time $\hat t$ small enough that a signal can only propagate over a fixed fraction of the volume, $C(\hat p,\hat t)$ will agree with the infinite-volume calculation up to corrections that are exponentially small in the volume. 
In practice, the evolution was stopped once a signal could propagate across $40\%$ of the lattice. 

\begin{figure}
\centering
\includegraphics[width=\linewidth]{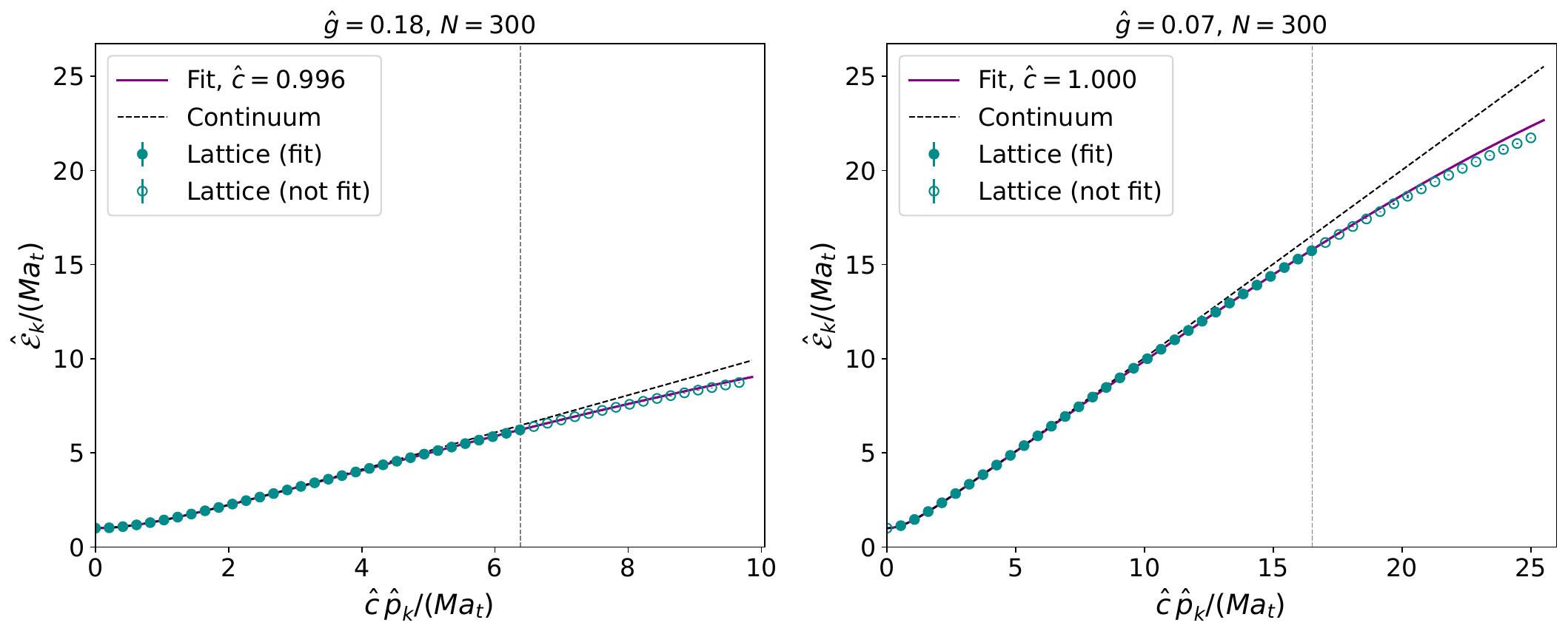}
\caption{Dispersion relation of the Schwinger boson measured from the vacuum electric-field correlator at $d \hat t=0.2$ on the $N=300$ reference lattice for $\hat{g}=0.18$ (left) and $\hat{g}=0.07$ (right). Filled points enter the fit of Eq.~\eqref{eq:disrel} with $\hat{p}\le0.65$ (dashed grey line), and open points are not fit. The solid line is the fit and the dashed line is the continuum dispersion relation $\hat{\mathcal{E}}_k=\sqrt{\hat m^2+\hat c^2\hat p_k^2}$.}
\label{fig:dispersion}
\end{figure}

The correlator can now be written as
\begin{equation}
    C(\hat p, \hat t) = \sum_{j}e^{-i \hat{\mathcal{E}}_{\hat p,j} \hat t} \bra{\Omega} \left(\sum_n \cos\left(\hat p (n-N/2)\right) L_n\right) \ket{\hat p,j} \bra{\hat p,j} L_{N/2} \ket{\Omega} \,,
    \label{eq:timecorrelator}
\end{equation}
where $j$ labels the $j$-th eigenstate in the momentum $\hat p$ sector. 
$C(\hat p, \hat t)$ is therefore given by a sum over the energy levels of eigenstates with momentum $\hat p$, and the energy of the single-boson state is given by the smallest energy in this sum. 
The frequencies in Eq.~\eqref{eq:timecorrelator} were extracted using the estimation of signal parameters via rotational invariance techniques (ESPRIT) algorithm~\cite{32276}. 
The uncertainty of the energy levels and its propagation to $Ma_t$, $\hat c$, and the error measures of Section~\ref{sec:method} are described in Appendix~\ref{sec:dt}. 
This procedure is essentially the same as that used to extract spectra in Euclidean lattice QCD, except it is applied to a Minkowski space correlator. 
Fig.~\ref{fig:dispersion} shows the dispersion relation computed at two of the couplings used in this work.
This procedure can be applied to a generic theory provided that one uses correlation functions of operators that have the same quantum numbers as the particle whose energy levels are being computed. In Euclidean lattice QCD, Prony and generalized eigenvalue methods~\cite{Fischer:2020bgv} and Lanczos methods~\cite{Wagman:2024rid} extract energies from imaginary time correlators in a similar manner.

The scale is determined separately for each Trotter step size. For simplicity, the reference calculation in the main text uses only $d \hat t=0.2$. The scales for the other Trotter steps are shown in Fig.~\ref{fig:mref_cref}, and the results at these steps are discussed in Appendix~\ref{sec:dt}.

\section{Continuum Extrapolation}
\label{sec:method}

This section explains how the extrapolation from the lattice results to the continuum level results is performed, and how the systematic uncertainties in the final answer are obtained.  
From the lattice results of the charge at each space-time point we extrapolate the smeared charge density to $a_x=0$ using three adjacent lattice spacings. 
For each lattice spacing, one converts the recorded space-time points labeled by lattice site $n$ and time-slice $r$ in units of $d\hat t$ into physical coordinates in units of $1/M$ through
\begin{align}
    \xi_n = (n-n_0) \, M a_x \,, \qquad \tau_r = r \, d\tau
    \,.
\end{align}
where $n_0=(N+1)/2$ denotes the center of the chain, and the values of $a_x$ and $a_t$ are the ones extracted through the scale setting procedure discussed in Section~\ref{sec:scale} and are different for different values of $\hat g$. 
Care needs to be taken to ensure that for each simulation with a different value of $\hat g$ one chooses the positions of the static charges on the lattice such that they all correspond to the same $\xi_{\rm c}$. 

The rescaling procedure described above results in the values 
\begin{align}
    \rho(\xi_n, \tau_r; a_x)
    \,,
\end{align}
for the local charge expectation for discrete space-time points.
These lattice results can be extrapolated to the continuum prediction 
\begin{align}
    \rho(\xi_n, \tau_r) = \lim_{a_x \to 0}\rho(\xi_n, \tau_r; a_x)
    \,.
\end{align}

One issue with the procedure outlined above is that the distribution $\rho(\xi, \tau)$ is not continuous in space and time. 
Since external charges are placed at an instant in time, we have discontinuities both in time at $\tau = 0$ and in space at the edge of the light-cone that can be reached from the external charges. 
Such discontinuities give rise to poorly behaved continuum extrapolations. 
For this reason, we work with a charge density that is smeared in both space and time
\begin{equation}
\bar{\rho}(\xi,\tau) = \frac{1}{Z_\xi(\xi)\,Z_\tau(\tau)}\int_0^{\tau_{\rm cut}}d\tau'\,G_{\sigma_\tau}(\tau-\tau')\sum_{n'=1}^{N}G_{\sigma_\xi}(\xi-\xi_{n'})\,\rho(\xi_{n'},\tau';a_x) \,, \qquad G_\sigma(u)=e^{-u^2/(2\sigma^2)} \,,
\label{eq:smear}
\end{equation}
where 
\begin{align}
    Z_\xi(\xi) = \sum_{n'=1}^{N}G_{\sigma_\xi}(\xi-\xi_{n'})\,, \qquad Z_\tau(\tau) = \int_{-\infty}^{\tau_{\rm cut}}d\tau'\,G_{\sigma_\tau}(\tau-\tau')
    \,.
\end{align}
Here $\sigma_\xi$ and $\sigma_\tau$ are the smearing widths in $\xi$ and $\tau$, $\rho(\xi_{n'},\tau';a_x)$ is the lattice charge density, interpolated linearly in $\tau'$ between the stored times and set to zero for $\tau'<0$, and $\tau_{\rm cut}$ is the end of the time range common to all lattices of a volume and all Trotter steps. Since $Z_\tau$ includes $\tau'<0$, the vanishing density before the static charges are inserted enters the average, and $\bar\rho$ is continuous in $\tau$. The smeared results of all lattices of a volume are evaluated at a common set of points in $\xi$ and $\tau$ (Appendix~\ref{sec:smearing_impl}). 
This is the quantity that can be directly compared to the analytical answer given in Eq.~\eqref{eq:continuum_density}, smeared with the same kernels. In this work we use $(\sigma_\xi,\sigma_\tau)=(0.5,0.5)$ in all results in the main text, and the dependence of the results on the smearing and its widths is discussed in Appendix~\ref{sec:smearing}.

\begin{figure}[htbp]
\centering
\includegraphics[width=\linewidth]{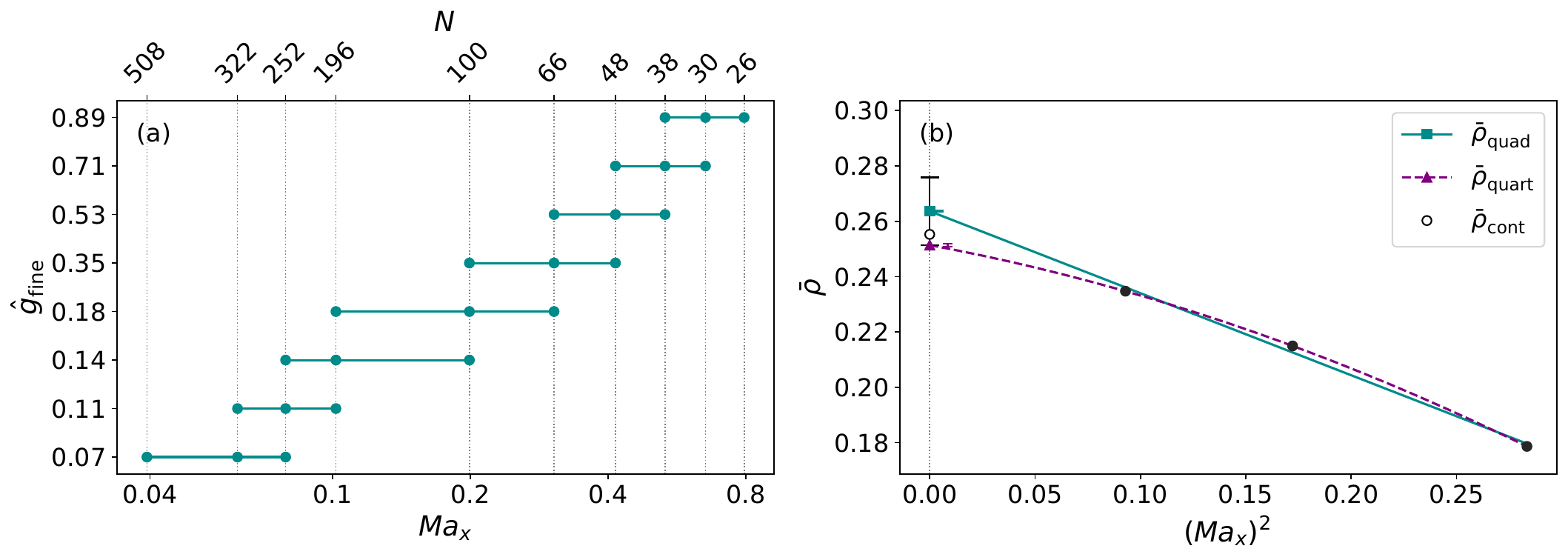}
\caption{Continuum extrapolation in windows of three lattices in the volume $ML=20$. (a) Lattice spacings of the windows, each labeled by the coupling $\hat g_{\rm fine}$ of its finest lattice. The upper axis gives the number of sites $N$. (b) Smeared charge density at $\xi=1.24$ and $\tau=1$ in the window $\hat g_{\rm fine}=0.53$, for $\xi_{\rm c}=1$ and $d\hat t=0.2$. The filled circles show the lattice results, the solid and dashed lines the quadratic and quartic fits of Eq.~\eqref{eq:fit_quad}, the square and triangle their intercepts $\bar{\rho}_{\rm quad}$ and $\bar{\rho}_{\rm quart}$, and the open circle the smeared continuum solution $\bar{\rho}_{\rm cont}$.}
\label{fig:windows}
\end{figure}

As discussed in Section~\ref{sec:model_hamiltonian}, the operators of odd dimension in the Symanzik effective Hamiltonian have vanishing coefficients, and the effect of the static charges that depends on the staggering sign is removed at first order by the average over $s$.
 Together with the symmetric weights of Eq.~\eqref{eq:rho_imp_model}, this implies that the smeared charge density has no $(M a_t)^3$ term, and the smeared lattice results are fit to
\begin{equation}
\bar{\rho}(\xi_n,\tau_r; a_x) = \bar{\rho}_0(\xi_n,\tau_r) + \bar{\rho}_2(\xi_n,\tau_r)\,(M a_t)^2  + \bar{\rho}_4(\xi_n,\tau_r)\,(M a_t)^4 
\,.
\label{eq:fit_quad}
\end{equation}
Each fit uses a window of three lattices that are adjacent in $\hat g$ within the same volume, as illustrated in  Fig.~\ref{fig:windows}. 
We perform two fits, a quartic fit with and a quadratic fit without the $(M a_t)^4$ term, where $\bar\rho_0$, $\bar\rho_2$, and $\bar\rho_4$ are fit coefficients at each space-time point. The intercept $\bar\rho_0$ is denoted $\bar\rho_{\rm quad}$ for the fit without and $\bar\rho_{\rm quart}$ for the fit with the quartic term. 
We take the result of the quadratic fit as the extrapolated continuum answer, and use the difference between the quadratic and quartic fits as the systematic uncertainty of the extrapolation, as also illustrated by Fig.~\ref{fig:windows}. 
\begin{align}
    \delta_{\rm sys} \bar{\rho}(\xi_n,\tau_r) = \bar{\rho}_{\rm quart}(\xi_n,\tau_r) - \bar{\rho}_{\rm quad}(\xi_n,\tau_r)
    \,.
\end{align}
We also define the difference between the extrapolated lattice result and the analytical continuum result $\bar \rho_{\rm cont}(\xi, \tau)$ as
\begin{align}
    \delta_{\rm true} \bar{\rho}(\xi_n,\tau_r) = \bar{\rho}_{\rm quad}(\xi_n,\tau_r) - \bar{\rho}_{\rm cont}(\xi_n,\tau_r)
    \,.
\end{align}

The procedure described above gives a continuum extrapolated value and a systematic uncertainty for every space-time point $(\xi_n, \tau_r)$. 
To obtain a single accuracy number for a given simulation, which is used as the accuracy target in Table~\ref{tab:accuracy}, we proceed as follows.
As a first step, we identify all space-time points for which a non-zero answer is possible, namely those points that lie inside the light cones of the two static charges,
\begin{equation}
\mathcal{H} = \left\{(\xi_n,\tau_r) \ : \ |\xi_n|\le \xi_{\rm c} + \tau_r\right\} \,.
\label{eq:hull}
\end{equation}
The set $\mathcal{H}$ of Eq.~\eqref{eq:hull} is restricted to points farther than $3\sigma_\xi$ from the ends of the finest lattice of the volume and with $\tau\le\tau_{\rm cut}-3\sigma_\tau$, so that the smearing kernel is not truncated (Appendix~\ref{sec:smearing_impl}).
For a difference $\Delta(\xi,\tau)$ between two charge densities, we then define the error $\delta[\Delta]$ as the RMS over the $N_{\mathcal{H}}$ space-time points in $\mathcal{H}$, normalized to the charge distribution at the static peak defined in Eq.~\eqref{eq:static_screening},
\begin{equation}
\delta[\Delta] = \frac{1}{\rho_{\rm peak}}\left[\frac{1}{N_{\mathcal{H}}}\sum_{(\xi_n,\tau_r)\in\mathcal{H}}|\Delta(\xi_n,\tau_r)|^2\right]^{1/2} \,, \qquad \rho_{\rm peak}=\frac{1-e^{-2\xi_{\rm c}}}{2} \,.
\label{eq:rms_norm}
\end{equation}
We denote the light-cone RMS of the two pointwise errors by $\delta_{\rm sys}\equiv\delta[\bar\rho_{\rm quart}-\bar\rho_{\rm quad}]$ and $\delta_{\rm true}\equiv\delta[\bar\rho_{\rm quad}-\bar\rho_{\rm cont}]$.

The window of three lattices is moved from the coarsest to the finest lattices of a volume. Each window is labeled by $\hat g_{\rm fine}$, the coupling of its finest member, which determines the smallest $a_x$ that enters the extrapolation. This is shown in Fig.~\ref{fig:windows}. In Sections~\ref{sec:untruncated} and~\ref{sec:truncated}, $\delta_{\rm true}$ and $\delta_{\rm sys}$ are shown as functions of $\hat g_{\rm fine}$, together with the errors of the single lattices, to determine the lattice spacings that are required for a given accuracy and whether $\delta_{\rm sys}$ is a reliable estimate of the true error.

\section{Untruncated Dynamics}
\label{sec:untruncated}

In this section, the procedure of Section~\ref{sec:method} is applied to the theory without a truncation of the electric field. The aim is to determine the lattice spacing that is required for a given accuracy of the charge density, and to test whether $\delta_{\rm sys}$ is a reliable estimate of the true error $\delta_{\rm true}$ of the continuum extrapolation.
All results in this section use $\xi_{\rm c}=1$, $d\hat t=0.2$, and the $ML=20$ lattice volume.

\begin{figure}
\centering
\includegraphics[width=\linewidth]{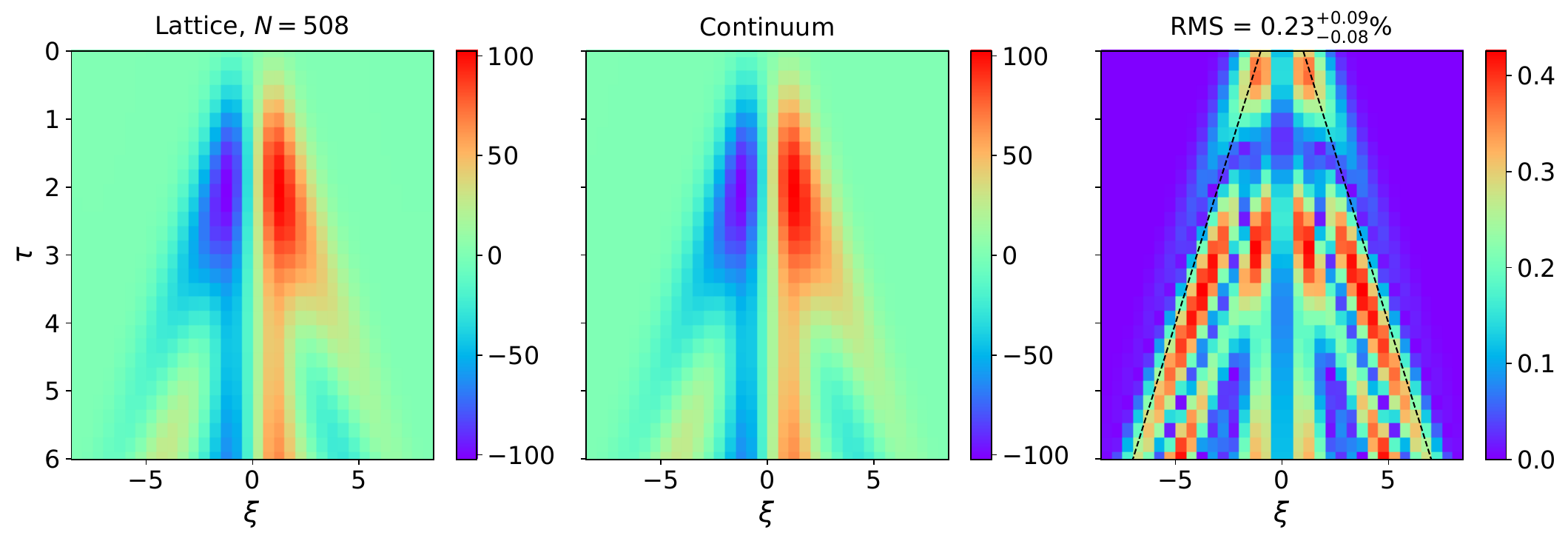}
\caption{Space-time charge density after a static charge quench with $\xi_{\rm c}=1$ for the finest lattice of volume $ML=20$, $N=508$ ($\hat g=0.07$), with $d\hat t=0.2$. The left panel is the smeared lattice charge density $\bar\rho$, the middle panel is the identically smeared continuum solution of Eq.~\eqref{eq:continuum_density}, and the right panel is the absolute difference. All are in $\%$ of the static peak. The dashed line marks the region inside the light cones of the charges.}
\label{fig:heatmap}
\end{figure}

Fig.~\ref{fig:heatmap} shows the smeared charge density on the finest lattice, $N=508$ with $M a_x=0.039$, together with the smeared continuum solution. 
After the charges are inserted, a screening cloud of the opposite charge forms around each of them. 
At the same time, bosons are radiated outward from the charges along their light cones, and they leave behind an oscillating charge density that approaches the static screening profile of Eq.~\eqref{eq:static_screening}~\cite{Iso:1988zi,Hebenstreit:2013baa,Buyens:2013yza}. 
The error is spread over the interior of the light cones without a dominant feature. Its largest values are found just outside the static charges at $\tau\approx3$ and in the outgoing radiation behind the light-cone fronts. On the light-cone fronts, where the unsmeared continuum solution is discontinuous, the error is of the same size as in the interior of the light cones. 
This shows that the smearing has removed the effect of the discontinuities, and that the remaining difference is a smooth lattice artifact of the type assumed in the continuum extrapolation.

\begin{figure}
\centering
\includegraphics[width=\linewidth]{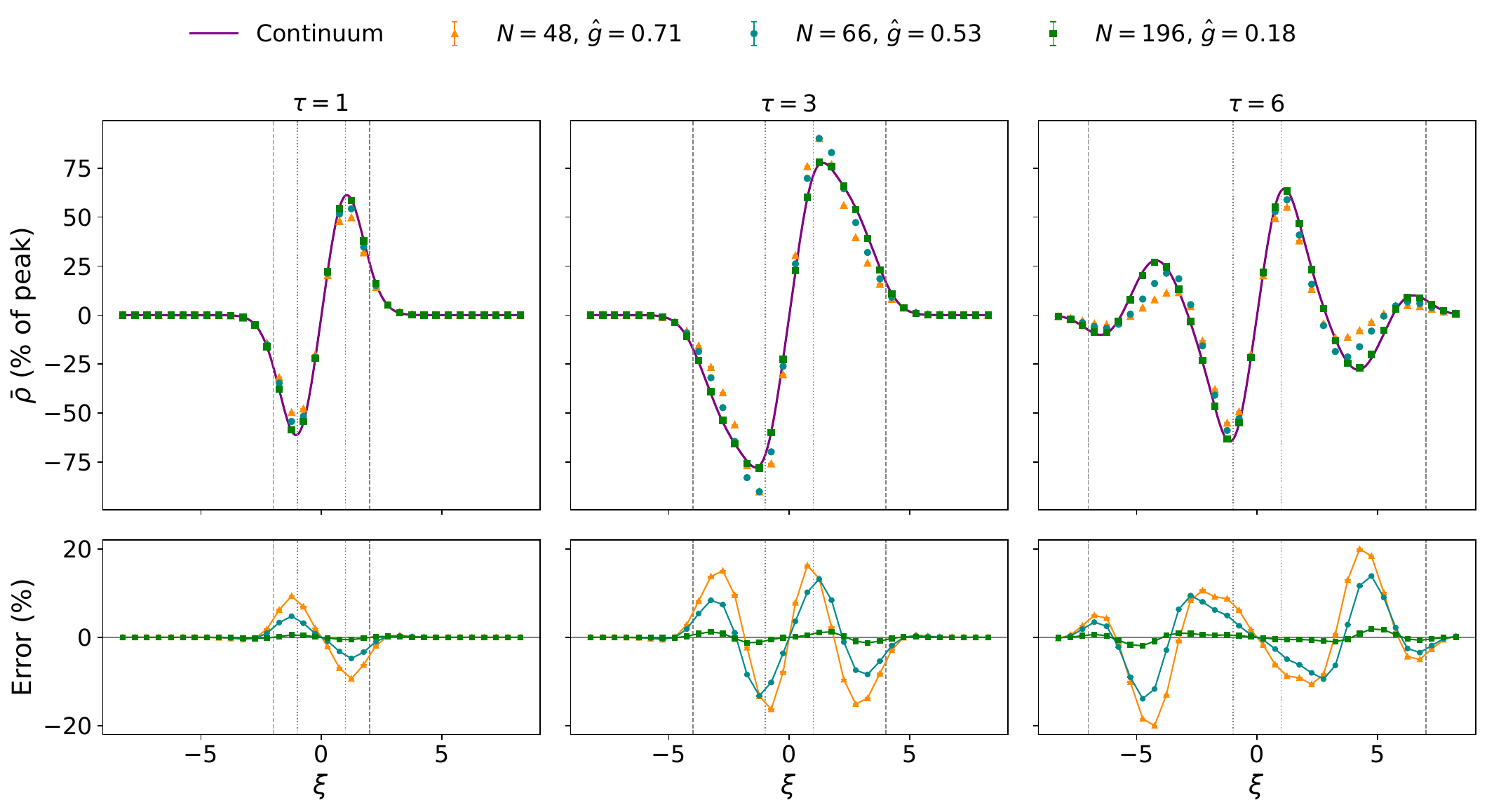}
\caption{Time slices of the smeared charge density at $\tau=1$, $3$, and $6$ for $N=48$, $66$, and $196$ ($\hat g=0.71$, $0.53$, and $0.18$) in volume $ML=20$ with $\xi_{\rm c}=1$ and $d\hat t=0.2$. The top row shows the lattice results (points) and the smeared continuum solution (line). The bottom row shows the lattice result minus the continuum solution. The dashed lines mark the light-cone edges, and the dotted lines mark the static charges. All quantities are in $\%$ of the static peak.}
\label{fig:slices}
\end{figure}

The error at larger lattice spacings is shown in Fig.~\ref{fig:slices} for $N=48$, $66$, and $196$ at three time slices. 
At $\tau=1$, the error is localized at the static charges, and on the two coarse lattices the screening clouds have a smaller amplitude than in the continuum. 
By $\tau=3$, the screening clouds on the two coarse lattices have overshot the continuum amplitude, so the largest errors are still at the static charges, and on the coarsest lattice an error of similar size has appeared in the outgoing radiation. 
By $\tau=6$, the largest errors have moved outward together with the radiated bosons. 
This is consistent with the dispersion relation of Fig.~\ref{fig:dispersion}, which falls below the continuum one at large $\hat p$, so that the high-momentum components of the radiation propagate more slowly on a coarse lattice and arrive later than in the continuum. 
As a result, on the coarse lattices the error is carried outward with the radiation.

\begin{figure}
\centering
\includegraphics[width=\linewidth]{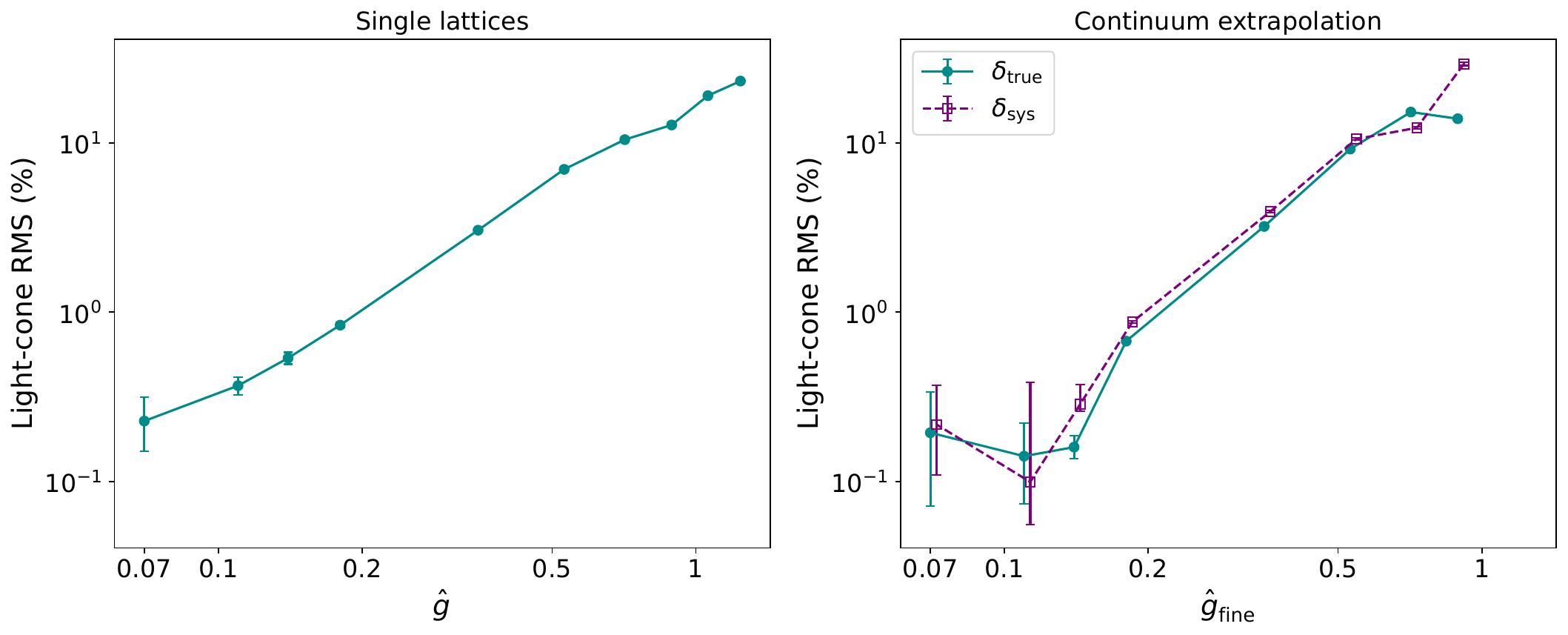}
\caption{Light-cone RMS error against the coupling $\hat g$ at $\xi_{\rm c}=1$ and $d\hat t=0.2$ in volume $ML=20$. Left: each of the ten lattices compared alone with the smeared continuum solution. Right: true error $\delta_{\rm true}$ and estimated systematic error $\delta_{\rm sys}$ of the continuum extrapolation over the eight windows of three adjacent lattices, plotted at the coupling of the finest member.}
\label{fig:singles_scan}
\end{figure}

The left panel of Fig.~\ref{fig:singles_scan} shows the RMS error of each lattice relative to the continuum prediction. 
The error roughly falls off as $\hat g^2$ as expected from a Symanzik EFT argument.

Note that on the finest lattices, the error decreases more slowly than $\hat g^2$. This is due to uncertainties from the scale-setting procedure, which limit the accuracy of the calculation.
The right panel of Fig.~\ref{fig:singles_scan} shows $\delta_{\rm true}$ and $\delta_{\rm sys}$ for every extrapolation window of three adjacent lattices. 
In every window, $\delta_{\rm sys}$ is of the same size as $\delta_{\rm true}$. 
This demonstrates that our estimate of the systematic error obtained by using different functional forms for the extrapolations provides a reliable estimate of the systematic errors in the lattice calculation. 
The same conclusion holds for a larger separation of the static charges, as shown in Appendix~\ref{sec:xisep}.
It is important to note that the continuum extrapolation does not always reduce the error relative to the finest lattice used in the extrapolation, and the main benefit of the extrapolation is obtaining an estimate of the systematic error. 
The resulting requirements for a given target accuracy based on these error estimates are summarized in Table~\ref{tab:accuracy}.

\section{Truncated Dynamics}
\label{sec:truncated}

In this section, the procedure of Section~\ref{sec:method} is applied to simulations in which the electric field is truncated to $|\ell_n|\le\Lambda$. 
A truncation of this kind is required to encode the gauge field in a finite number of qubits~\cite{Chandrasekharan:1996ih,Hackett:2018cel,Alexandru:2019nsa,Raychowdhury:2019iki,Ciavarella:2021nmj,Bauer:2021gek,Ji:2022qvr,Ciavarella:2024fzw,Fontana:2024rux,Ciavarella:2025bsg,Draper:2026kxu,Ciavarella:2025tdl,Modi:2026syn}. To maintain accuracy, $\Lambda$ must be increased as $\hat g\rightarrow0$ in the approach to the continuum limit. 
The naive extrapolation to the $\hat g\rightarrow0$ limit is unable to detect truncation errors, and in this section a diagnostic is introduced to determine the size of truncation errors. 
The untruncated simulations are used to determine the reliability of the diagnostic.

All results in this section use $\xi_{\rm c}=1$, $d\hat t=0.2$, and the $ML = 20$ volume. 
Simulations were performed with $\Lambda=1$, $2$, $3$, and $4$, and the untruncated simulations are used for comparison. On every lattice, the results at $\Lambda=4$ agree with the untruncated ones to about five digits, so $\Lambda=4$ is not shown separately. 
Note that this is faster convergence than suggested by arguments based on Hilbert space fragmentation, which already predicted a factorial rate of convergence~\cite{Ciavarella:2025tdl,Ciavarella:2025zqf}.

The truncation changes the spectrum of the theory, and therefore the scale. For each $\Lambda$, the scale is set with the procedure of Section~\ref{sec:scale}, i.e., from the dispersion relation of the truncated theory, and the number of sites and the positions of the static charges are chosen with the scale of that $\Lambda$, so that $ML$ and $\xi_{\rm c}$ are the same for every truncation. At $\Lambda=3$ and $\Lambda=2$, the computed mass scale differs from the untruncated theory by at most $0.5\%$. At $\Lambda=1$, the computed boson mass differs strongly from the untruncated one at small $\hat g$. The scales of all truncations are shown in Appendix~\ref{sec:trunc_scale}.

\subsection{Results at Fixed Values of \texorpdfstring{$\Lambda$}{Lambda}}
\label{sec:truncated_single}
\begin{figure}
\centering
\includegraphics[width=0.85\linewidth]{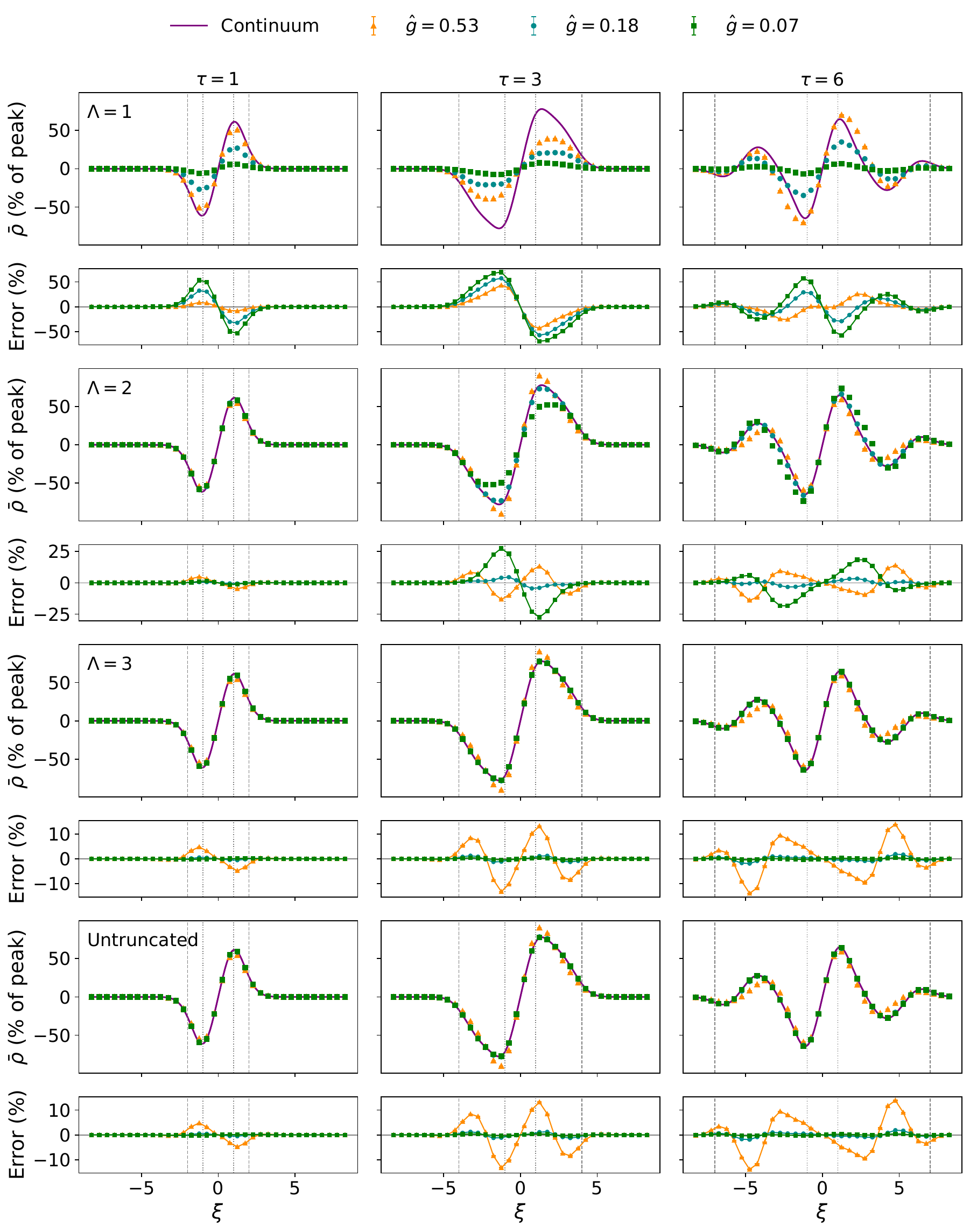}
\caption{Time slices of the smeared charge density after a static charge quench with $\xi_{\rm c}=1$ at $\tau=1$, $3$, and $6$ for the lattices of volume $ML=20$ with $\hat g=0.53$, $0.18$, and $0.07$ at $d\hat t=0.2$. From top to bottom, the pairs of rows are $\Lambda=1$, $2$, $3$, and the untruncated theory. The upper row of each pair shows the lattice results (points) and the smeared continuum solution (line), and the lower row shows the lattice result minus the continuum solution. The dashed lines mark the light-cone edges, and the dotted lines mark the static charges. All quantities are in $\%$ of the static peak.}
\label{fig:slices_trunc}
\end{figure}

Fig.~\ref{fig:slices_trunc} shows time slices of the smeared charge density on three lattices for each truncation. 
At $\Lambda=3$, the results cannot be distinguished from the untruncated ones on any of the three lattices. At $\Lambda=2$, the error at $\tau=1$ on the two coarser lattices is the same as in the untruncated theory, while on the finest lattice it is already several times larger. 
At later times, the error on the finest lattice grows. By $\tau=3$, the screening clouds around the static charges have a smaller amplitude than in the continuum, and near the charges the error is a sizable fraction of the static peak. 
At $\Lambda=1$, the charge density differs from the continuum solution at all times, and the difference is largest on the finest lattice.

\begin{figure}
\centering
\includegraphics[width=0.85\linewidth]{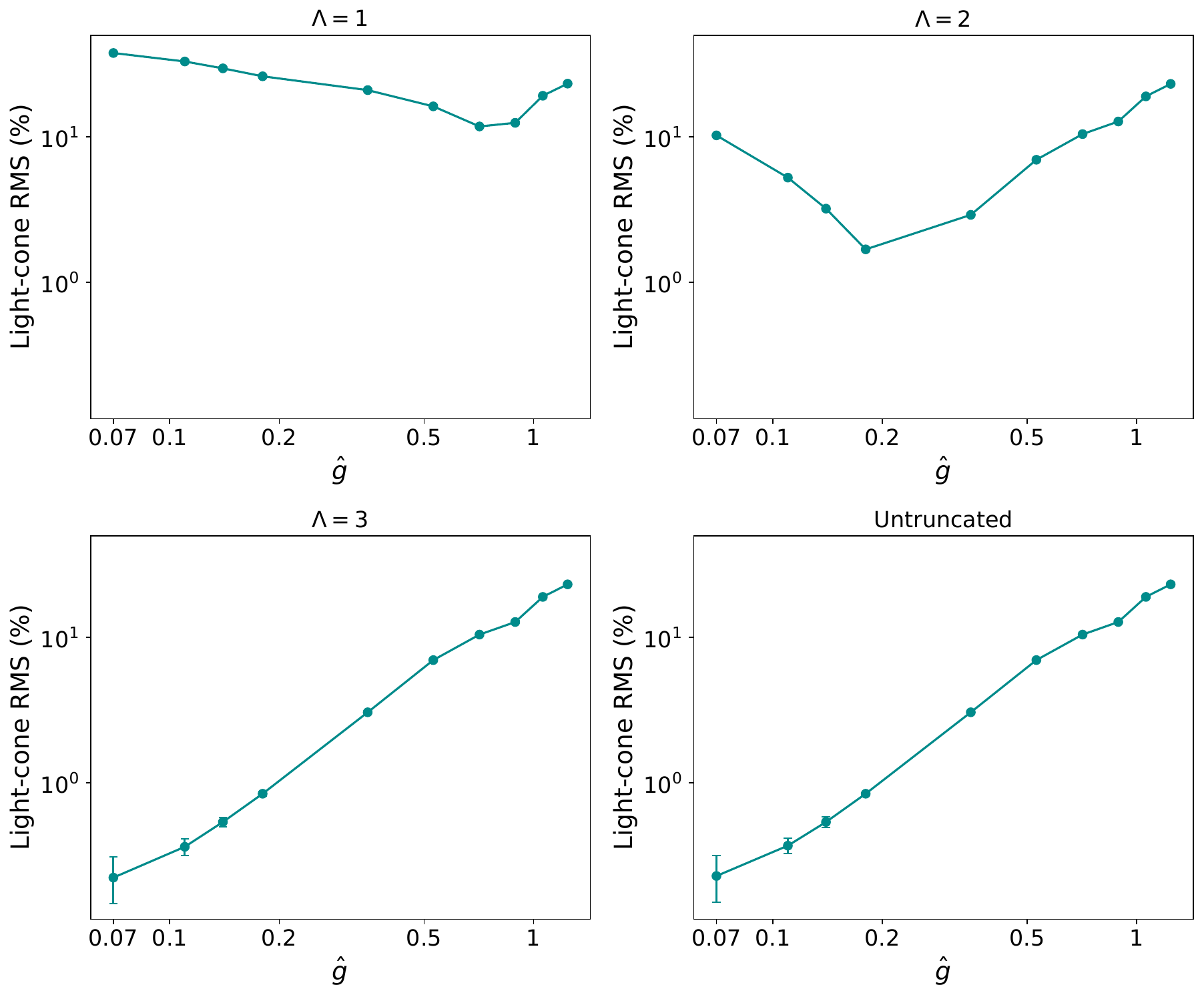}
\caption{Light-cone RMS error of each lattice of volume $ML=20$ compared alone with the smeared continuum solution at $\xi_{\rm c}=1$ and $d\hat t=0.2$, against the coupling $\hat g$. Each panel is one truncation $\Lambda$ or the untruncated theory, scored on its own grid with its own scale. The $y$ axis is logarithmic and shared by the panels.}
\label{fig:singles_trunc}
\end{figure}

The light-cone RMS error of each lattice and truncation is shown in Fig.~\ref{fig:singles_trunc}. In the untruncated theory, the error decreases monotonically as $\hat g$ is lowered. 
For $\Lambda=1$ and $\Lambda=2$, the error decreases with $\hat g$ until some turnaround point where the error begins to grow as $\hat g$ approaches zero. 
Effectively, for these $\Lambda$, there is a minimal lattice spacing that can be accurately simulated. As $\Lambda$ is increased, this turnaround point is pushed to smaller values of $\hat g$, which enables a closer approach to the continuum limit. The same growth of the required truncation toward weak coupling has been found in other formulations of U(1) and non-Abelian lattice gauge theories~\cite{Hackett:2018cel,Bauer:2021gek,Zache:2021ggw,Halimeh:2021ufh,Ciavarella:2025tdl,Draper:2026kxu,Haase:2020kaj,Modi:2026syn}. For $\Lambda=3$ and this separation of the static charges, no turnaround is observed at the lattice spacings used here.

\begin{figure}
\centering
\includegraphics[width=0.85\linewidth]{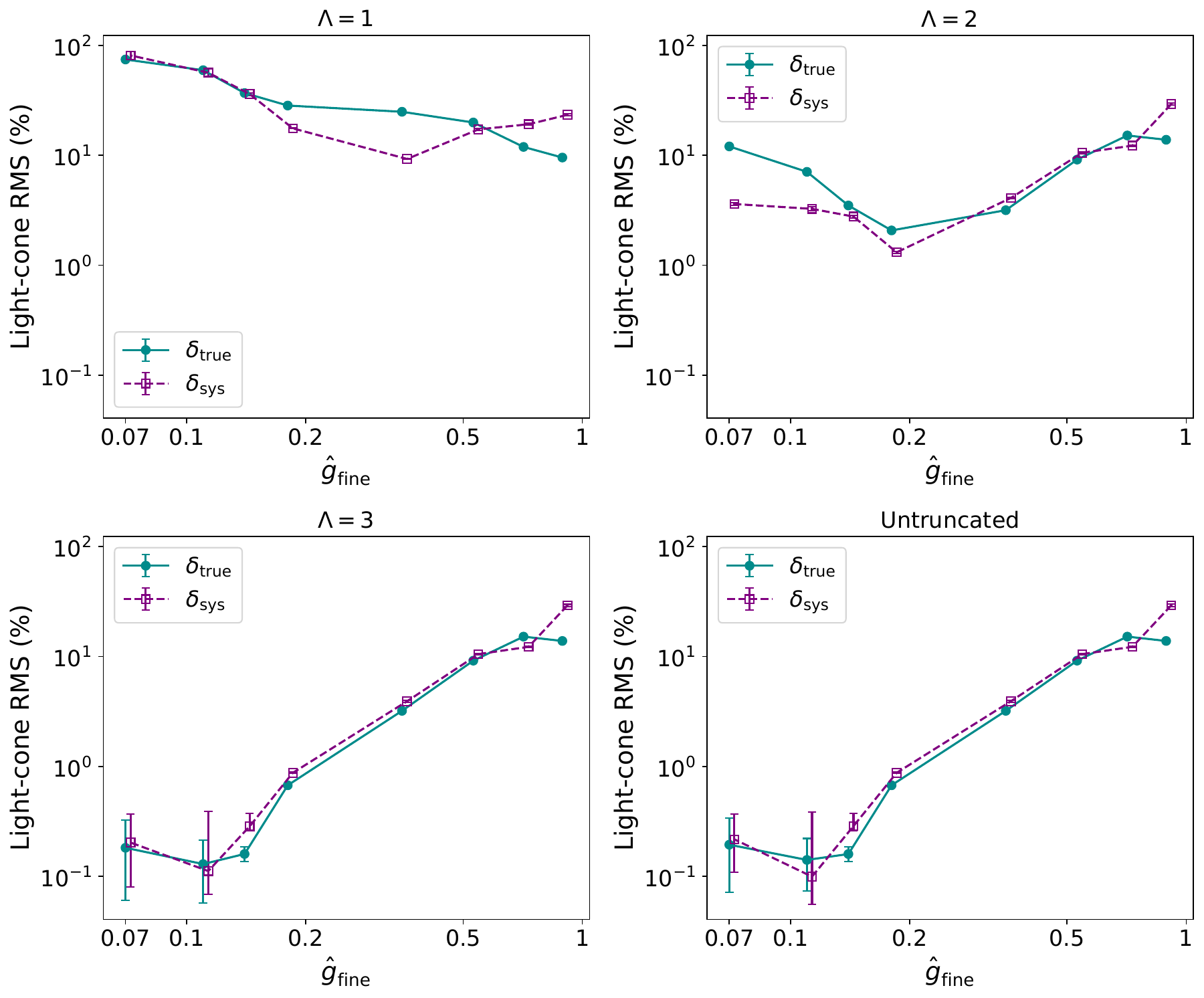}
\caption{True error $\delta_{\rm true}$ and estimated systematic error $\delta_{\rm sys}$ of the continuum extrapolation over the eight windows of three adjacent lattices in volume $ML=20$, at $\xi_{\rm c}=1$ and $d\hat t=0.2$, plotted at the coupling $\hat g_{\rm fine}$ of the finest member. Each panel is one truncation $\Lambda$ or the untruncated theory. The $y$ axis is logarithmic and shared by the panels.}
\label{fig:scan_trunc}
\end{figure}

As a next step, we perform the continuum extrapolation for fixed values of $\Lambda$, using the same procedure as in the untruncated theory. The results are shown in Fig.~\ref{fig:scan_trunc}. 
As expected from the results at a single value of $\hat g$, for $\Lambda = 1$ the continuum extrapolation is not well behaved, and using sets of lattices with smaller lattice spacing does not improve the results.
We therefore conclude that truncations with $\Lambda > 1$ are required for trustworthy results. 
For larger values of $\Lambda$, however, the continuum extrapolation is well behaved, and with $\Lambda = 2$ one can reach systematic extrapolation uncertainties of about $1\%$ for $\hat g_{\rm fine}=0.18$, while at this separation of the static charges, $\Lambda = 3$ reproduces the untruncated results within the extrapolation uncertainty. 

\subsection{Convergence in \texorpdfstring{$\Lambda$}{Lambda} and Systematic Truncation Uncertainty}
\label{sec:truncated_conv}
We now discuss systematic uncertainties arising from the truncation. 
This can be done by repeating each simulation at $\Lambda+1$ on the same physical volume, similar to what has been done in other Hamiltonian lattice simulations~\cite{Buyens:2013yza,Pichler:2015yqa,Buyens:2016hhu,Ciavarella:2025tdl}. 
The systematic uncertainty for a simulation with $\Lambda$ is then determined by the difference between its results and those with $\Lambda+1$
\begin{equation}
\delta_\Lambda = \delta\left[\bar{\rho}_\Lambda-\bar{\rho}_{\Lambda+1}\right] \,,
\label{eq:delta_lambda}
\end{equation}
where $\bar{\rho}_\Lambda$ is the smeared charge density at truncation $\Lambda$, each in the units of its own scale, and the norm is that of Eq.~\eqref{eq:rms_norm}. To compare different truncations point by point, all of them are evaluated on the same grid of $(\xi,\tau)$ points.

\begin{figure}
\centering
\includegraphics[width=\linewidth]{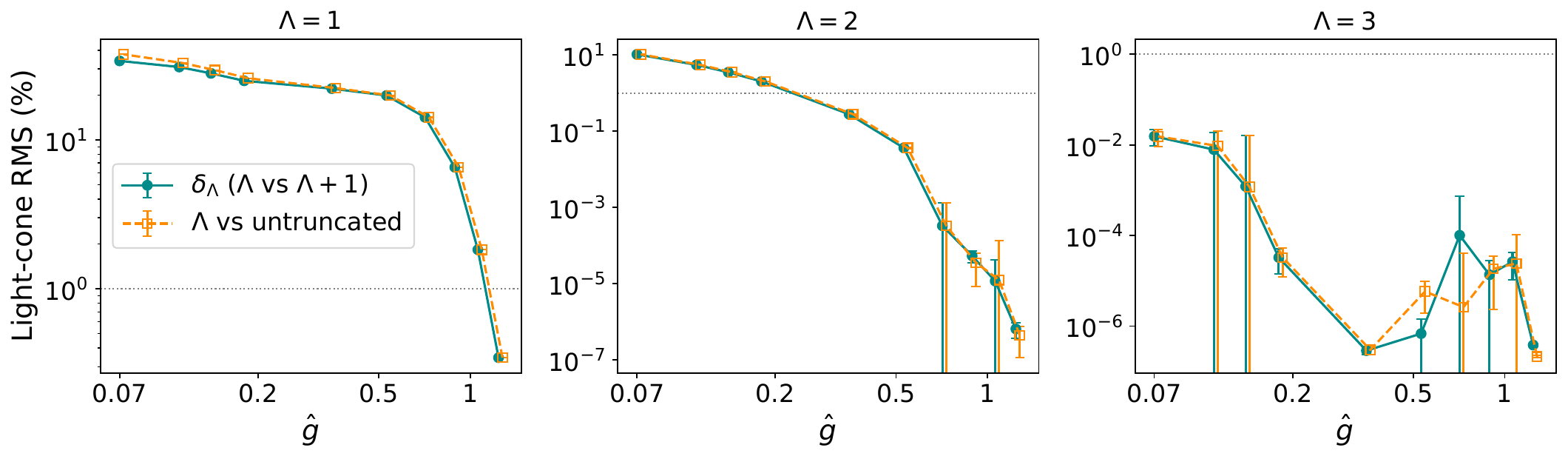}
\caption{Convergence in the truncation $\Lambda$ on each lattice of volume $ML=20$ at $\xi_{\rm c}=1$ and $d\hat t=0.2$, against the coupling $\hat g$. The circles are $\delta_\Lambda$ of Eq.~\eqref{eq:delta_lambda}, the light-cone RMS difference between the smeared charge densities at $\Lambda$ and $\Lambda+1$, and the open squares are the light-cone RMS difference between $\Lambda$ and the untruncated theory. The dotted line marks the cut of $1\%$. Both quantities are in $\%$ of the static peak.}
\label{fig:trunc_conv}
\end{figure}

\begin{figure}
\centering
\includegraphics[width=0.6\linewidth]{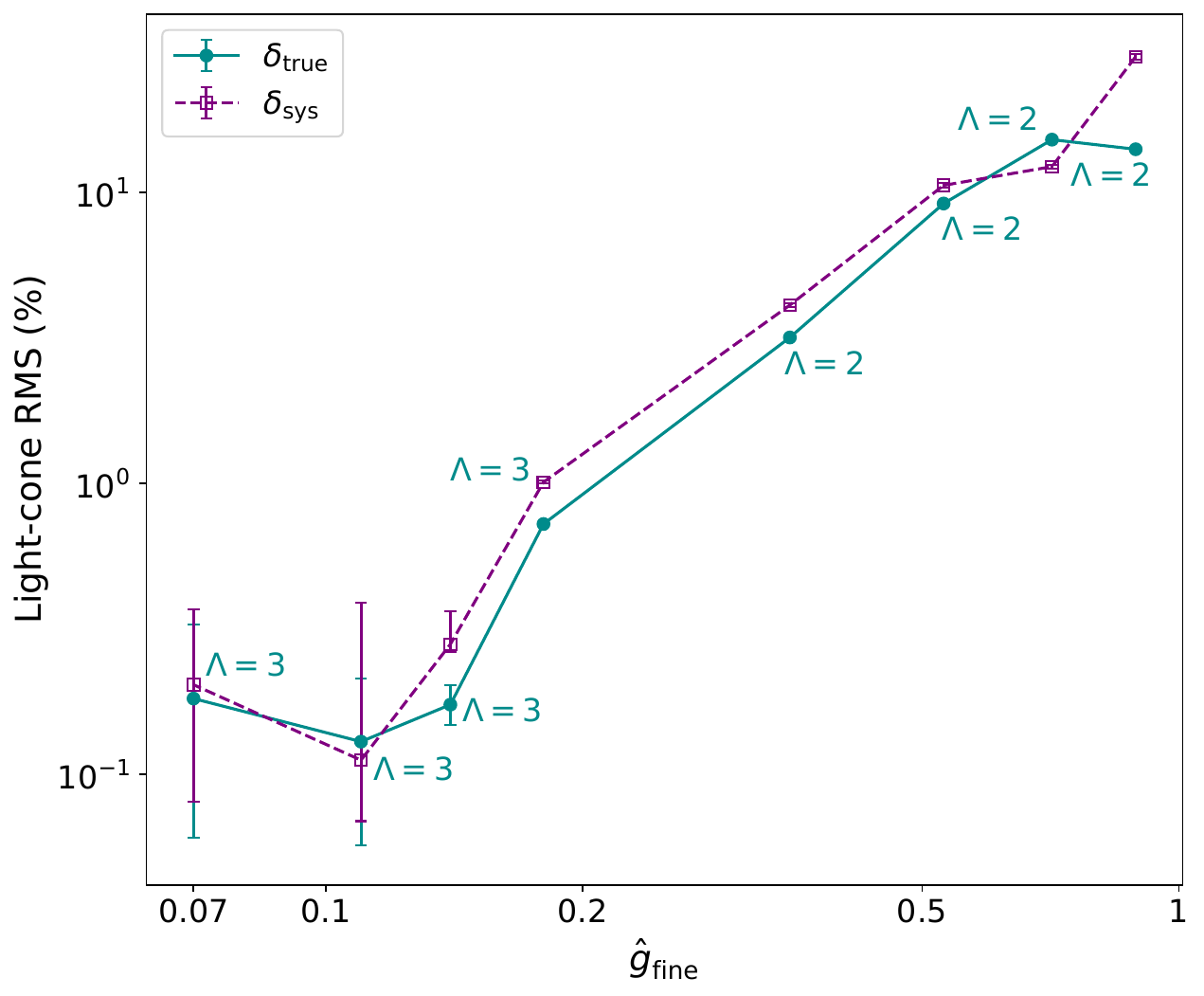}
\caption{True error $\delta_{\rm true}$ and estimated systematic error $\delta_{\rm sys}$ of the continuum extrapolation over the eight windows of three adjacent lattices in volume $ML=20$, at $\xi_{\rm c}=1$ and $d\hat t=0.2$, with the truncation chosen separately at each $\hat g$ as the smallest $\Lambda$ with $\delta_\Lambda\le1\%$. The points are plotted at the coupling $\hat g_{\rm fine}$ of the finest member, and each is labeled with the largest $\Lambda$ among the three lattices of its window.}
\label{fig:scan_trunc_adaptive}
\end{figure}

Fig.~\ref{fig:trunc_conv} compares $\delta_\Lambda$ with the true truncation error $\delta[\bar{\rho}_\Lambda-\bar{\rho}_{\rm untr}]$ on every lattice. At this separation, $\delta_\Lambda$ is close to the true truncation error on every lattice, and for a larger separation this holds for every $\Lambda$ that satisfies the cut $\delta_\Lambda\le1\%$ used below (see Appendix~\ref{sec:xisep}). This is due to the rapid convergence of the truncated electric basis. Therefore, $\delta_\Lambda$ can be used as a proxy for the truncation error. 
Calculations can be performed by only using $\Lambda$ values that have converged for each value of $\hat g$. 
Note that convergence must be checked for each value of $\hat g$, and different $\hat g$ will converge at different values of $\Lambda$. 
Once the truncation convergence has been checked for each value of $\hat g$, the continuum extrapolation can be performed in the same manner as in the untruncated theory.
Fig.~\ref{fig:scan_trunc_adaptive} shows the result of this procedure. At each $\hat g$, the smallest $\Lambda$ with $\delta_\Lambda\le1\%$ is used, and the continuum extrapolation of Section~\ref{sec:method} is performed on this set of lattices. 
The resulting $\delta_{\rm true}$ and $\delta_{\rm sys}$ agree with those of the untruncated theory in every window.

\section{Discussion}
\label{sec:discussion}

In this work, a procedure for obtaining continuum predictions with estimated systematic uncertainties from real-time Hamiltonian lattice simulations has been developed and tested on the massless Schwinger model. In this theory, the response of the vacuum to a pair of static charges is known analytically~\cite{Schwinger:1962tp,Coleman:1975pw,Iso:1988zi}, so the true error of every lattice result and of every continuum extrapolation could be computed and compared with the uncertainty that was estimated from the lattice data alone. The procedure used to estimate the systematic uncertainties does not rely on knowing the exact solution. The procedure consists of the following steps.
\begin{enumerate}
\item The temporal and spatial scales, $a_t$ and $a_x$, are set from the dispersion relation of the boson, measured in the same Trotterized evolution that is used for the observables, separately for each Trotter step. In this way, the Trotter step is treated as a temporal lattice spacing, and its renormalization of the boson mass and the speed of light is included in the scale~\cite{Carena:2021ltu,Morningstar:1999rf,Carena:2022hpz,Kane:2025ybw}.
\item The lattice results are smeared with a Gaussian kernel in space and time~\cite{Luscher:2010iy}.
\item  The convergence in the electric field truncation is checked on every lattice by comparing simulations at $\Lambda$ and $\Lambda+1$. The smallest $\Lambda$ meeting the convergence criterion is used in the continuum extrapolation.
\item The continuum extrapolation for a given observable $o$ is performed separately at each space-time point with a fit of the form $o_0+o_2 (M a_t)^2$ to three adjacent lattice spacings at fixed physical volume~\cite{Symanzik:1983dc,Dempsey:2022nys}. 
For the charge density, the leading artifacts are $\mathcal{O}((M a_t)^2)$ after the mass shift and the average over the staggering sign, and Appendix~\ref{sec:observables} shows that the form of the leading artifacts must be checked for each observable.
\item The systematic uncertainty of the extrapolation, $\delta_{\rm sys}$, is the change in the extrapolated value when an $(M a_t)^4$ term is added to the fit, which is the first correction beyond $(M a_t)^2$ after the mass shift, the average over the staggering sign, and the scale setting. 
\end{enumerate}
The extrapolation performed in this procedure allows one to estimate the systematic uncertainty describing the deviation from continuum physics. We have shown that the systematic uncertainties determined in this way give a reliable estimate of the difference between the extrapolated lattice result and the analytical answer, which is known in the massless Schwinger model. 
Applying this procedure requires one to know the leading functional form of the lattice error, which can be determined from a Symanzik effective Hamiltonian~\cite{Steffens:2026doc,Urbach:2026tku}. 
Note that the convergence in the truncation depends on the state, as shown in Appendix~\ref{sec:xisep} for a larger separation of the static charges, and we expect it to depend on the observable as well. 
This requires convergence to be checked in each simulation.

None of the steps listed above uses properties that are specific to the massless Schwinger model. 
Therefore, the procedure should be applicable to general simulations of non-Abelian gauge theories where no analytic prediction exists~\cite{Klco:2019evd,Atas:2021ext,Ciavarella:2021nmj,Farrell:2022wyt,Kaji:2026znd,Cogburn:2026aqy,Grieninger:2026war}. 
In higher spatial dimensions, truncation of the gauge field is necessary and the procedure introduced here can be used to estimate the systematic error~\cite{Raychowdhury:2019iki,Ciavarella:2021nmj,Bauer:2021gek,Ji:2022qvr,Ciavarella:2024fzw,Ciavarella:2024cyt,Assi:2024pdn,Fontana:2024rux,Ciavarella:2025bsg,Balaji:2025yua,Jakobs:2025rvz,Draper:2026kxu,Chen:2026hnh,Ciavarella:2025tdl,Modi:2026syn,Burbano:2024uvn,Raychowdhury:2018osk}. 
The convergence to the continuum can be enhanced through the use of improved Hamiltonians~\cite{Ciavarella:2023mfc,Illa:2025njz,Illa:2025dou,Carena:2022kpg} that systematically remove lattice spacing artifacts. 
On quantum hardware, device noise and error mitigation~\cite{Temme:2016vkz,Li:2016vmf,Endo:2018dtx,Kandala:2018kwe,He:2020udd,Pascuzzi:2021mhw,Urbanek:2021oej,Nachman:2019zfw,Hicks:2020sbj,Hicks:2021uvm,Bravyi:2020bpr,Maciejewski:2019jor,Wallman:2015uzh,ARahman:2022tkr,Farrell:2024fit,Tomlinson:2026bfq,Cai:2022rnq} introduce an additional uncertainty, and it will have to be combined with the systematic uncertainties of the continuum extrapolation~\cite{Zhou:2026ncw}. 
This will enable the use of quantum computers to study the real-time dynamics of gauge theories with a full accounting of systematic errors.

\begin{acknowledgments}
We would like to thank Martin Savage for useful  discussions.
This work was supported by the US DOE and other Agencies, from 
the U.S. Department of Energy (DOE), Office of Science under contract DE-AC02-05CH11231,  through Quantum Information Science Enabled Discovery (QuantISED) for High Energy Physics and Outpost (KA2401032) and 
by the U.S. Department of Energy, Office of Science, National Quantum Information Science Research Centers, Quantum Systems Accelerator (Award No. DE-SCL0000121). Additional support is acknowledged from the U.S. Department of Energy, Office of Science, Office of Nuclear Physics, InQubator for Quantum Simulation (IQuS) under Award Number DOE (NP) DE-SC0020970.
The authors acknowledge usage of Claude and ChatGPT for assistance with developing numerical simulations and helping with the writing, especially the appendices.
This research used resources of the National Energy Research Scientific Computing Center, a U.S. Department of Energy Office of Science User Facility, using NERSC award DDR-ERCAP0038967. This work was also supported, in part, by the Department of Physics and the College of Arts and Sciences at the University of Washington.
\end{acknowledgments}

%=====================================================================
\newpage
\appendix
\onecolumngrid

\section{Lattice Artifacts and the Improved Charge Density}
\label{sec:artifacts}

This appendix derives the two statements about lattice artifacts that are used in Sections~\ref{sec:model_hamiltonian} and~\ref{sec:model_observable}. In all appendices, $\xi=Mx$ and $\tau=Mt$ are position and time in units of $1/M$, the static charges sit at $\xi=\mp\xi_{\rm c}$, and $Ma_x$ and $Ma_t$ are the spatial and temporal lattice spacings in units of $1/M$. The first is that the improved charge density of Eq.~\eqref{eq:rho_imp_model} has no $\mathcal{O}(M a_x)$ artifact. The second is that the coupling of the static charges to the lattice fermions affects the observables at $\mathcal{O}((M a_t)^2)$, and that its first-order effect is removed by the average over the staggering sign $s$. The analysis is a tree-level Symanzik expansion~\cite{Symanzik:1983dc} of the lattice operators. The same method is applied to the other observables of this work in Appendix~\ref{sec:observables}.

All lattice operators in this appendix are in lattice units, as in Eq.~\eqref{eq:H}. The continuum fields vary on the scale $1/M$. Therefore, each factor of $M a_x$ that multiplies a continuum field or one of its spatial derivatives counts as one power of $M a_x$. Since $\hat g=\sqrt{\pi}\,Ma_t$ at leading order, $\hat g^2$ is $\mathcal{O}((M a_t)^2)$.

\subsection{Smooth and Staggered Parts}
\label{sec:artifacts_stag}
With staggered fermions~\cite{Kogut:1974ag,Susskind:1976jm}, the two components of the continuum Dirac field sit on alternating sites, and the staggering sign $s$ determines which component sits on the even sites. Therefore, the expectation value of a lattice operator generally contains a part that alternates in sign from one site to the next. To separate this part, every lattice operator $A_n$ on the sites or on the links is written as
\begin{equation}
A_n = A^{\rm sm}_n + s\,(-1)^n\,A^{\rm st}_n \,.
\label{eq:smooth_stag}
\end{equation}
Eq.~\eqref{eq:smooth_stag} defines the two parts. For a pair of neighboring sites, the smooth part $A^{\rm sm}_n$ is the half-sum of the values on the two sites, and the staggered part $A^{\rm st}_n$ is their half-difference, multiplied by $s\,(-1)^n$. The factor $s$ is included so that $A^{\rm st}_n$ is the same for both staggering signs at leading order. The physical input is that both parts vary smoothly on the scale $1/M$ in states of low energy. A difference of either part between neighboring sites is then smaller than the part itself by one power of $Ma_x$.

The chiral condensate on site $n$ is $\Sigma_n=s\,(-1)^nZ_n/2$, which is the operator that multiplies $\hat m_{\rm lat}$ in Eq.~\eqref{eq:H}. With Eq.~\eqref{eq:gauss}, it is related to the charge by
\begin{equation}
\Sigma_n = s\,(-1)^n\,Q_n - \frac{1}{2} \,.
\label{eq:Sigma_lat}
\end{equation}
Therefore, the staggered part of the charge is $Q^{\rm st}_n=\frac{1}{2}+\Sigma^{\rm sm}_n$, and the bare charge alternates with an amplitude of order one even in the vacuum. The smooth densities $Q^{\rm sm}_n$ and $\Sigma^{\rm sm}_n$ are densities per site, so they are $\mathcal{O}(M a_x)$. Since $Z_n^2=1$, the square of the charge is
\begin{equation}
Q_n^2 = \frac{1}{2} + \Sigma_n \,,
\label{eq:Q2}
\end{equation}
which is used below and in Appendix~\ref{sec:observables}.

The continuum limit of an observable is given by its smooth part. The staggered part is a lattice artifact that can be of the same order as the signal, since the parity of the site closest to a given $\xi$ changes from one lattice spacing to the next. A lattice operator is therefore free of $\mathcal{O}(a_x)$ artifacts if its smooth part has no correction of this order and its staggered part is suppressed to $\mathcal{O}(a_x^2)$. Three mechanisms suppress a staggered part in this work. The first is the construction of the operator, as for the charge density below. The second is the average over $s$, which is discussed in Section~\ref{sec:artifacts_avg}. The third is the smearing of Appendix~\ref{sec:smearing}. A Gaussian of width $\sigma_\xi$, the spatial smearing width, multiplies a component that alternates from site to site by $2e^{-\pi^2\sigma_\xi^2/[2(M a_x)^2]}$, up to corrections that are exponentially smaller. This factor decreases faster than any power of the lattice spacing. However, it is not small on the coarsest lattices, where $Ma_x$ is comparable to $\sigma_\xi$. Additionally, this suppression requires that the staggered part itself varies smoothly.

\subsection{Improved Charge Density}
\label{sec:artifacts_rho}
The improved charge density of Eq.~\eqref{eq:rho_imp_model} is the expectation value of the operator $\rho_n=\frac{1}{2}Q_n+\frac{1}{4}(Q_{n-1}+Q_{n+1})$. Inserting Eq.~\eqref{eq:smooth_stag} gives
\begin{equation}
\rho_n = Q^{\rm sm}_n + \frac{1}{4}\left(Q^{\rm sm}_{n+1}-2Q^{\rm sm}_n+Q^{\rm sm}_{n-1}\right) - \frac{s\,(-1)^n}{4}\left(Q^{\rm st}_{n+1}-2Q^{\rm st}_n+Q^{\rm st}_{n-1}\right) \,.
\label{eq:rho_imp}
\end{equation}
The kernel $[\frac{1}{4},\frac{1}{2},\frac{1}{4}]$ is symmetric about site $n$, so the correction to the smooth part is a second difference, which is $\mathcal{O}((M a_x)^2)$ relative to $Q^{\rm sm}_n$. The kernel also vanishes on an alternating function, so the staggered part enters only through its second difference, which is $\mathcal{O}((M a_x)^2)$ as well. In contrast, the sum of the charges on two neighboring sites reduces the staggered part only to a first difference. This sum is also centered on a link, and assigning it to a site shifts its position by half of a lattice spacing, which is an $\mathcal{O}(M a_x)$ artifact.

\subsection{Static Charges}
\label{sec:artifacts_static}
The static charges introduce lattice artifacts through their coupling to the fermions. To identify this coupling, the electric energy is written in terms of the field at the sites, $\tilde{L}_n=\frac{1}{2}(L_{n-1}+L_n)$, with $L_0=L_N=0$ in the sector of vanishing total charge. On each site,
\begin{equation}
\frac{1}{2}\left(L_{n-1}^2+L_n^2\right) = \tilde{L}_n^2 + \frac{1}{4}\left(L_n-L_{n-1}\right)^2 \,.
\end{equation}
By Eq.~\eqref{eq:gauss}, $L_n-L_{n-1}=Q_n+q_n$, where $q_n=\ell^{\rm bg}_n-\ell^{\rm bg}_{n-1}$ is the static charge on site $n$ and $\ell^{\rm bg}_0=\ell^{\rm bg}_N=0$. Summing over the sites and using Eqs.~\eqref{eq:Sigma_lat} and~\eqref{eq:Q2} gives
\begin{equation}
\hat{H} = \hat{H}_{\rm Kin} + \frac{\hat g^2}{2}\sum_{n=1}^{N}\tilde{L}_n^2 + \left(\hat m_{\rm lat}+\frac{\hat g^2}{8}\right)\sum_{n=1}^{N}\Sigma_n + s\,\hat{H}_\Sigma \,, \qquad \hat{H}_\Sigma = \frac{\hat g^2}{4}\sum_{n=1}^{N}(-1)^n\,q_n\,\Sigma_n \,,
\label{eq:H_bg}
\end{equation}
up to a constant. The second term is the electric energy of the field at the sites, and it contains the physical coupling of the static charges to the charge density. The third term vanishes for $\hat m_{\rm lat}=-\hat g^2/8$. Its $\frac{\hat g^2}{8}$ part is the shift of the fermion mass by the electric term found in Ref.~\cite{Dempsey:2022nys}, so the mass shift of Section~\ref{sec:model_hamiltonian} and the coupling of the static charges to the condensate follow from the same identity.

The last term of Eq.~\eqref{eq:H_bg} couples each static charge to the chiral condensate on the sites that carry it, and it is a lattice artifact. For a static charge $\pm1$ that is distributed over sites $n$ and $n+1$ with weights $1-w$ and $w$, as in Fig.~\ref{fig:setup}, the smooth part of the condensate contributes
\begin{equation}
\pm\,s\,(-1)^n\left(1-2w\right)\frac{\hat g^2}{4}\,\Sigma^{\rm sm}_n
\label{eq:H_Sigma}
\end{equation}
to $s\hat{H}_\Sigma$ at leading order. The two staggering signs shift the fermion sublattices by one site relative to the static charges, which is the origin of the factor $s\,(-1)^n$ in Eq.~\eqref{eq:H_Sigma}. Since $\hat g^2$ is $\mathcal{O}((M a_t)^2)$, the effect of this coupling on the observables is $\mathcal{O}((M a_t)^2)$. Its sign depends on the sublattice of site $n$, and its size depends on $w$. Therefore, it changes irregularly from one lattice to the next.

After the subtraction of the charge-free evolution, every observable is confined to the light cones of the static charges. The Hamiltonians with and without the static charges differ by $\hat g^2\sum_n\ell^{\rm bg}_n\ell_n$ up to a constant, which contains only the links between the static charges. The operator $\ell_n$ commutes with $Z_{n'}$ on every site and with the hopping term on every link other than $n$, so the difference acts locally on the links between the charges. Therefore, after the subtraction, every observable is exponentially small outside of a lattice light cone of the static charges~\cite{Lieb:1972wy}. The open boundaries have no effect on the observables until the light cones reach them, and each simulation is stopped at this time.

\subsection{Average over the Staggering Sign}
\label{sec:artifacts_avg}
The two staggering signs are related exactly. The global spin flip $\prod_nX_n$ maps $Z_n\to-Z_n$ and $Y_n\to-Y_n$, and it leaves the hopping term invariant. It maps $Q_n$ at sign $s$ to $-Q_n$ at sign $-s$, and therefore it maps the Hamiltonian with $(s,\ell^{\rm bg})$ onto the Hamiltonian with $(-s,-\ell^{\rm bg})$. It also maps the vacuum, each factor of the Trotter step in Eq.~\eqref{eq:trotter}, and the projector $P_\Lambda$ onto their counterparts. Therefore, the expectation value of every observable satisfies
\begin{equation}
\langle A_n\rangle_{-s,\,\ell^{\rm bg}} = \eta_A\,\langle A_n\rangle_{s,\,-\ell^{\rm bg}} \,,
\label{eq:spin_flip}
\end{equation}
where $\eta_A=\pm1$ is the sign of $A_n$ under the spin flip. In the continuum, charge conjugation changes the sign of the static charges, and $\eta_A$ is the charge-conjugation parity of the observable. For the charge density, $\eta_\rho=-1$. Eq.~\eqref{eq:spin_flip} shows that the average over $s$ at fixed $\ell^{\rm bg}$ keeps the part of the lattice result that has the same parity under $\ell^{\rm bg}\to-\ell^{\rm bg}$ as the continuum observable, and removes the rest exactly. The first-order contribution of Eq.~\eqref{eq:H_Sigma} has the opposite parity and is removed. Inserting Eq.~\eqref{eq:smooth_stag} into Eq.~\eqref{eq:spin_flip} shows that a staggered part is removed at leading order if its parity is opposite to $\eta_A$, where the dependence of $A^{\rm st}_n$ on $s$ is neglected.

Together with the one-site translation symmetry at $\hat m_{\rm lat}=-\hat g^2/8$ (Section~\ref{sec:model_hamiltonian}), which removes the operators of odd dimension from the Symanzik effective Hamiltonian, the average over $s$ and the symmetric weights of Eq.~\eqref{eq:rho_imp_model} leave no $(M a_t)^3$ term in the smeared charge density at the order considered here. Therefore, the leading artifact is $\mathcal{O}((M a_t)^2)$, and $(M a_t)^4$ is the next term, as in the fit of Eq.~\eqref{eq:fit_quad}.

\subsection{Numerical Check}
\label{sec:artifacts_numerical}
\begin{figure}
\centering
\includegraphics[width=\linewidth]{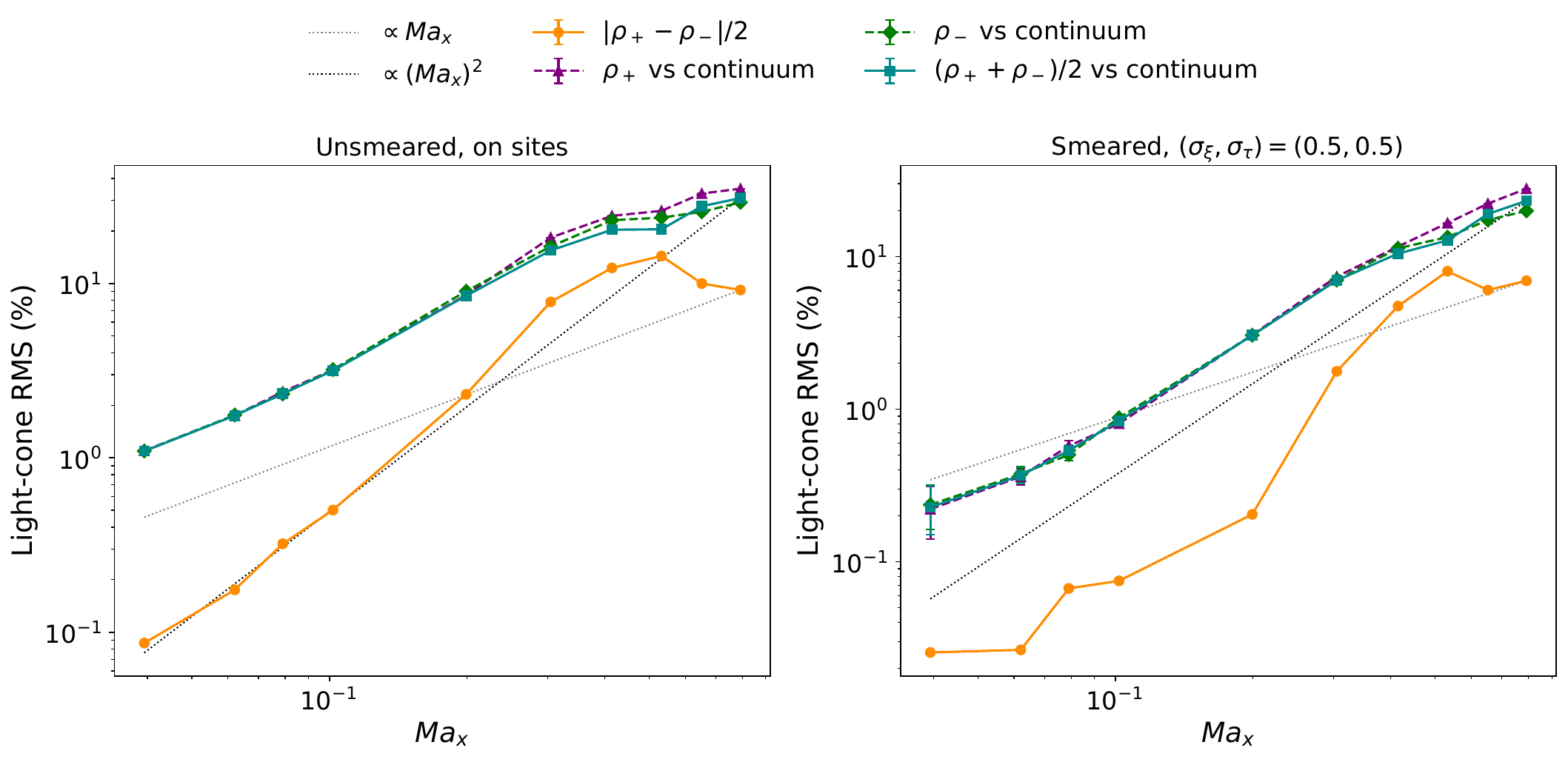}
\caption{Light-cone RMS of Eq.~\eqref{eq:rms_norm} for the lattices of the $ML=20$ volume at $\xi_{\rm c}=1$ and $d\hat t=0.2$, in $\%$ of the static peak $(1-e^{-2\xi_{\rm c}})/2$, of the half-difference $|\rho_+-\rho_-|/2$ of the charge densities $\rho_\pm$ with the staggering signs $s=\pm1$, and of the error of each sign and of their average against the continuum solution of Eq.~\eqref{eq:continuum_density}. Left: no smearing, with each lattice on its own sites and stored times inside the light cone, compared with the continuum solution evaluated there. Right: lattice and continuum solution both smeared with the widths of the main text. Both axes are logarithmic. The dotted lines are proportional to $Ma_x$ through the coarsest half-difference and to $(M a_x)^2$ through the coarsest average. The error bars show the uncertainty from the scale setting defined in Appendix~\ref{sec:dt}.}
\label{fig:stagger}
\end{figure}

By Eq.~\eqref{eq:spin_flip}, half of the difference between the results with $s=+1$ and $s=-1$ is the part of the lattice result whose parity is opposite to that of the continuum observable. It vanishes in the continuum, and it measures the artifacts that are removed by the average. Fig.~\ref{fig:stagger} shows this half-difference for the improved charge density, together with the error of each staggering sign and of their average. Without smearing, the half-difference on the fine lattices decreases quadratically with the lattice spacing, and no component linear in the lattice spacing is visible. This is the order of the staggered part of Eq.~\eqref{eq:rho_imp} and of the contribution of Eq.~\eqref{eq:H_Sigma}, and it is consistent with an $\mathcal{O}((M a_t)^2)$ coupling of the static charges to the condensate.

Fig.~\ref{fig:stagger} also compares the error of each staggering sign with that of the average. On the fine lattices, the half-difference is much smaller than the error of either sign, and each sign alone is as accurate as the average. With smearing, the average differs from the single signs only on the coarse lattices, where the smearing does not suppress the staggered parts. On these lattices, the error of the average is smaller than the mean of the errors of the two signs, but on the two coarsest lattices it is larger than the error of $s=-1$ alone. Therefore, the absence of an $\mathcal{O}(M a_x)$ error in the charge density of a single staggering sign on the fine lattices is due to the kernel of Eq.~\eqref{eq:rho_imp}, and on the coarse lattices that enter the extrapolations at large $\hat g$, the average removes the part of the error that changes sign with $s$.

\section{Larger Charge Separation}
\label{sec:xisep}

This appendix shows how the results depend on the separation of the static charges. The analysis of Sections~\ref{sec:untruncated} and~\ref{sec:truncated} is repeated with the static charges twice as far apart, $\xi_{\rm c}=2$, in the $ML=20$ volume at $d\hat t=0.2$. In the untruncated theory, the accuracy of single lattices and of the continuum extrapolation is the same at both separations, and the conclusions of Section~\ref{sec:untruncated} hold for this second state. In the truncated theory, the truncation required on a given lattice grows with the separation, and the convergence test of Eq.~\eqref{eq:delta_lambda} detects this without reference to the continuum solution.

The lattices, the smearing, the norm of Eq.~\eqref{eq:rms_norm}, and the continuum fits are those of the main text. As in Section~\ref{sec:truncated}, the scale is set separately for each $\Lambda$, and the number of sites and the positions of the static charges are chosen with the scale of that $\Lambda$. Every error is given in $\%$ of the static peak of this separation, $(1-e^{-2 \xi_{\rm c}})/2$.

\subsection{Untruncated Theory}
\begin{figure}
\centering
\includegraphics[width=0.85\linewidth]{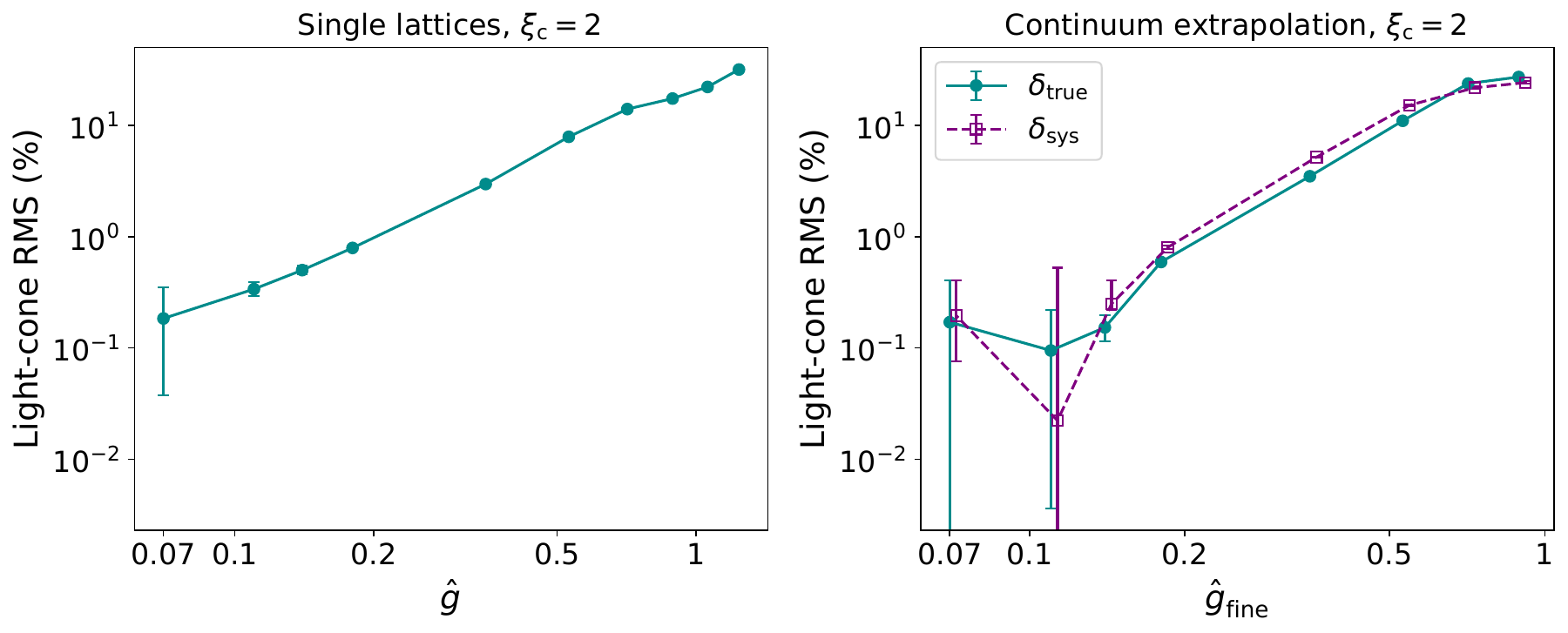}
\caption{Errors of the smeared charge density in the $ML=20$ volume at $d\hat t=0.2$ for $\xi_{\rm c}=2$. The left panel shows the light-cone RMS error of each lattice compared alone with the smeared continuum solution. The right panel shows $\delta_{\rm true}$ and $\delta_{\rm sys}$ for the eight windows of three adjacent lattices, plotted at the coupling $\hat g_{\rm fine}$ of the finest member. All errors are in $\%$ of the static peak $(1-e^{-2\xi_{\rm c}})/2$, and the error bars show the uncertainty from the scale setting defined in Appendix~\ref{sec:dt}.}
\label{fig:xisep}
\end{figure}

Fig.~\ref{fig:xisep} shows the error of each lattice and of the continuum extrapolation at $\xi_{\rm c}=2$. On the fine lattices, the error of a single lattice is as small as at $\xi_{\rm c}=1$. The estimate $\delta_{\rm sys}$ is of the same size as $\delta_{\rm true}$ in all but one window. In that window, $\delta_{\rm sys}$ is smaller than $\delta_{\rm true}$, and the difference lies within the uncertainty of $\delta_{\rm sys}$ from the scale setting. Therefore, the continuum extrapolation and its error estimate behave as at $\xi_{\rm c}=1$.

\subsection{Truncated Theory}
\begin{figure}
\centering
\includegraphics[width=0.85\linewidth]{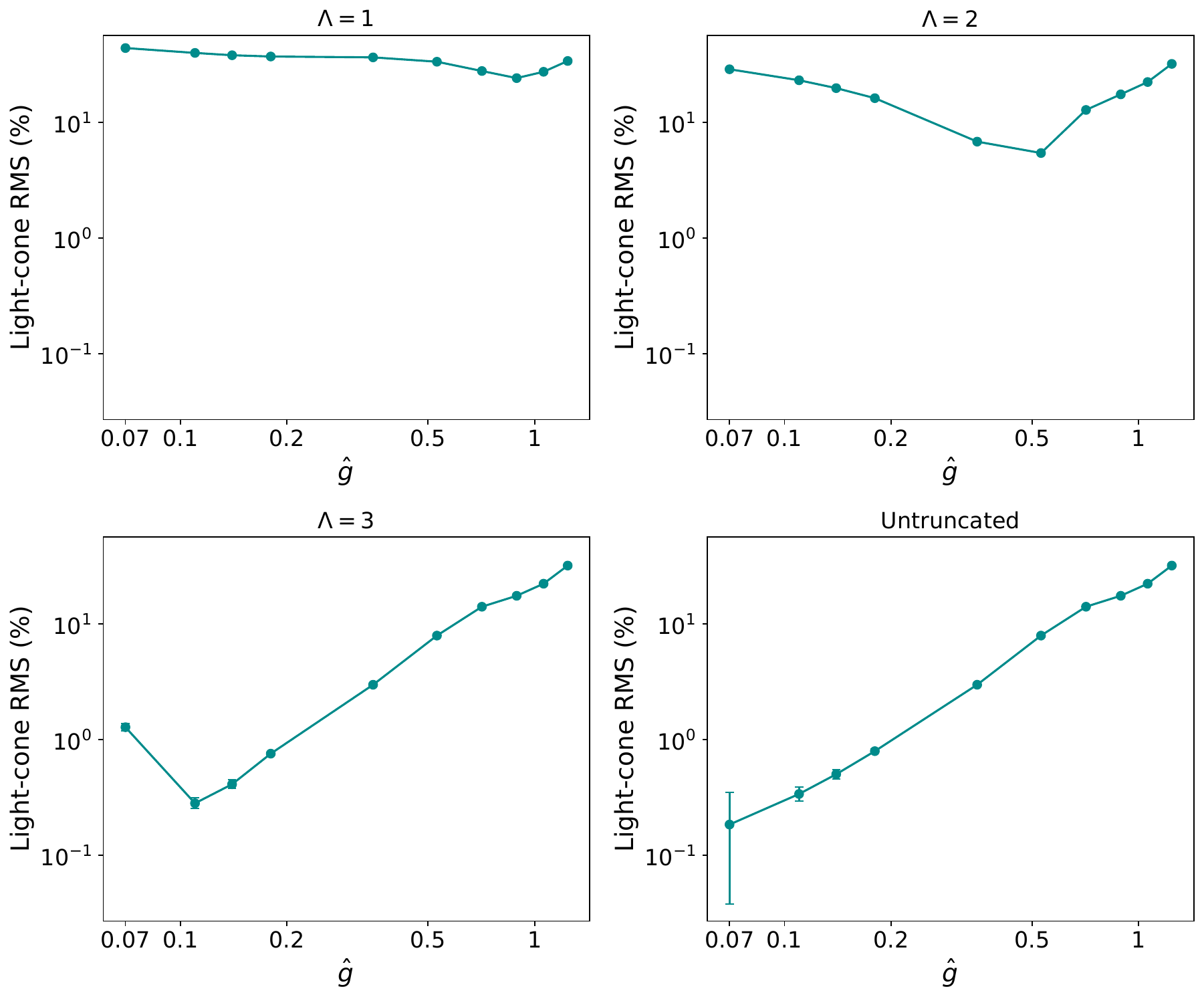}
\caption{Light-cone RMS error of each lattice of the $ML=20$ volume compared alone with the smeared continuum solution at $\xi_{\rm c}=2$ and $d\hat t=0.2$, against the coupling $\hat g$. Each panel is one truncation $\Lambda$ or the untruncated theory, and the $y$ axis is logarithmic and shared by the panels. Errors are in $\%$ of the static peak $(1-e^{-2 \xi_{\rm c}})/2$. The error bars show the uncertainty from the scale setting defined in Appendix~\ref{sec:dt}.}
\label{fig:singles_trunc_xi4}
\end{figure}

\begin{figure}
\centering
\includegraphics[width=0.85\linewidth]{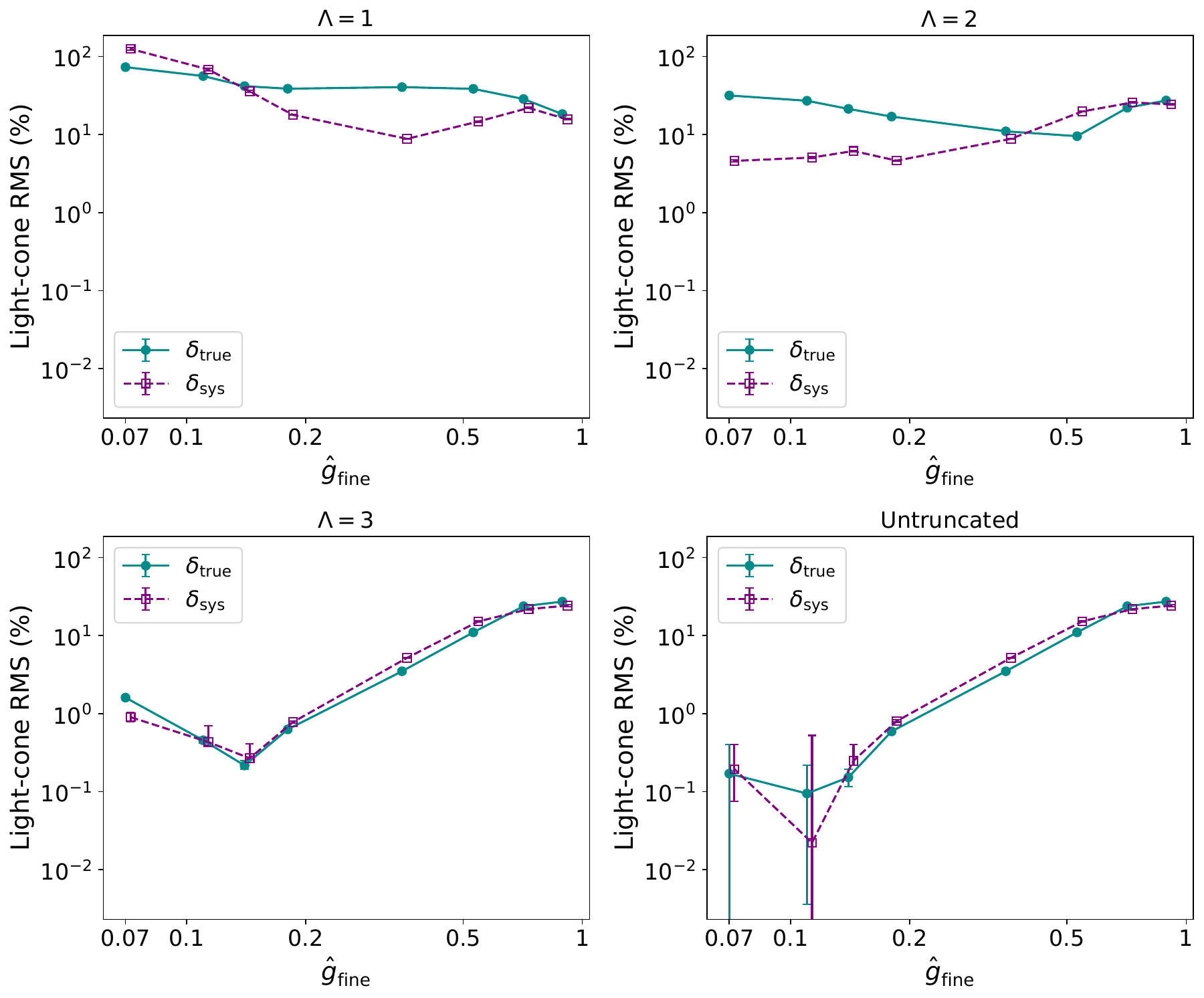}
\caption{True error $\delta_{\rm true}$ and estimated systematic error $\delta_{\rm sys}$ of the continuum extrapolation over the eight windows of three adjacent lattices in the $ML=20$ volume, at $\xi_{\rm c}=2$ and $d\hat t=0.2$, plotted at the coupling $\hat g_{\rm fine}$ of the finest member. Each panel is one truncation $\Lambda$ or the untruncated theory, and the $y$ axis is logarithmic and shared by the panels. Errors are in $\%$ of the static peak $(1-e^{-2\xi_{\rm c}})/2$. The error bars show the uncertainty from the scale setting defined in Appendix~\ref{sec:dt}.}
\label{fig:scan_trunc_xi4}
\end{figure}

The error of each lattice at $\xi_{\rm c}=2$ is shown for each truncation in Fig.~\ref{fig:singles_trunc_xi4}, and the continuum extrapolation is shown in Fig.~\ref{fig:scan_trunc_xi4}. 
From Fig.~\ref{fig:singles_trunc_xi4} we see that moving from the largest $\hat g$ to smaller values, the RMS error drops, hits a minimum and then rises again. At $\Lambda=1$, this minimum is at large values of $\hat g$ and not very pronounced, such that the error is large on every lattice. At $\Lambda=2$, the error has a minimum at $\hat g = 0.53$ and grows as $\hat g$ is lowered further, and this minimum lies at a much larger $\hat g$ than at $\xi_{\rm c}=1$. At $\Lambda=3$, which reproduces the untruncated results at $\xi_{\rm c}=1$, the error on the finest lattice is several times the untruncated error, and in the finest window $\delta_{\rm sys}$ does not cover $\delta_{\rm true}$. Therefore, a truncation that is sufficient for a short string is not sufficient for a longer one on the same lattice. This is expected, since the electric flux between the charges extends over more links for a longer string, and a fixed $\Lambda$ removes a larger part of the Hilbert space that contributes to the dynamics.

\begin{figure}
\centering
\includegraphics[width=\linewidth]{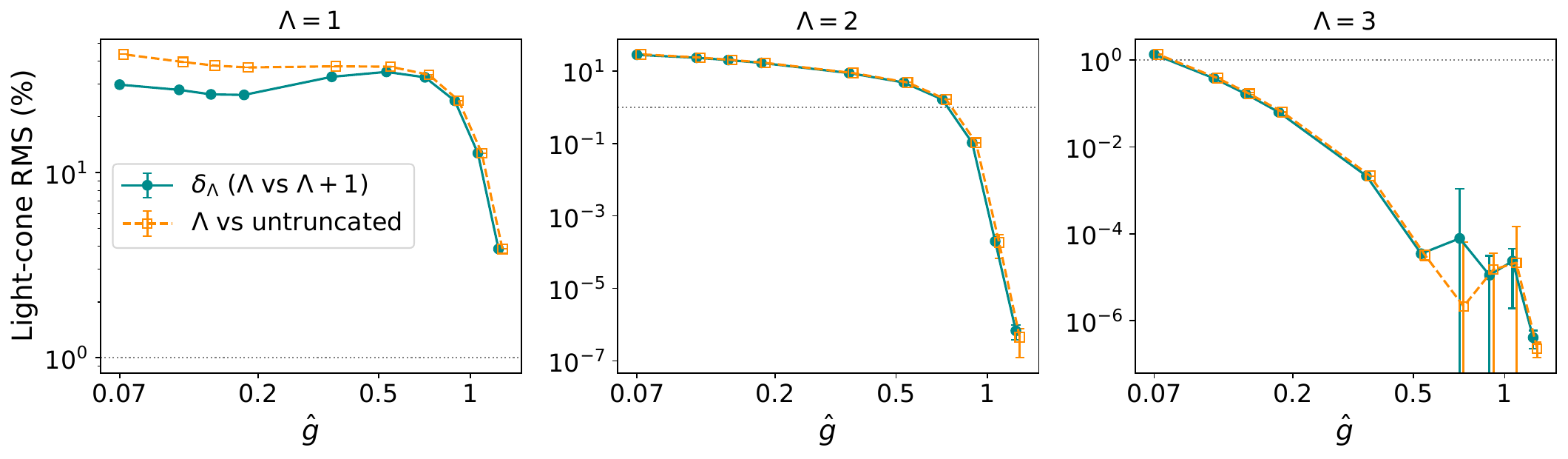}
\caption{Convergence in the truncation $\Lambda$ on each lattice of the $ML=20$ volume at $\xi_{\rm c}=2$ and $d\hat t=0.2$, against the coupling $\hat g$. The circles are $\delta_\Lambda$ of Eq.~\eqref{eq:delta_lambda}, the light-cone RMS difference between the smeared charge densities at $\Lambda$ and $\Lambda+1$, and the open squares are the light-cone RMS difference between $\Lambda$ and the untruncated theory. Lattices of different $\Lambda$ are paired by $\hat g$ and evaluated on the points of the untruncated analysis. The dotted line marks the cut of $1\%$. Both quantities are in $\%$ of the static peak $(1-e^{-1\xi_{\rm c}})/2$. The error bars show the uncertainty from the scale setting defined in Appendix~\ref{sec:dt}.}
\label{fig:trunc_conv_xi4}
\end{figure}

Fig.~\ref{fig:trunc_conv_xi4} shows the convergence test of Eq.~\eqref{eq:delta_lambda} at $\xi_{\rm c}=2$. At $\Lambda=2$ and $\Lambda=3$, $\delta_\Lambda$ agrees with the true truncation error on every lattice where the two are not negligible. With the cut $\delta_\Lambda\le1\%$ of Section~\ref{sec:truncated_conv}, no lattice is kept at $\Lambda=1$, only the coarsest lattices are kept at $\Lambda=2$, and at $\Lambda=3$ only the finest lattice is discarded. At $\Lambda=1$, $\delta_\Lambda$ underestimates the truncation error, but no lattice passes the cut. Therefore, on every lattice that passes the cut, $\delta_\Lambda$ is close to the true truncation error, and the convergence test identifies the lattices with a large truncation error, including the finest lattice at $\Lambda=3$, without reference to the continuum solution. The window selected in this way is coarser than at $\xi_{\rm c}=1$ and contains lattices with a truncation error below the cut, so the resulting uncertainty is larger than in the untruncated theory, and $\delta_{\rm sys}$ is close to $\delta_{\rm true}$ in this window (Fig.~\ref{fig:scan_trunc_xi4}). To use the finest lattice at $\xi_{\rm c}=2$, $\Lambda=4$ is required, and at $\Lambda=4$ the results agree with the untruncated ones on every lattice. These results show that the required truncation depends on the state as well as on the lattice spacing, and that the convergence test must be repeated for each state.

\section{Trotter Step Dependence}
\label{sec:dt}

This appendix shows how the results depend on the Trotter step $d\hat t$, and how large a step can be used. The argument of Section~\ref{sec:scale}, that the Trotter step acts as a temporal lattice spacing, is tested here for the untruncated theory. Up to $d\hat t=0.8$, the results on single lattices and the continuum extrapolations depend only weakly on the Trotter step, and $\delta_{\rm sys}$ remains a reliable estimate of $\delta_{\rm true}$. At $d\hat t=1.6$, the extrapolation remains reliable except in the finest window. The size of the step is limited by the precision of the scale determination, which decreases as the Trotter step broadens the boson line.

The analysis is repeated for $d\hat t=0.2$, $0.4$, $0.8$, and $1.6$ in the $ML=20$ volume at $\xi_{\rm c}=1$. For each Trotter step, $Ma_t$ and $\hat c$ are determined from the dispersion relation measured at that step, as described in Section~\ref{sec:scale}. The number of sites $N$ and the positions of the static charges are then chosen from this scale, so that the physical volume and the physical separation of the charges are the same at every step. The smearing, the norm of Eq.~\eqref{eq:rms_norm}, and the continuum fits are those of Section~\ref{sec:method}, and every error is given in $\%$ of the static peak $(1-e^{-2 \xi_{\rm c}})/2$.

\begin{figure}
\centering
\includegraphics[width=\linewidth]{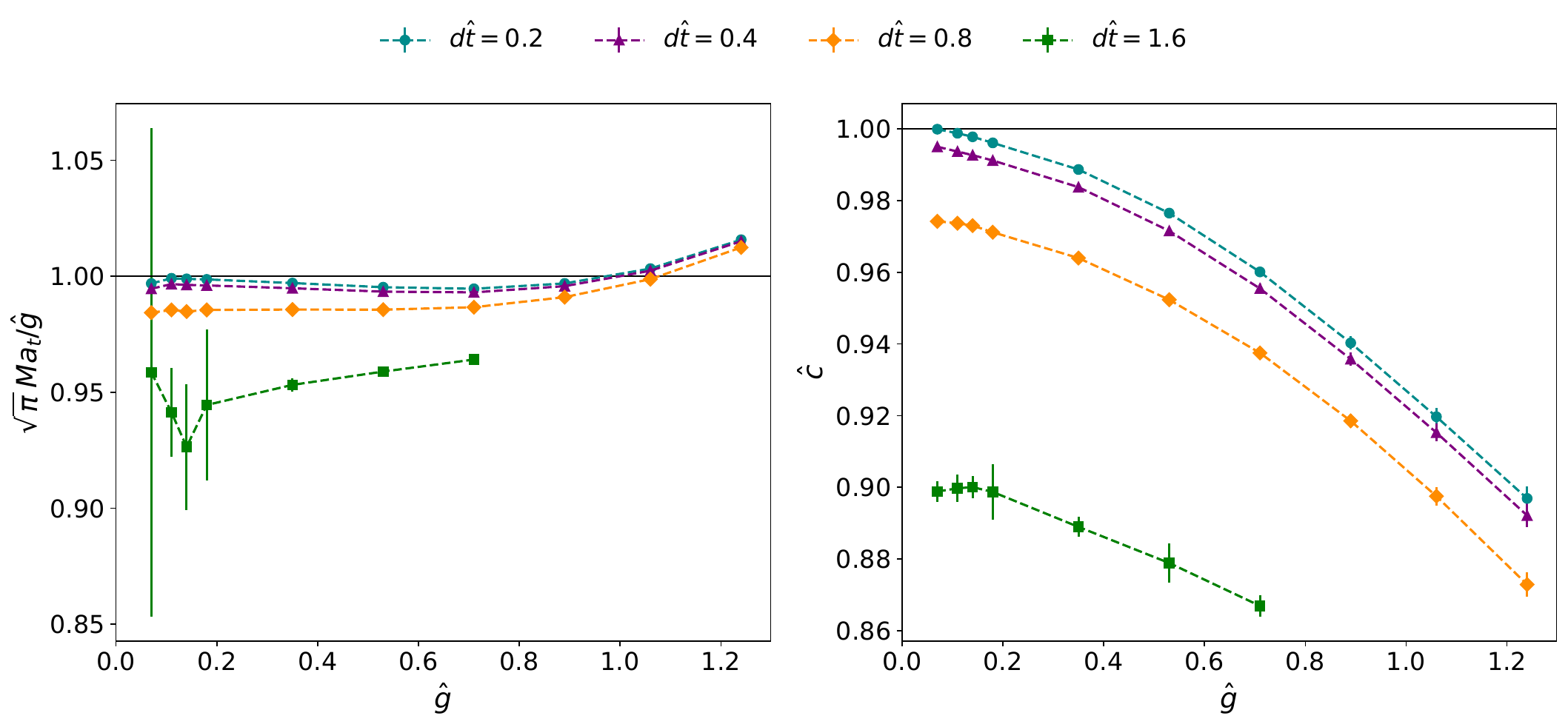}
\caption{The boson mass $Ma_t$ in units of the continuum value $\hat g/\sqrt{\pi}$ (left) and the speed of light $\hat c$ (right) from the fit of Eq.~\eqref{eq:disrel} to the vacuum correlator on the $N=300$ reference lattice at each $\hat g$, for each Trotter step. At $d\hat t=1.6$, the scale is shown for $\hat g\le0.71$. The error bars are the statistical and systematic uncertainties of the scale, added in quadrature, as defined in Appendix~\ref{sec:dt}, and the solid lines mark the continuum value $1$.}
\label{fig:mref_cref}
\end{figure}

The scale fitting procedure to obtain the lattice spacing and speed of light follows the same procedure as described in Section~\ref{sec:scale}. Fig.~\ref{fig:mref_cref} shows the results at each Trotter step. At $d\hat t=0.2$ and $0.4$, both approach their continuum values as $\hat g$ is lowered. As $d\hat t$ is increased, $\hat c$ is shifted below its continuum value at every coupling, and $Ma_t$ deviates from $\hat g/\sqrt{\pi}$ at the smaller couplings. This is the renormalization by the Trotter step that is discussed in Section~\ref{sec:scale}~\cite{Carena:2021ltu}. Since the scale is set separately at each Trotter step, this shift is part of the scale and is not counted as an error.
Note that at $d\hat t=1.6$, the fit determines the scale much less precisely at the smallest couplings than at the smaller Trotter steps, and this affects the comparison below.

The uncertainty of the scale is determined from the dispersion fit. The frequencies of Eq.~\eqref{eq:timecorrelator} are extracted with ESPRIT for six settings, given by the model orders $5$, $7$, and $9$, i.e., the number of frequencies in the fit, and two time windows, which end when a signal can propagate across $30\%$ and $40\%$ of the $N=300$ chain. A momentum enters the dispersion relation only if every setting finds the boson line and the six frequencies agree to within $2\%$. The energy at each momentum is the median over the settings, and its uncertainty is half of their spread. The fit of Eq.~\eqref{eq:disrel} to the momenta $\hat p_k\le0.65$ gives a covariance of $Ma_t$ and $\hat c$. The statistical part of the uncertainty of an error measure, such as $\delta_{\rm true}$ or $\delta_{\rm sys}$, is obtained by drawing $M a_t$ and $\hat c$ from this covariance and propagating each draw to the error measure, and it is quoted as the $16$th and $84$th percentiles. The systematic part is half of the range of the error measure over the ESPRIT settings, combined in quadrature with half of its range over two choices of the largest momentum included in the fit, $\hat p_k\le0.65$ and $\hat p_k\le0.85$. Each draw is propagated through an expansion of the lattice result in the changes of $Ma_t$ and $\hat c$, of second order for the charge density and of first order for the observables of Appendix~\ref{sec:observables}, while the continuum solution is held fixed at the nominal charge separation. Therefore, a displacement of the static charges by an error in the scale is counted as part of the scale uncertainty. The error bars in the figures of these appendices are the statistical and systematic parts added in quadrature. The estimate $\delta_{\rm sys}$ contains only the extrapolation in the lattice spacing, and the uncertainty of the scale is shown separately by the error bars. The selection of Table~\ref{tab:accuracy} uses $\delta_{\rm sys}$ alone.

\begin{figure}
\centering
\includegraphics[width=\linewidth]{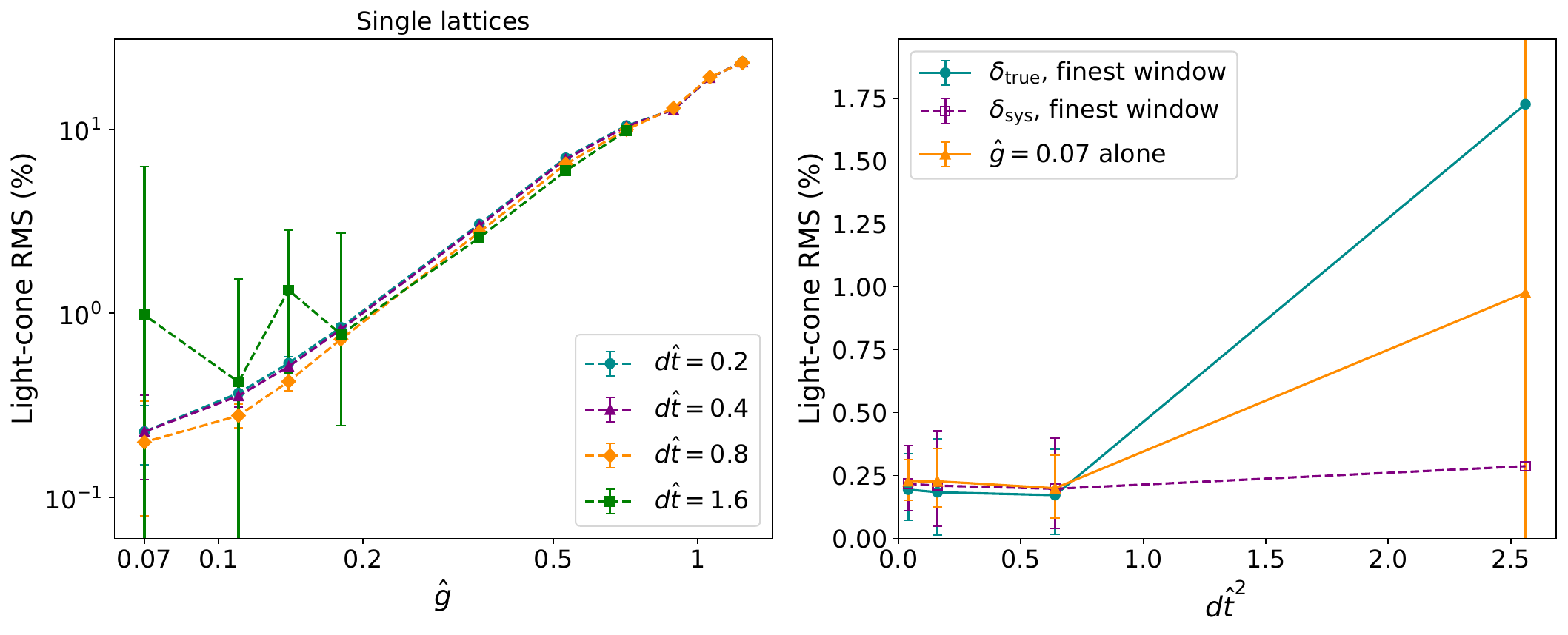}
\caption{Left: light-cone RMS error of each lattice of the $ML=20$ volume compared alone with the smeared continuum solution at $\xi_{\rm c}=1$, one curve per Trotter step, with a logarithmic $y$ axis. Right: $\delta_{\rm true}$ and $\delta_{\rm sys}$ of the finest window ($\hat g=0.14$, $0.11$, and $0.07$) and the error of the finest lattice ($\hat g=0.07$) alone against $d\hat t^2$. Since each lattice is defined with the scale of its own Trotter step, $N$ of the finest lattice is $508$, $506$, $502$, and $474$ at $d\hat t=0.2$, $0.4$, $0.8$, and $1.6$. All errors are in $\%$ of the static peak $(1-e^{-2\xi_{\rm c}})/2$, and the error bars show the uncertainty from the scale setting.}
\label{fig:dt_dep}
\end{figure}

The left panel of Fig.~\ref{fig:dt_dep} shows the error of each lattice compared alone with the smeared continuum solution. On the coarse lattices, the error depends only weakly on the Trotter step, which shows that on these lattices the error from the finite spatial lattice spacing is much larger than the error from the Trotter step. On the fine lattices, the errors at $d\hat t=0.2$ and $0.4$ agree with each other, and the error at $d\hat t=0.8$ is somewhat smaller. At $d\hat t=1.6$, the error on the fine lattices is mostly larger and does not decrease monotonically with $\hat g$. These are the couplings at which the scale is least precise, and at the smallest coupling the uncertainty of the error from the scale setting is larger than the error itself.

\begin{figure}
\centering
\includegraphics[width=0.85\linewidth]{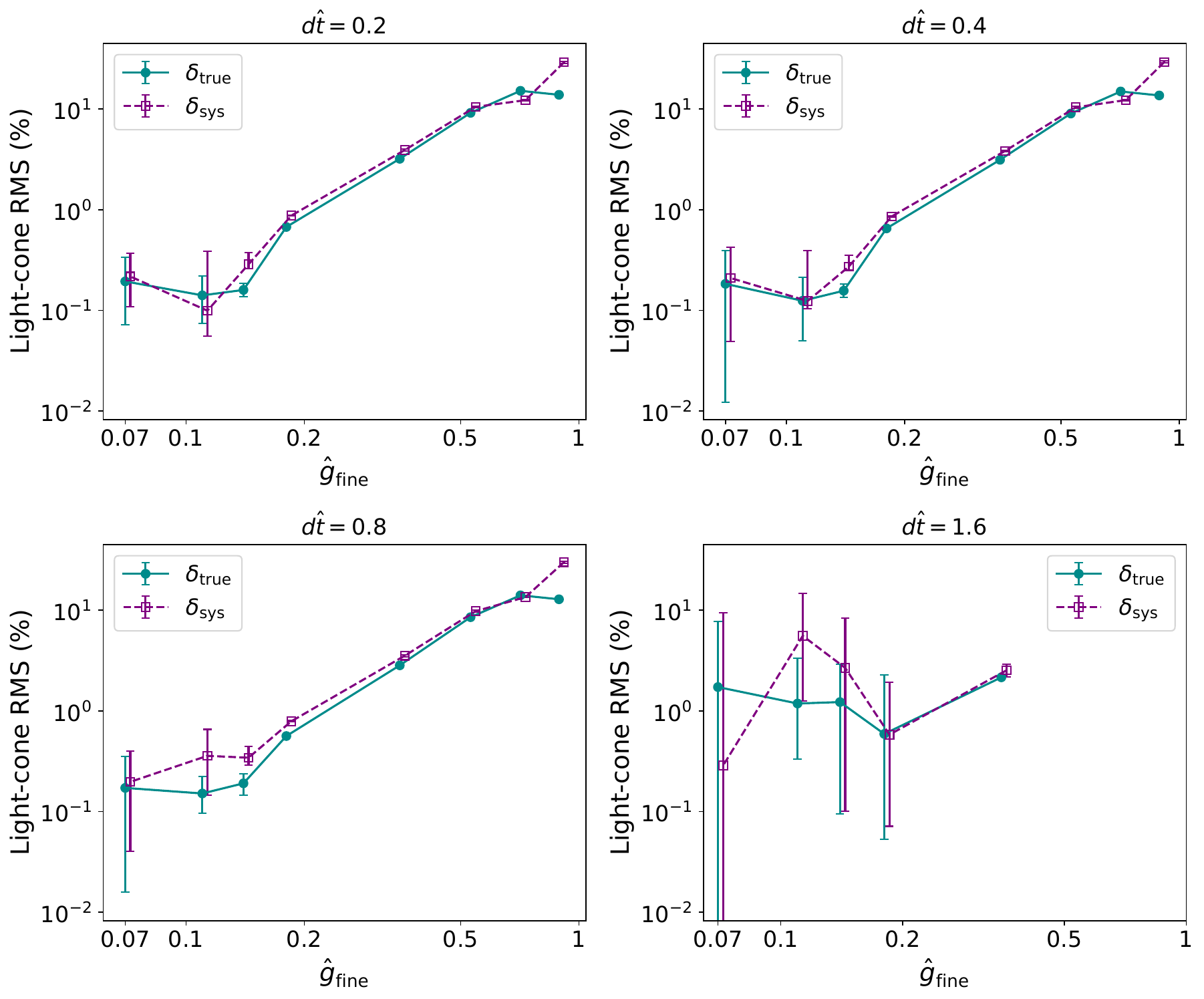}
\caption{True error $\delta_{\rm true}$ and estimated systematic error $\delta_{\rm sys}$ of the continuum extrapolation over the windows of three adjacent lattices in the $ML=20$ volume at $\xi_{\rm c}=1$, plotted at the coupling $\hat g_{\rm fine}$ of the finest member. Each panel is one Trotter step, and each step uses its own scale. At $d\hat t=1.6$, the seven couplings $\hat g\le0.71$ were simulated. The $y$ axis is logarithmic and shared by the panels. Errors are in $\%$ of the static peak $(1-e^{-2\xi_{\rm c}})/2$. The error bars show the uncertainty from the scale setting defined in Appendix~\ref{sec:dt}.}
\label{fig:scan_dt}
\end{figure}

With the scale setting in hand, one can perform the continuum extrapolation. Fig.~\ref{fig:scan_dt} shows $\delta_{\rm true}$ and $\delta_{\rm sys}$ for the windows of three adjacent lattices at each Trotter step. For $d\hat t\le0.8$, the extrapolated results depend only weakly on $d\hat t$, and $\delta_{\rm sys}$ covers or nearly covers $\delta_{\rm true}$ in every window. This confirms the argument of Section~\ref{sec:scale}, and the extrapolation at fixed $d\hat t$ is a continuum extrapolation in both space and time. At $d\hat t=1.6$, $\delta_{\rm sys}$ covers or is close to $\delta_{\rm true}$ in every window except the finest. In the finest window, $\delta_{\rm sys}$ underestimates $\delta_{\rm true}$, since this window contains the lattices with the least precise scale. Therefore, when the dispersion fit is imprecise, the uncertainty of the scale must be included in the error budget.

\section{Scale Setting in the Truncated Theory}
\label{sec:trunc_scale}

This appendix shows the scale of each truncation. As in the untruncated theory, $Ma_t$ and $\hat c$ are determined at each $\Lambda$ from the dispersion relation of the vacuum correlator of Section~\ref{sec:scale}, computed with the same truncation on a chain of $N=300$ sites. The number of sites and the positions of the static charges of each lattice are then chosen with the scale of its own $\Lambda$, so that every truncation is simulated in the same physical volume and with the same separation of the static charges.

\begin{figure}
\centering
\includegraphics[width=\linewidth]{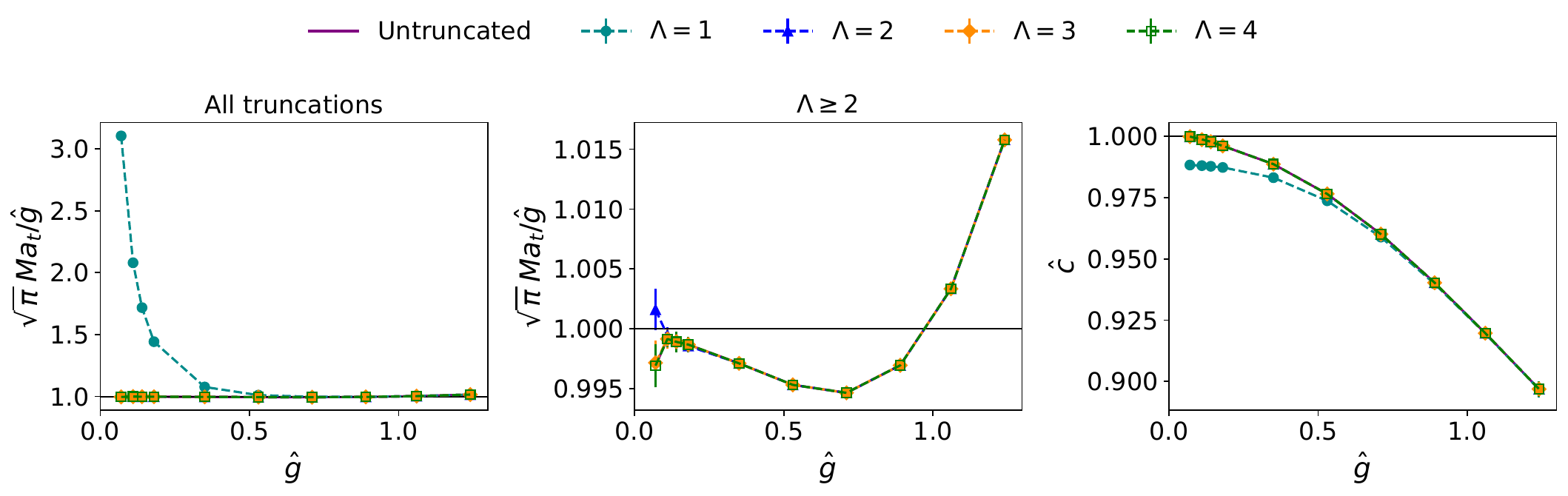}
\caption{The boson mass $Ma_t$ in units of $\hat g/\sqrt{\pi}$ (left and middle) and the speed of light $\hat c$ (right) from the fit of Eq.~\eqref{eq:disrel} to the vacuum correlator on a chain of $N=300$ sites at $d\hat t=0.2$, against the coupling $\hat g$, for each truncation $\Lambda$ (points) and the untruncated theory (solid purple line). The left panel shows all truncations, and the middle panel shows $\Lambda\ge2$ only. The error bars are the statistical and systematic uncertainties of the scale, added in quadrature, as defined in Appendix~\ref{sec:dt}, and the solid black lines mark the continuum value $1$.}
\label{fig:mref_cref_trunc}
\end{figure}

Fig.~\ref{fig:mref_cref_trunc} shows the scales at $d\hat t=0.2$. At $\Lambda=3$ and $\Lambda=4$, the scale cannot be distinguished from the untruncated one. At $\Lambda=2$, the boson mass differs from the untruncated one by at most $0.5\%$, at the smallest coupling $\hat g=0.07$, and the speed of light agrees with the untruncated one. At $\Lambda=1$, the boson mass in lattice units decreases much more slowly than $\hat g$ as $\hat g$ is lowered, and at $\hat g=0.07$ it is about three times the untruncated value, while the speed of light is about $1\%$ smaller. Therefore, at $\Lambda=1$ the lattice spacing in units of $1/M$ decreases much more slowly with $\hat g$ than at larger $\Lambda$, and a lattice of a given physical volume has fewer sites. In the volume $ML=20$, the lattice with $\hat g=0.07$ has $N=162$ sites at $\Lambda=1$, compared with $N=508$ in the untruncated theory.

\section{Bond Dimension Convergence}
\label{sec:chi}

This appendix shows how the results depend on the bond dimension $\chi$ of the time evolution. At $d\hat t=0.8$ and up to $\chi=400$, the effect of the bond dimension on the finest lattice is about an order of magnitude or more below the error of the lattice result, and it changes the continuum extrapolation of the finest window by less than $0.01\%$ of the static peak.

The bond dimension required to represent the state grows with the number of sites inside the light cone, so the finest lattice is the one most affected by the limit $\chi=100$ of the main text. The simulations on the finest lattice of the $ML=20$ volume, $\hat g=0.07$, were therefore repeated with $\chi=200$ and $\chi=400$ at $d\hat t=0.8$, for $\xi_{\rm c}=1$ and $\xi_{\rm c}=2$, in the untruncated theory and for $\Lambda=1$, $2$, $3$, and $4$. This Trotter step was chosen because the charge density reaches a similar accuracy for all $d\hat t\le0.8$ (Appendix~\ref{sec:dt}), and at the largest of these steps the full evolution time is reached with the fewest Trotter steps, so the test covers the whole time evolution at the smallest computational cost. All other parameters are unchanged. The charge-free evolution was also repeated at each bond dimension, so that each simulation is subtracted with the charge-free evolution of the same bond dimension, and the scale is the one determined at $\chi=100$.

\begin{figure}
\centering
\includegraphics[width=\linewidth]{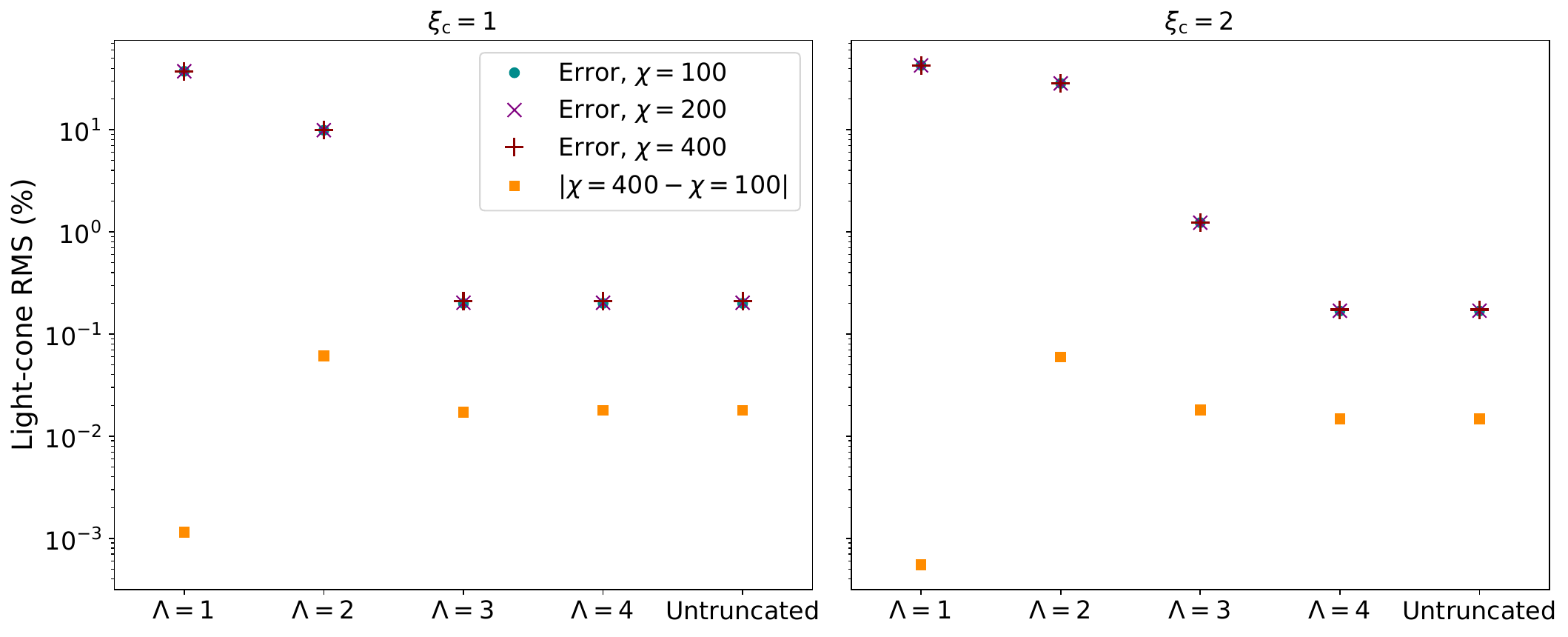}
\caption{Bond dimension convergence of the smeared charge density on the lattice with $\hat g=0.07$ in the $ML=20$ volume at $d\hat t=0.8$ ($N=502$, or $N=500$ at $\Lambda=2$ and $N=164$ at $\Lambda=1$), for $\xi_{\rm c}=1$ (left) and $\xi_{\rm c}=2$ (right), for each truncation $\Lambda$ and the untruncated theory. The circles, crosses, and plus signs show the error compared with the smeared continuum solution at $\chi=100$, $200$, and $400$, and the squares show the difference between the results at $\chi=400$ and $\chi=100$. All quantities are the light-cone RMS of Eq.~\eqref{eq:rms_norm} in $\%$ of the static peak $(1-e^{-2\xi_{\rm c}})/2$.}
\label{fig:chi}
\end{figure}

Fig.~\ref{fig:chi} shows the error of this lattice at the three bond dimensions, together with the difference between the results at $\chi=400$ and $\chi=100$. At $\Lambda=1$ and $2$, this difference is negligible compared with the error from the truncation. In the untruncated theory and at $\Lambda=3$ and $4$, it is below $0.02\%$ of the static peak, about an order of magnitude or more below the error of the lattice result. While the difference between $\chi=400$ and $\chi=200$ is about twice the difference between $\chi=200$ and $\chi=100$, it is still much smaller than the accuracies quoted in this work. In the untruncated theory and at $\Lambda=3$ and $4$, replacing the finest lattice by its $\chi=200$ or $\chi=400$ counterpart changes $\delta_{\rm true}$ and $\delta_{\rm sys}$ of the finest window by less than $0.01\%$ of the static peak.

\section{Scale Setting from Static Quantities}
\label{sec:static_scale}

This appendix shows how the results depend on the way the scale is set. The scale of Section~\ref{sec:scale} is determined from the dispersion relation of the Trotterized evolution, and with this scale the lattice result agrees with the continuum solution at all times on the lattices compared below. A scale determined from static properties of $\hat{H}$ does not include the renormalization by the Trotter step. The resulting error grows with time, becomes large at large Trotter steps, and does not decrease with the lattice spacing, so it cannot be removed by the continuum extrapolation. The two scales agree only at small Trotter steps, including the step $d\hat t=0.2$ of the main text.

The static scale is computed with DMRG~\cite{White:1992zz,Schollwoeck:2010uqf}, as in previous MPS studies of the Schwinger model spectrum~\cite{Byrnes:2002nv,Banuls:2013jaa,Buyens:2013yza}. The spatial scale $M_s$ is determined from the exponential decay of the improved charge density of the vacuum away from the open boundaries, which decays as $e^{-M_s n}$ with the site index $n$. The temporal scale is the gap between the energies $\hat{\mathcal{E}}_0$ and $\hat{\mathcal{E}}_1$ of the ground state and the first excited state, with the correction for the lowest momentum on a chain of $N$ sites with open boundaries~\cite{Dempsey:2022nys},
\begin{equation}
m_{s,at} = \sqrt{\left(\hat{\mathcal{E}}_1-\hat{\mathcal{E}}_0\right)^2-\left(\frac{\pi}{N}\right)^2} \,.
\label{eq:m_sat}
\end{equation}
With the static scale, $M_s$ replaces $Ma_x$ and $m_{s,at}$ replaces $Ma_t$, and the static speed of light is $\hat c_{\rm static}=m_{s,at}/M_s$. The static scale is a property of $\hat{H}$ and does not depend on $d\hat t$. Therefore, it should agree with the scale of Section~\ref{sec:scale} at small Trotter steps and differ from it at large ones.

The comparison uses the simulations of the $ML=20$ volume at $\xi_{\rm c}=1$, and the two analyses differ only by the scale. The static charges were placed with the scale of Section~\ref{sec:scale}, so in the units of the static scale their separation differs slightly. Each analysis is therefore compared with the smeared continuum solution at its own separation. Errors are given in $\%$ of the static peak $(1-e^{-2\xi_{\rm c}})/2$.

Table~\ref{tab:static_scale} gives the differences between the two scales and the resulting errors. On these lattices at $d\hat t=0.2$, the two scales agree closely and give the same accuracy. As $d\hat t$ is increased, $M_s$ and $m_{s,at}$ remain fixed while $Ma_x$ and $Ma_t$ change, and the error with the static scale grows to many times the error with the scale of Section~\ref{sec:scale}.

\begin{figure}
\centering
\includegraphics[width=\linewidth]{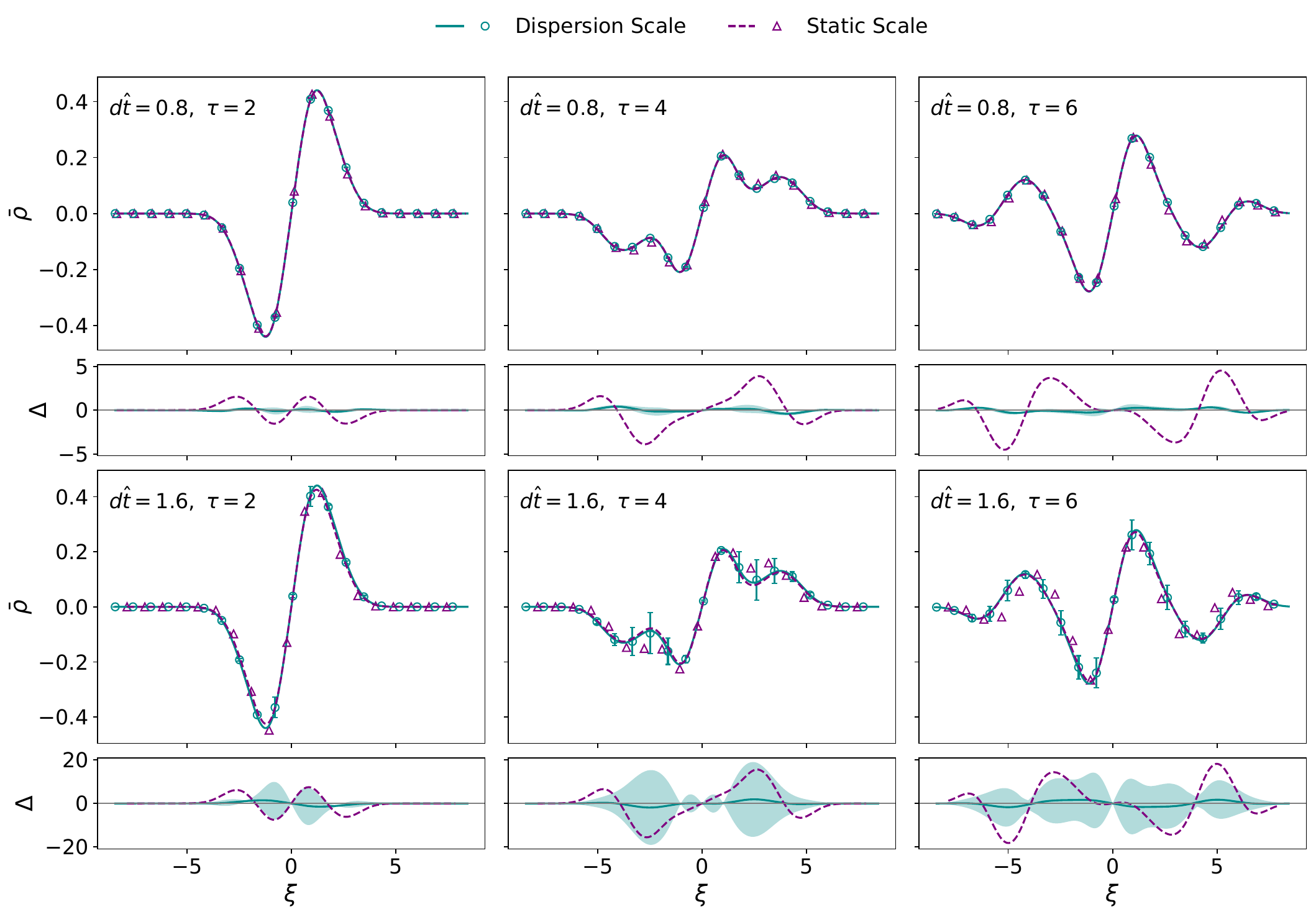}
\caption{The smeared improved charge density as a function of position $\xi$ at $\xi_{\rm c}=1$ on the lattice of the $ML=20$ volume with $\hat g=0.07$, at $d\hat t=0.8$ ($N=502$, upper two rows) and $d\hat t=1.6$ ($N=474$, lower two rows), at $\tau=2$, $4$, and $6$. The circles are the lattice result converted to $(\xi,\tau)$ with the scale of Section~\ref{sec:scale} (``Dispersion Scale''), and the triangles are the same result converted with the static scale (``Static Scale''). Every twelfth grid point is shown. The solid and dashed lines are the smeared continuum solutions at the charge separation of each scale. The panels below each row show the difference $\Delta$ between the lattice result and the continuum solution in $\%$ of the static peak $(1-e^{-2\xi_{\rm c}})/2$. The error bars on the results with the scale of Section~\ref{sec:scale} show the uncertainty of that scale defined in Appendix~\ref{sec:dt}.}
\label{fig:static_ruler_g007}
\end{figure}

Fig.~\ref{fig:static_ruler_g007} shows time slices of the smeared charge density on a fine lattice at $d\hat t=0.8$ and $1.6$. On this lattice, the error from the finite lattice spacing is small, and the difference between the two analyses is due to the scale. The Trotter step lowers $M$ and $\hat c$, so the static gap is larger than $Ma_t$, and the static spatial spacing is smaller than $Ma_x$. With the static scale, each time slice is therefore assigned a value of $\tau$ that is too large, and the positions in $\xi$ are compressed toward the center. The resulting error is largest near the light-cone fronts and near the peaks of the radiated bosons, where the charge density changes most rapidly. A relative error in the scale shifts the position of a front at $|\xi|\approx\xi_{\rm c}+\tau$ by an amount proportional to $\tau$, so the error grows with time and becomes large at $d\hat t=1.6$. With the scale of Section~\ref{sec:scale}, the lattice result agrees with the continuum solution at every time shown.

\begin{figure}
\centering
\includegraphics[width=\linewidth]{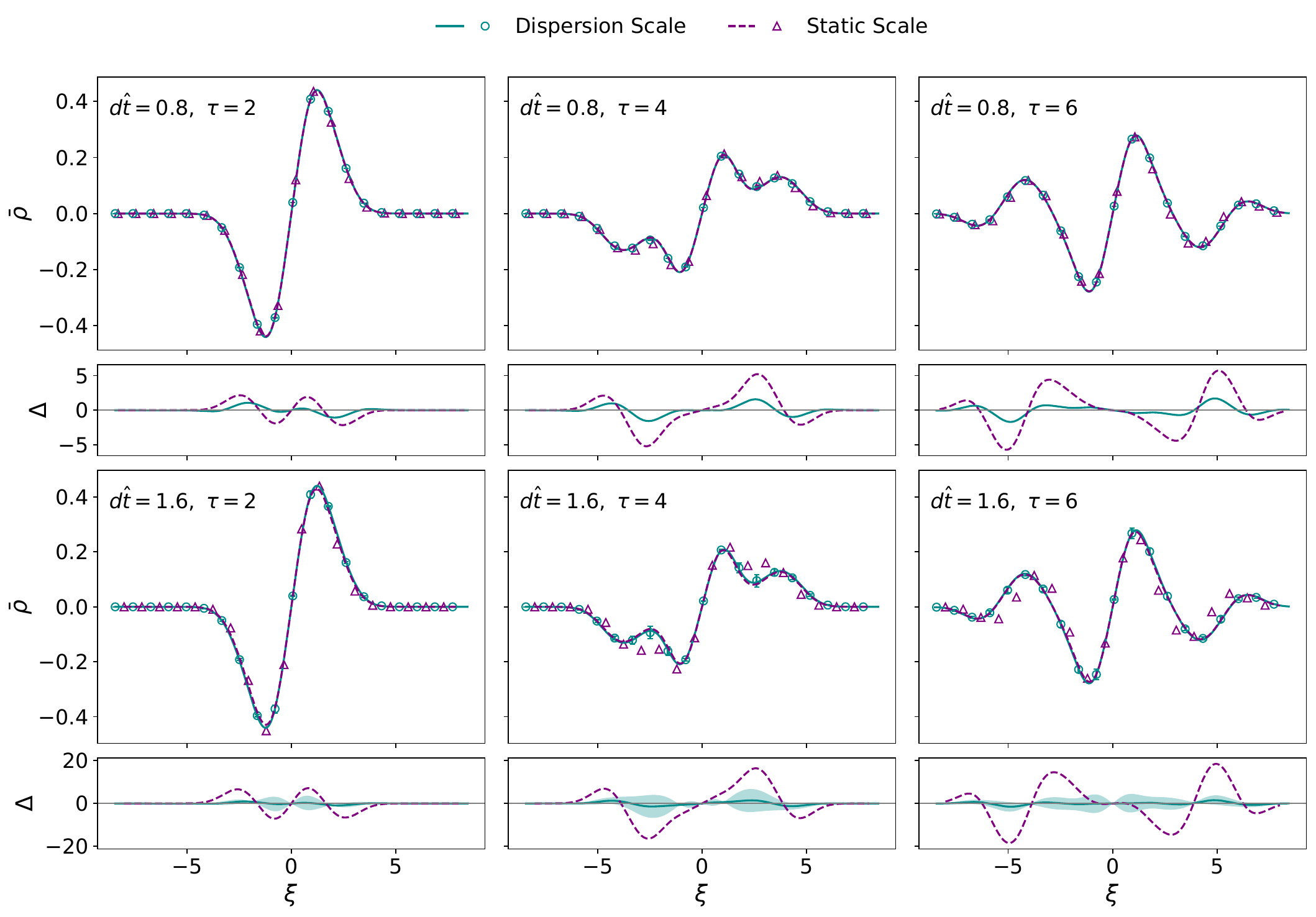}
\caption{The same as Fig.~\ref{fig:static_ruler_g007} for $\hat g=0.18$, with $N=194$ at $d\hat t=0.8$ and $N=188$ at $d\hat t=1.6$.}
\label{fig:static_ruler_g018}
\end{figure}

Fig.~\ref{fig:static_ruler_g018} shows the same comparison on a coarser lattice. The error with the static scale has the same shape and nearly the same size as on the fine lattice. Therefore, this error does not decrease with the lattice spacing, and the continuum extrapolation cannot remove it. The scale should be set from the dispersion relation whenever it can be fit reliably, and a static scale is adequate only when the Trotter step is small enough that its renormalization of the scale is negligible.

\begin{table}
\centering
\label{tab:static_scale}
\begin{ruledtabular}
\begin{tabular}{cccrrcc}
$\hat g$ & $d\hat t$ & $N$ & $\Delta M_s$ ($\%$) & $\Delta m_{s,at}$ ($\%$) & Dispersion ($\%$) & Static ($\%$) \\
\hline
$0.07$ & $0.2$ & $508$ & $0.49$ & $0.29$ & $0.23$ & $0.25$ \\
$0.07$ & $0.8$ & $502$ & $-0.84$ & $1.57$ & $0.20$ & $1.96$ \\
$0.07$ & $1.6$ & $474$ & $-5.99$ & $4.30$ & $0.98$ & $7.95$ \\
$0.18$ & $0.2$ & $196$ & $0.07$ & $0.05$ & $0.84$ & $0.86$ \\
$0.18$ & $0.8$ & $194$ & $-1.15$ & $1.39$ & $0.72$ & $2.49$ \\
$0.18$ & $1.6$ & $188$ & $-4.54$ & $5.78$ & $0.77$ & $8.22$ \\
\end{tabular}
\end{ruledtabular}
\caption{Comparison of the static scale and the scale of Section~\ref{sec:scale} on lattices of the $ML=20$ volume with $N$ sites at $\xi_{\rm c}=1$. The static scale consists of $M_s$, the decay constant of the vacuum charge density, and $m_{s,at}$, the corrected gap of Eq.~\eqref{eq:m_sat}. $\Delta M_s$ is the difference of $M_s$ from $Ma_x$ and $\Delta m_{s,at}$ is the difference of $m_{s,at}$ from $Ma_t$, in $\%$ of $Ma_x$ and $Ma_t$, respectively. The last two columns are the light-cone RMS error with the scale of Section~\ref{sec:scale} (``Dispersion'') and with the static scale (``Static''), in $\%$ of the static peak $(1-e^{-2\xi_{\rm c}})/2$.}
\end{table}

\section{Space-Time Smearing}
\label{sec:smearing}

This appendix shows how the results depend on the smearing, and it gives the details of its implementation. Gaussian smearing in both space and time gives the smallest errors, and with it $\delta_{\rm sys}$ is a close estimate of $\delta_{\rm true}$. The continuum solution must be smeared with the same kernel as the lattice result, since otherwise a bias remains that $\delta_{\rm sys}$ cannot detect. The error decreases monotonically with the width of the kernel, so the width is a choice of resolution that is fixed before the analysis.

\subsection{Purpose of the Smearing}
\label{sec:smearing_purpose}
As discussed in Section~\ref{sec:method}, the continuum charge density is discontinuous at $\tau=0$ and on the light cones of the two static charges. A lattice result at finite lattice spacing cannot converge uniformly to a discontinuous function, and near these discontinuities the error decreases more slowly than the square of the lattice spacing. In an extrapolation that is performed point by point, this slower decrease is mixed with the quadratic artifact that Eq.~\eqref{eq:fit_quad} is designed to remove. Smearing the lattice result and the continuum solution with the same kernel defines an observable that is a smooth function of $\xi$ and $\tau$ and whose continuum value is known. The smearing removes structure at short distances, as the gradient flow does in Euclidean lattice gauge theory~\cite{Luscher:2010iy}. The smeared continuum solution $\bar{\rho}_{\rm cont}$ is the continuum limit of the lattice result smeared over its continuous time evolution. The lattice result is smeared over its stored states, and the difference between the two is discussed in Section~\ref{sec:smearing_impl}.

\subsection{Implementation}
\label{sec:smearing_impl}
The smeared charge density is given by Eq.~\eqref{eq:smear}. The spatial normalization is the discrete sum of the weights on the sites of each lattice. Each simulation ends at its last stored time or when the light cone reaches the boundary of the chain, whichever is earlier. The time integral is cut off at $\tau_{\rm cut}$, the earliest of these end times among all lattices of a volume and all Trotter steps, so that all analyses are evaluated on the same time window. The continuum solution is evaluated on a fine grid in $\xi$ and $\tau$ and smeared with the same two kernels onto the same points.

The smeared fields of all lattices of a volume are evaluated at the same $40$ spatial points, the centers of $40$ blocks of nearly equal numbers of sites on the finest lattice. Therefore, the fit of Eq.~\eqref{eq:fit_quad} compares all lattices at identical $\xi$, and no interpolation in $\xi$ is required. In time, the fields are evaluated at $40$ equally spaced times between $\tau=0$ and the end of the simulations at the Trotter step considered, which is not earlier than $\tau_{\rm cut}$. Near the ends of the chain and near $\tau_{\rm cut}$, the kernel is cut off by the boundary of the data. Only points more than $3\sigma_\xi$ from both ends of the finest lattice and with $\tau\le\tau_{\rm cut}-3\sigma_\tau$ are therefore scored, i.e., included in the norm of Eq.~\eqref{eq:rms_norm}, which is evaluated on the scored points that lie inside the light cones.

The states are stored at intervals in $\tau$ that are comparable to $\sigma_\tau$. As a result, the time smearing of the stored states, interpolated linearly in $\tau$, differs from the time smearing of the continuous evolution. This difference depends on the storage interval of each lattice and not on the lattice spacing, so it is not removed by the continuum extrapolation. It is not corrected in this work, since a correction would require the continuum solution, and it is part of every error that is reported. Its size can be estimated by applying the same interpolation and smearing to the continuum solution sampled at the stored times. At $d\hat t=0.2$ this estimate is a few tenths of a percent of the static peak on every lattice, which is comparable to the error of the finest lattice, and it changes irregularly from one lattice to the next. Therefore, the states should be stored at intervals that are small compared with $\sigma_\tau$.

\subsection{Dependence on the Smearing}
\label{sec:smearing_dep}
\begin{figure}
\centering
\includegraphics[width=\linewidth]{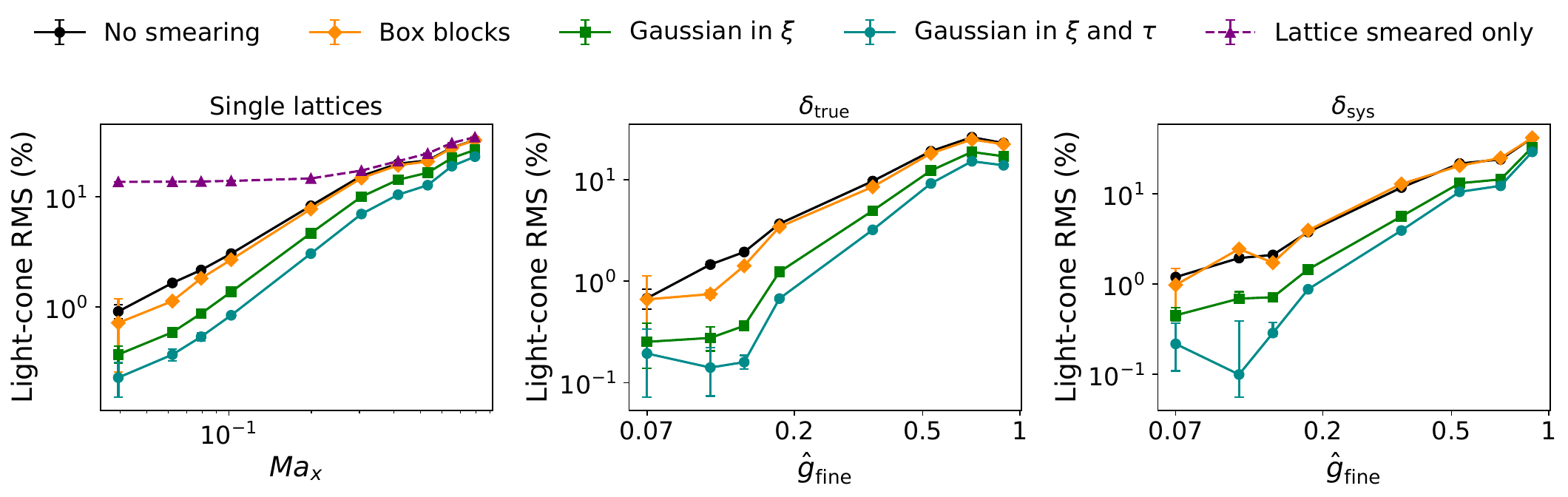}
\caption{Effect of the smearing on the comparison with the continuum at $\xi_{\rm c}=1$ and $d\hat t=0.2$ in the $ML=20$ volume. All treatments are scored on the same points with the light-cone RMS in $\%$ of the static peak $(1-e^{-2\xi_{\rm c}})/2$, and all axes are logarithmic. Left: each lattice alone against the lattice spacing $Ma_x$. Middle and right: $\delta_{\rm true}$ and $\delta_{\rm sys}$ per three-member window. In the left panel, ``Lattice smeared only'' compares the lattice result smeared in $\xi$ and $\tau$ with the unsmeared continuum solution. The error bars show the uncertainty from the scale setting defined in Appendix~\ref{sec:dt}.}
\label{fig:smearing}
\end{figure}

Fig.~\ref{fig:smearing} and Table~\ref{tab:smearing} compare four treatments of the charge density at $\xi_{\rm c}=1$ and $d\hat t=0.2$ in the $ML=20$ volume. In the first, no smearing is applied, and the lattice result is interpolated linearly onto the grid points and compared with the continuum solution at the same points. In the second, each lattice result with at least $40$ sites is averaged over $40$ blocks of its own sites, a lattice with fewer sites is used site by site, and the result is interpolated linearly onto the block centers of the finest lattice, while the continuum solution is averaged over the blocks of the finest lattice. In the third, both are smeared with the Gaussian kernel in $\xi$ only, with $\sigma_\xi=0.5$. The fourth is the smearing in $\xi$ and $\tau$ with $(\sigma_\xi,\sigma_\tau)=(0.5,0.5)$ that is used in the main text. All four are scored on the same points.

The Gaussian smearing reduces both the error of a single lattice and the error of the extrapolation, and the relative reduction is largest on the fine lattices. The smearing in $\xi$ and $\tau$ gives smaller errors than the smearing in $\xi$ only, which in turn gives smaller errors than the blocks. Without smearing and with the blocks, $\delta_{\rm sys}$ covers $\delta_{\rm true}$ in nearly every window, but on the fine lattices it overestimates $\delta_{\rm true}$ by up to a factor of a few. In the finest window, the two agree closely with the smearing in $\xi$ and $\tau$, while with the smearing in $\xi$ only, $\delta_{\rm sys}$ overestimates $\delta_{\rm true}$ by about a factor of two. Therefore, the smearing determines the lattice spacing that is required for a given accuracy, and the smearing in $\xi$ and $\tau$ makes $\delta_{\rm sys}$ a close estimate of $\delta_{\rm true}$.

The last row of Table~\ref{tab:smearing} shows the effect of smearing only the lattice result. In this case, the error stops decreasing on the intermediate lattices and remains large on the finer ones (Fig.~\ref{fig:smearing}). This remaining error is the bias of the smearing itself, $\bar{\rho}_{\rm cont}-\rho_{\rm cont}$. Since $\delta_{\rm sys}$ is computed from the lattice results alone, it is unchanged and does not detect this bias. Therefore, the continuum solution must be smeared with the same kernel as the lattice result.

\begin{table}
\centering
\label{tab:smearing}
\begin{tabular}{l|c|c|c}
Treatment & $N=508$ & $\delta_{\rm true}$ & $\delta_{\rm sys}$ \\
\hline
No smearing & $0.91$ & $0.68$ & $1.19$ \\
Blocks in $\xi$ & $0.72$ & $0.66$ & $0.98$ \\
Gaussian in $\xi$ & $0.37$ & $0.25$ & $0.45$ \\
Gaussian in $\xi$ and $\tau$ & $0.23$ & $0.19$ & $0.22$ \\
Lattice smeared only & $13.7$ & $13.6$ & $0.22$ \\
\end{tabular}
\caption{Light-cone RMS errors at $\xi_{\rm c}=1$ and $d\hat t=0.2$ in the $ML=20$ volume, in $\%$ of the static peak $(1-e^{-2\xi_{\rm c}})/2$,  for each treatment of Fig.~\ref{fig:smearing}. The second column is the error of the finest lattice, $N=508$, compared alone with the continuum solution. The last two columns are $\delta_{\rm true}$ and $\delta_{\rm sys}$ of the finest window, $N=252$, $322$, and $508$. The last row compares the lattice result smeared in $\xi$ and $\tau$ with the unsmeared continuum solution.}
\end{table}

The widths $(\sigma_\xi,\sigma_\tau)=(0.5,0.5)$ were fixed before the analysis. The static screening cloud of Eq.~\eqref{eq:static_screening} falls off over a length of $1$ in units of $1/M$, and the static charges are separated by $2\xi_{\rm c}=2$. A width of half of the screening length is narrower than both, so the smeared observable still resolves the formation of the screening clouds and the propagation of the light-cone fronts. The same width is used in $\tau$, since the speed of light is $1$ in these units. The width cannot be chosen by minimizing the error. Table~\ref{tab:smearing_width} shows that the errors of the finest lattice and of the finest window decrease monotonically with the width, because a wider kernel removes more of the structure at short distances, so the widest kernel gives the smallest error. The number of windows in which $\delta_{\rm sys}$ covers $\delta_{\rm true}$ decreases slightly as the width is increased, and in the finest window the two agree closely for all three widths. Therefore, the width is a choice of the resolution at which the observable is studied.

\begin{table}
\centering
\label{tab:smearing_width}
\begin{tabular}{l|c|c|c|c}
$\sigma$ & $N=508$ & $\delta_{\rm true}$ & $\delta_{\rm sys}$ & Covered \\
\hline
$0.25$ & $0.41$ & $0.28$ & $0.31$ & $7/8$ \\
$0.5$ & $0.23$ & $0.19$ & $0.22$ & $6/8$ \\
$1$ & $0.091$ & $0.094$ & $0.089$ & $5/8$ \\
\end{tabular}
\caption{Light-cone RMS errors at $\xi_{\rm c}=1$ and $d\hat t=0.2$ in the $ML=20$ volume, in $\%$ of the static peak $(1-e^{-2\xi_{\rm c}})/2$,  for three widths $\sigma_\xi=\sigma_\tau=\sigma$ of the smearing, each scored on its own grid. The second column is the error of the finest lattice, $N=508$, compared alone with the smeared continuum solution. The next two columns are $\delta_{\rm true}$ and $\delta_{\rm sys}$ of the finest window, and the last column is the number of the eight windows in which $\delta_{\rm sys}\ge\delta_{\rm true}$.}
\end{table}

\section{Dependence on the Volume}
\label{sec:volume}
This appendix shows how the results depend on the physical volume. The analysis of Section~\ref{sec:untruncated} is repeated in the volumes $ML=10$ and $ML=15$ and compared with $ML=20$, for the untruncated theory at $\xi_{\rm c}=1$ and $d\hat t=0.2$. The lattices of each volume are listed in Table~\ref{tab:ms_a}, and every coupling $\hat g$ uses the same scale in all three volumes. The differences between the volumes come from the length of the time evolution and from the interval at which the states are stored. The continuum extrapolation and its error estimate behave in the same way in all three volumes.

Each simulation is stopped when the light cones reach the open boundaries (Appendix~\ref{sec:artifacts_static}), so a smaller volume gives a shorter time evolution. Each volume is analyzed on its own grid of points and its own time window, with the smearing, the norm of Eq.~\eqref{eq:rms_norm}, and the continuum fits of Section~\ref{sec:method}. Therefore, the three volumes measure the same observable over different ranges of $\tau$.

\begin{figure}
\centering
\includegraphics[width=\linewidth]{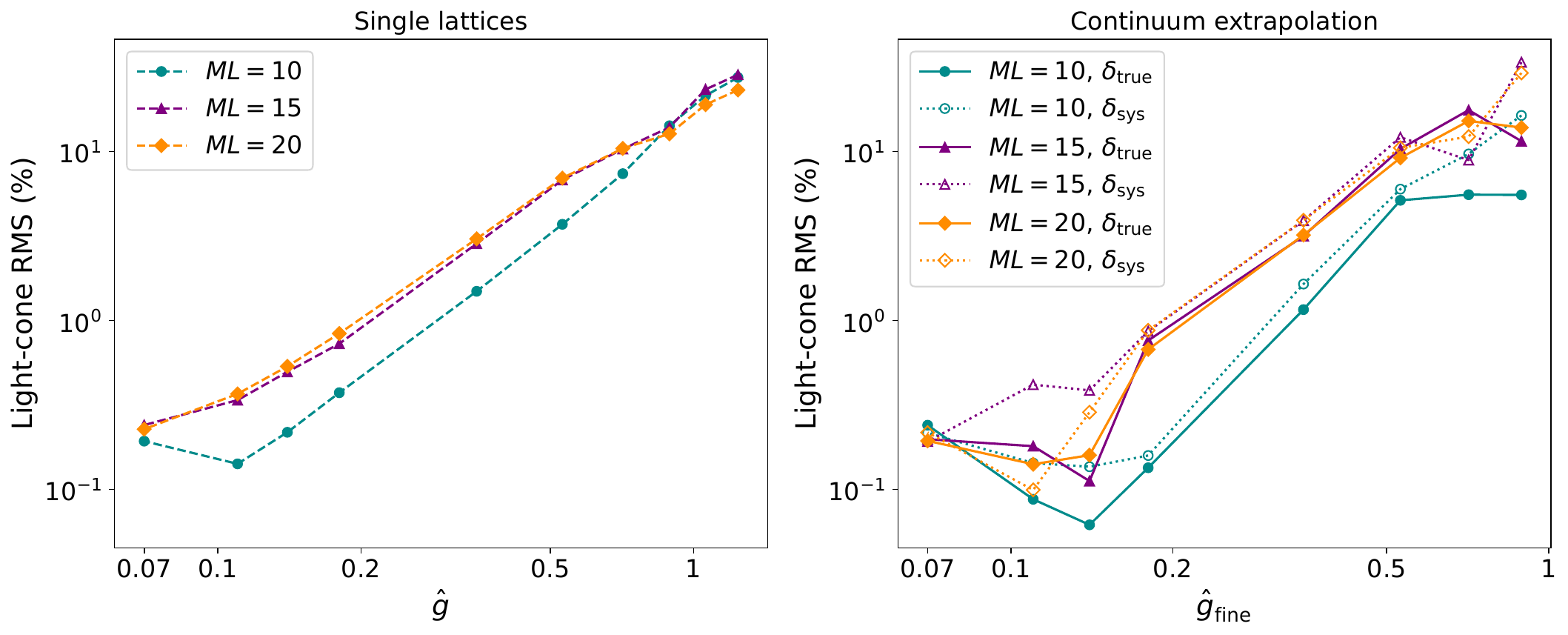}
\caption{Errors of the smeared charge density in the volumes $ML=10$, $15$, and $20$ for the untruncated theory at $\xi_{\rm c}=1$ and $d\hat t=0.2$, against the coupling $\hat g$. Each volume is smeared on its own grid up to its own end time $\tau_{\rm cut}$ (Appendix~\ref{sec:smearing_impl}), $\tau_{\rm cut}=3.4$, $5.5$, and $7.6$, and scored for $\tau\le\tau_{\rm cut}-3\sigma_\tau$. No uncertainty from the scale setting is shown. Left: light-cone RMS error of each lattice compared alone with the smeared continuum solution. Right: $\delta_{\rm true}$ (filled symbols, solid lines) and $\delta_{\rm sys}$ (open symbols, dotted lines) for the windows of three adjacent lattices, plotted at the coupling $\hat g_{\rm fine}$ of the finest member. All errors are in $\%$ of the static peak $(1-e^{-2\xi_{\rm c}})/2$, and both axes are logarithmic.}
\label{fig:volumes}
\end{figure}

Fig.~\ref{fig:volumes} shows the error of each lattice and of the continuum extrapolation in the three volumes. On the coarsest lattices, the error of a single lattice is nearly independent of the volume. For $\hat g\le0.53$, the error in the volume $ML=10$ is smaller than in the two larger volumes, which agree closely with each other. As shown in Section~\ref{sec:untruncated}, at $\tau=6$ the largest errors are carried by the bosons that are radiated along the light cones, and the shorter time window of the smallest volume excludes the late times at which this error is largest. On the finest lattice, $\hat g=0.07$, the error in the volume $ML=10$ increases relative to the next coarser lattice. This is due to uncertainties from the scale-setting procedure, which limit the accuracy of the calculation. The continuum extrapolations of the three volumes reach similar accuracy in the finest windows, and $\delta_{\rm sys}$ is of the same size as $\delta_{\rm true}$ or larger in most windows of every volume. Therefore, $\delta_{\rm sys}$ is as reliable an estimate of $\delta_{\rm true}$ in all three volumes. The required lattice spacing for a given accuracy depends on the time range that is studied, and a smaller volume reaches a given accuracy on coarser lattices (Table~\ref{tab:accuracy}). The entries of Table~\ref{tab:accuracy} for all three volumes are obtained with the same analysis at each $d\hat t$ and $\Lambda$, with the truncation of each lattice chosen as described in the caption of Table~\ref{tab:accuracy}. Table~\ref{tab:accuracy_windows} lists $\delta_{\rm sys}$ and $\delta_{\rm true}$ of each selected window.

Since each volume is analyzed on its own grid and time window, Fig.~\ref{fig:volumes} does not compare the lattices of different volumes directly. At fixed $\hat g$, the lattices of the three volumes have the same scale, so inside the light cones their results should agree until the light cones reach the ends of the smallest chain. To test this, every lattice of each volume is smeared onto the grid and time window of the volume $ML=10$, and Table~\ref{tab:volume_compare} gives the light-cone RMS of the differences between the volumes. On the fine lattices, two lattices that store their states at the same interval agree at the level of $10^{-3}\%$ of the static peak, and lattices with different storage intervals differ by a few tenths of a percent. This is the time-sampling effect of Appendix~\ref{sec:smearing_impl}, which depends on the storage interval of each lattice. On the finest lattices it is comparable to the error of the lattice result, while on the coarse lattices all differences are much smaller than the error. Therefore, on the common time window, the lattices of the three volumes agree up to the effect of the storage interval.

\begin{table}
\centering
\begin{tabular}{c|ccc|cc|c}
\hline\hline
 & \multicolumn{3}{c|}{Storage interval in $\tau$} & \multicolumn{2}{c|}{Difference ($\%$)} & Error ($\%$) \\
$\hat g$ & $ML=10$ & $ML=15$ & $ML=20$ & $15-10$ & $20-10$ & $ML=10$ \\
\hline
$1.24$ & 0.14 & 0.14 & 0.28 & 0.094 & 0.15 & 27 \\
$1.06$ & 0.12 & 0.24 & 0.24 & 0.078 & 0.075 & 21 \\
$0.89$ & 0.10 & 0.20 & 0.20 & 0.13 & 0.12 & 14 \\
$0.71$ & 0.16 & 0.16 & 0.32 & 0.040 & 0.16 & 7.4 \\
$0.53$ & 0.12 & 0.24 & 0.24 & 0.13 & 0.13 & 3.7 \\
$0.35$ & 0.16 & 0.16 & 0.32 & 0.0035 & 0.23 & 1.5 \\
$0.18$ & 0.16 & 0.16 & 0.32 & 0.00059 & 0.26 & 0.37 \\
$0.14$ & 0.13 & 0.25 & 0.25 & 0.16 & 0.16 & 0.22 \\
$0.11$ & 0.10 & 0.20 & 0.20 & 0.099 & 0.099 & 0.14 \\
$0.07$ & 0.13 & 0.25 & 0.25 & 0.16 & 0.16 & 0.19 \\
\hline\hline
\end{tabular}
\caption{Comparison of the three volumes at fixed coupling $\hat g$ for the untruncated theory at $\xi_{\rm c}=1$ and $d\hat t=0.2$. Every lattice is smeared with the time window $\tau_{\rm cut}=3.4$ of the volume $ML=10$ and scored on its grid, $\tau\le1.8$. The storage interval is the time between stored states in units of $1/M$. The differences are the light-cone RMS of $\bar\rho(ML=15)-\bar\rho(ML=10)$ and $\bar\rho(ML=20)-\bar\rho(ML=10)$, and the last column is the light-cone RMS error of the lattice of the volume $ML=10$ against the smeared continuum solution on the same grid, all in $\%$ of the static peak $(1-e^{-2\xi_{\rm c}})/2$.}
\label{tab:volume_compare}
\end{table}

\begin{table}
\centering
\begin{tabular}{cc|cccc|cc}
\hline\hline
$ML$ & Target & $\hat g$ & $N$ & $d\hat t$ & $\Lambda$ & $\delta_{\rm sys}$ ($\%$) & $\delta_{\rm true}$ ($\%$) \\
\hline
$10$ & $0.1\%$ & (0.18, 0.35, 0.53) & (98, 50, 32) & 0.8 & 3 & 0.14 & 0.19 \\
$10$ & $1\%$ & (0.35, 0.53, 0.71) & (48, 30, 22) & 1.6 & 2 & 0.59 & 0.37 \\
$10$ & $10\%$ & (0.71, 0.89, 1.06) & (24, 18, 16) & 0.8 & 1 & 7.1 & 2.2 \\
\hline
$15$ & $0.1\%$ & -- & -- & -- & -- & -- & -- \\
$15$ & $1\%$ & (0.18, 0.35, 0.53) & (140, 70, 46) & 1.6 & 3 & 0.49 & 0.60 \\
$15$ & $10\%$ & (0.35, 0.53, 0.71) & (70, 46, 34) & 1.6 & 2 & 2.4 & 2.0 \\
\hline
$20$ & $0.1\%$ & (0.11, 0.14, 0.18) & (322, 252, 196) & 0.4 & 3 & 0.12 & 0.12 \\
$20$ & $1\%$ & (0.18, 0.35, 0.53) & (186, 94, 62) & 1.6 & 3 & 0.58 & 0.57 \\
$20$ & $10\%$ & (0.35, 0.53, 0.71) & (94, 62, 44) & 1.6 & 2 & 2.6 & 2.1 \\
\hline\hline
\end{tabular}
\caption{Estimated systematic uncertainty $\delta_{\rm sys}$ and true error $\delta_{\rm true}$ of the windows selected in Table~\ref{tab:accuracy}, at $\xi_{\rm c}=1$. The columns $\hat g$ and $N$ give the couplings and numbers of sites of the three lattices of each window, and $\Lambda$ is the largest truncation in the window. Both errors are the light-cone RMS of Eq.~\eqref{eq:rms_norm} in $\%$ of the static peak $(1-e^{-2\xi_{\rm c}})/2$, and the uncertainty from the scale setting is not included. In the volume $ML=15$, no window reaches $0.1\%$.}
\label{tab:accuracy_windows}
\end{table}

\section{Additional Observables}
\label{sec:observables}

This appendix shows how the accuracy of the procedure depends on the observable. The procedure of Section~\ref{sec:method} is applied to eight observables in addition to the charge density, with lattice operators that are improved with the method of Appendix~\ref{sec:artifacts}. For the axial current and the chiral condensate, the continuum extrapolation is accurate and $\delta_{\rm sys}$ is a reliable estimate of its error, as for the charge density. For the other observables, the extrapolated error is also small, but $\delta_{\rm sys}$ differs from $\delta_{\rm true}$ by up to a factor of a few in either direction.

\subsection{Improved Operators}
\label{sec:obs_operators}
The operators are analyzed with the decomposition of Eq.~\eqref{eq:smooth_stag}, the power counting, and the criterion of Appendix~\ref{sec:artifacts}. Two of the operators below contain commutators with $\hat{H}$. In lattice units, $i[\hat{H},A]=a_t\,\partial_tA$, and since the smooth and staggered parts also vary on the scale $1/M$ in time, a commutator with $\hat{H}$ is suppressed by one power of $Ma_t$. The hopping operator on link $n$ is $h_n=\frac{1}{2}(X_nX_{n+1}+Y_nY_{n+1})$, and the axial current on link $n$ is $J_n=\frac{1}{4}(X_nY_{n+1}-Y_nX_{n+1})$.

\paragraph*{Electric field.}
The field on the links follows from the charges through Gauss's law. On the sites with $q_n=0$, inserting Eq.~\eqref{eq:smooth_stag} into $L_n-L_{n-1}=Q_n$ gives $L^{\rm sm}_n-L^{\rm sm}_{n-1}=Q^{\rm sm}_n$ and $L^{\rm st}_n+L^{\rm st}_{n-1}=Q^{\rm st}_n$. Adding the second relation on sites $n$ and $n+1$ gives
\begin{equation}
L^{\rm st}_n = \frac{1}{4}\left(Q^{\rm st}_n+Q^{\rm st}_{n+1}\right)\left[1+\mathcal{O}((M a_x)^2)\right] \,,
\label{eq:alt_sum}
\end{equation}
which is $L^{\rm st}_n=\frac{1}{4}+\frac{1}{4}(\Sigma^{\rm sm}_n+\Sigma^{\rm sm}_{n+1})$ at leading order. Therefore, the staggered part of the field contains the chiral condensate. The electric field on link $n$ is ${E}_n=\hat g L_n$. The relation $L^{\rm sm}_n-L^{\rm sm}_{n-1}=Q^{\rm sm}_n$ is centered on site $n$, so the smooth part of ${E}_n$ has no $\mathcal{O}(M a_x)$ correction. However, by Eq.~\eqref{eq:alt_sum}, its staggered part contains $\Sigma^{\rm sm}_n$, which is smaller than $L^{\rm sm}_n$ by only one power of $Ma_x$. The improved electric field is defined as the field that is sourced by the improved charge density,
\begin{equation}
{E}^{\rm imp}_n = \hat g\left(\ell^{\rm bg}_n+\sum_{n'=1}^{n}\rho_{n'}\right) = \hat g\left[L_n+\frac{1}{4}\left(Q_{n+1}-Q_n\right)-\frac{1}{4}Q_1\right] \,.
\label{eq:E_imp}
\end{equation}
With this definition, Gauss's law holds exactly between ${E}^{\rm imp}_n$ and $\rho_n$, and the background field is not modified. The staggered part of $Q_{n+1}-Q_n$ cancels the staggered part of $L_n$ in Eq.~\eqref{eq:alt_sum} and leaves its second difference, and the smooth part of $Q_{n+1}-Q_n$ is $\mathcal{O}((M a_x)^2)$ relative to $L^{\rm sm}_n$. The last term of Eq.~\eqref{eq:E_imp} is the charge on the first site. It is the same on every link and is not changed by the static charges until the light cone reaches the boundary, so it is removed by the subtraction of the charge-free evolution.

\paragraph*{Quadratic operators.}
The electric energy density, the energy density, and the pressure contain the square of the field on the links. With the field at the sites, $\tilde{L}_n$ of Appendix~\ref{sec:artifacts_static}, the staggered parts of the two adjacent links cancel by Eq.~\eqref{eq:alt_sum}, so $\tilde{L}_n$ has no staggered part up to $\mathcal{O}((M a_x)^2)$. For $q_n=q_{n+1}=0$, the field on link $n$ is $L_n=\tilde{L}_n+\frac{1}{2}Q_n=\tilde{L}_{n+1}-\frac{1}{2}Q_{n+1}$. Squaring both forms, using Eq.~\eqref{eq:Q2}, and averaging gives
\begin{equation}
L_n^2 = \frac{1}{2}\left(\tilde{L}_n^2+\tilde{L}_{n+1}^2\right) + \frac{1}{2}\left(\tilde{L}_nQ_n-\tilde{L}_{n+1}Q_{n+1}\right) + \frac{1}{8} + \frac{1}{8}\left(\Sigma_n+\Sigma_{n+1}\right) \,.
\label{eq:E2_split}
\end{equation}
The last term is the square of the staggered part of $L_n$, which is smooth. It is an $\mathcal{O}(M a_x)$ correction to the smooth part, since $L^{\rm sm}_n$ is of order one and $\Sigma^{\rm sm}_n$ is $\mathcal{O}(M a_x)$. The constant is removed by the subtraction of the charge-free evolution. The smooth part of the second term is a difference between neighboring sites, which is $\mathcal{O}((M a_x)^2)$ relative to the first term, and its staggered part is $L^{\rm sm}_nQ^{\rm st}_n$ at leading order, which is of the same order as the first term.

The energy density and the pressure are defined on the sites, with the hopping and electric terms of each link divided equally between its two sites,
\begin{align}
& {T}^{00}_n = \hat m_{\rm lat}\Sigma_n + \frac{1}{4}\left(h_{n-1}+h_n\right) + \frac{\hat g^2}{4}\left(L_{n-1}^2+L_n^2\right) \nonumber \\
& {T}^{11}_n = \frac{1}{4}\left(h_{n-1}+h_n\right) - \frac{\hat g^2}{4}\left(L_{n-1}^2+L_n^2\right) \,,
\label{eq:T00_T11}
\end{align}
so that $\sum_n{T}^{00}_n=\hat{H}$. With $L_n-L_{n-1}=Q_n+q_n$ and Eq.~\eqref{eq:Q2}, the electric part of both is
\begin{equation}
\frac{\hat g^2}{4}\left(L_{n-1}^2+L_n^2\right) = \frac{\hat g^2}{2}\tilde{L}_n^2 + \frac{\hat g^2}{16} + \frac{\hat g^2}{8}\Sigma_n + \frac{\hat g^2}{4}q_nQ_n + \frac{\hat g^2}{8}q_n^2 \,.
\label{eq:T00_electric}
\end{equation}
The first term is the electric energy density at site $n$. The last two terms are present only on the sites that carry a static charge, and they are discussed below. In ${T}^{00}_n$, the term proportional to $\Sigma_n$ is canceled exactly by the mass term with $\hat m_{\rm lat}=-\hat g^2/8$, which is the local form of the mass shift of Appendix~\ref{sec:artifacts_static}. Therefore, ${T}^{00}_n$ requires no improvement. The pressure contains no mass term, and the term proportional to $\Sigma_n$ enters with the opposite sign and is not canceled. The improved electric energy density and the improved pressure are therefore
\begin{align}
& \left({E}^2\right)^{\rm imp}_n = \hat g^2L_n^2 - \frac{\hat g^2}{8}\left(\Sigma_n+\Sigma_{n+1}\right) \nonumber \\
& {T}^{11,{\rm imp}}_n = {T}^{11}_n + \frac{\hat g^2}{8}\left[\frac{1}{2}\Sigma_n+\frac{1}{4}\left(\Sigma_{n-1}+\Sigma_{n+1}\right)\right] \,.
\label{eq:E2_T11_imp}
\end{align}
The second line holds for $2\le n\le N-1$, and on the two end sites the correction is $\frac{\hat g^2}{32}(\Sigma_1+\Sigma_2)$ and $\frac{\hat g^2}{32}(\Sigma_{N-1}+\Sigma_N)$. In the second line, the kernel $[\frac{1}{4},\frac{1}{2},\frac{1}{4}]$ leaves the smooth part of $\Sigma_n$ unchanged up to $\mathcal{O}((M a_x)^2)$ and removes its staggered part, so the correction adds no staggered part.

\paragraph*{Hopping energy density.}
The hopping energy density is ${T}^{\rm hop}_n=\frac{1}{4}(h_{n-1}+h_n)$, the hopping part of ${T}^{00}_n$ and ${T}^{11}_n$. A translation by one site at fixed $s$ maps $h_n$ onto $h_{n+1}$ and $\Sigma_n$ onto $-\Sigma_{n+1}$, and, as noted in Section~\ref{sec:model_hamiltonian}, it maps the Hamiltonian onto itself up to a shift of the $\theta$ angle~\cite{Dempsey:2022nys}. Therefore, the smooth part of $h_n$ contains no term proportional to $\Sigma^{\rm sm}_n$, and the hopping parts of ${T}^{00}_n$ and ${T}^{11}_n$ require no improvement. The staggered part $h^{\rm st}_n$ of the hopping operator is the lattice form of the pseudoscalar density, which is related to the chiral condensate by a chiral rotation. Therefore, it is $\mathcal{O}(M a_x)$, as is $\Sigma^{\rm sm}_n$, and it is odd under charge conjugation. In ${T}^{\rm hop}_n$, it appears as the difference $\frac{1}{4}(h^{\rm st}_n-h^{\rm st}_{n-1})$ between neighboring links, which is $\mathcal{O}((M a_x)^2)$. This is the same order as the smooth part of ${T}^{\rm hop}_n$ after the subtraction of the charge-free evolution, and the same staggered part is present in ${T}^{00}_n$ and ${T}^{11,{\rm imp}}_n$.

\paragraph*{Axial current and chiral condensate.}
The axial current satisfies the continuity equation
\begin{equation}
i\left[\hat{H},Q_n\right] = J_{n-1}-J_n \,.
\label{eq:j1_lat}
\end{equation}
The right-hand side is the difference of the two links adjacent to site $n$, so the smooth part of Eq.~\eqref{eq:j1_lat} is the continuity equation of $Q^{\rm sm}_n$ and $J^{\rm sm}_n$ with no $\mathcal{O}(M a_x)$ correction. By Eq.~\eqref{eq:Sigma_lat}, the smooth and staggered parts of the charge and the condensate are related by
\begin{equation}
Q^{\rm st}_n = \Sigma^{\rm sm}_n + \frac{1}{2} \,, \qquad \Sigma^{\rm st}_n = Q^{\rm sm}_n \,.
\label{eq:Q_Sigma_parts}
\end{equation}
The staggered part of Eq.~\eqref{eq:j1_lat} then gives $J^{\rm st}_n=-\frac{1}{2}\,i[\hat{H},\Sigma^{\rm sm}_n]$ at leading order, which is smaller than $J^{\rm sm}_n$ by one power of $M a_x$. The chiral condensate $\Sigma_n$ is a site operator whose smooth part has no $\mathcal{O}(M a_x)$ correction. Its staggered part is the charge density $Q^{\rm sm}_n$, which is of the same order as the smooth part, and it is suppressed by the average over $s$ and by the smearing.

\paragraph*{Momentum density.}
The energy on link $n$ is $\frac{1}{2}h_n+\frac{\hat g^2}{2}L_n^2$, and it satisfies
\begin{equation}
i\left[\hat{H},\frac{1}{2}h_n+\frac{\hat g^2}{2}L_n^2\right] = \frac{i}{4}\left[h_{n-1},h_n\right] - \frac{i}{4}\left[h_n,h_{n+1}\right] + 2\,\hat m_{\rm lat}\,s\,(-1)^n\,J_n \,.
\label{eq:T01}
\end{equation}
The last term is the exchange of energy with the mass term on the two adjacent sites. Therefore, $\frac{i}{4}[h_{n-1},h_n]$ is the current of energy through site $n$. The momentum density is defined as its average over three sites,
\begin{equation}
{T}^{01}_n = \frac{i}{12}\sum_{n'=n-1}^{n+1}\left[h_{n'-1},h_{n'}\right] \,,
\label{eq:T01_def}
\end{equation}
for $3\le n\le N-2$, and the two sites at each end of the chain are not used. The operator is symmetric about site $n$, and the translation by one site maps $[h_{n-1},h_n]$ onto $[h_n,h_{n+1}]$, so the smooth part of ${T}^{01}_n$ has no $\mathcal{O}(M a_x)$ correction. The staggered part of Eq.~\eqref{eq:T01} gives $\frac{i}{4}[h_{n-1},h_n]$ a staggered part $\frac{1}{4}\,i[\hat{H},h^{\rm st}_n]$ at leading order. The equal weights of Eq.~\eqref{eq:T01_def} reduce an alternating function by a factor of three, so the staggered part of ${T}^{01}_n$ is $-\frac{1}{12}\,i[\hat{H},h^{\rm st}_n]$. This is $\mathcal{O}(M^2 a_x a_t)$ and of the same order as the smooth part.

\paragraph*{Average over the staggering sign.}
Table~\ref{tab:artifacts} summarizes these results. In Eq.~\eqref{eq:spin_flip}, $\eta_A=-1$ for $\rho_n$, ${E}^{\rm imp}_n$, and $J_n$, and $\eta_A=+1$ for the other six observables. Every staggered part in Table~\ref{tab:artifacts} has the parity opposite to $\eta_A$. For example, the staggered part of $\Sigma_n$ is the charge density, and $h^{\rm st}_n$ is odd under charge conjugation. Therefore, all of them are removed by the average over $s$ at leading order.

\paragraph*{Artifacts at the static charges.}
On the sites that carry a static charge, the term $\frac{\hat g^2}{4}q_nQ_n$ of Eq.~\eqref{eq:T00_electric} is a staggered part of ${T}^{00}_n$ and ${T}^{11}_n$, and the staggered part of $({E}^2)^{\rm imp}_n$ in Table~\ref{tab:artifacts} changes by a factor of order one between the two sides of a static charge. These staggered parts are not smooth, so the smearing reduces them only by one power of $Ma_x$. The average over $s$ removes their part that depends on $s$. The term $\frac{\hat g^2}{8}q_n^2$ of Eq.~\eqref{eq:T00_electric} is independent of $s$ and of the state. Together with the first term, it gives the energy of the background field, $\frac{\hat g^2}{2}(\ell^{\rm bg}_n)^2$ on link $n$. For a static charge that is distributed over sites $n$ and $n+1$, the string covers the fraction $|\ell^{\rm bg}_n|$ of link $n$, whereas the energy on this link is proportional to $(\ell^{\rm bg}_n)^2$. The difference is $\frac{\hat g^2}{2}w(1-w)$ on one link at each static charge, which is of the same order as the smooth part of $({E}^2)^{\rm imp}_n$, ${T}^{00}_n$, and ${T}^{11,{\rm imp}}_n$. The smearing reduces it by one power of $Ma_x$, and the average over $s$ does not remove it. Therefore, these three observables have an $\mathcal{O}(M a_x)$ artifact at the positions of the static charges, whose size depends on $w$.

\begin{table}
\centering
\label{tab:artifacts}
\begin{tabular}{llllll}
\hline\hline
Observable & On & $\mathcal{O}(M a_x)$ smooth term & Removed by & Staggered part & Relative order \\
\hline
$\rho_n$ & sites & none & & $-\frac{1}{4}\times$ second difference of $Q^{\rm st}_n$ & $(M a_x)^2$ \\
${E}^{\rm imp}_n$ & links & none & & $-\frac{1}{4}\times$ second difference of $\hat g L^{\rm st}_n$ & $(M a_x)^3$ \\
$({E}^2)^{\rm imp}_n$ & links & $\frac{\hat g^2}{8}(\Sigma_n+\Sigma_{n+1})$ & Eq.~\eqref{eq:E2_T11_imp} & $\hat g^2L^{\rm sm}_nQ^{\rm st}_n$ & $1$ \\
$\Sigma_n$ & sites & none & & $Q^{\rm sm}_n$ & $1$ \\
${T}^{00}_n$ & sites & $\frac{\hat g^2}{8}\Sigma_n$ & mass term, $\hat m_{\rm lat}=-\hat g^2/8$ & $\frac{1}{4}(h^{\rm st}_n-h^{\rm st}_{n-1})$ & $1$ \\
${T}^{01}_n$ & sites & none & & $-\frac{1}{12}\,i[\hat{H},h^{\rm st}_n]$ & $1$ \\
${T}^{11,{\rm imp}}_n$ & sites & $-\frac{\hat g^2}{8}\Sigma_n$ & Eq.~\eqref{eq:E2_T11_imp} & $\frac{1}{4}(h^{\rm st}_n-h^{\rm st}_{n-1})$ & $1$ \\
${T}^{\rm hop}_n$ & sites & none & & $\frac{1}{4}(h^{\rm st}_n-h^{\rm st}_{n-1})$ & $1$ \\
$J_n$ & links & none & & $-\frac{1}{2}\,i[\hat{H},\Sigma^{\rm sm}_n]$ & $M a_t$ \\
\hline\hline
\end{tabular}
\caption{Lattice artifacts of the observables for a single staggering sign $s$, on the sites and links that carry no static charge. The second column gives where the operator is defined. The third column gives the $\mathcal{O}(M a_x)$ term in the smooth part of the unimproved operator, and the fourth gives how it is removed. The fifth column gives the leading staggered part of the operator used in this work, and the last column gives its order relative to the smooth part after the subtraction of the charge-free evolution, where $1$ denotes the same order. Every staggered part listed is removed by the average over $s$ at leading order.}
\end{table}

\subsection{Exact Solutions}
\label{sec:obs_exact}
In the massless Schwinger model, every one of these observables is known exactly after the static charges are inserted, since the free boson of Section~\ref{sec:model} couples linearly to the external field~\cite{Coleman:1975pw}, and the charge density, current, and electric field follow from Ref.~\cite{Iso:1988zi}. With the static charges at $\mp\xi_{\rm c}$ as in Eq.~\eqref{eq:continuum_density}, the current and the electric field are
\begin{equation}
j^1(\xi,\tau) = \frac{1}{2}\int_{-\xi_{\rm c}}^{\xi_{\rm c}}d\xi'\,K(\xi-\xi',\tau) \,, \qquad \frac{E(\xi,\tau)}{\sqrt{\pi}M} = \frac{E_{\rm ext}(\xi)}{\sqrt{\pi}M} - \frac{1}{2}\int_{-\xi_{\rm c}}^{\xi_{\rm c}}d\xi'\,F(\xi-\xi',\tau) \,,
\label{eq:j1_E_exact}
\end{equation}
where $K(\zeta,\tau)=\Theta(\tau-|\zeta|)J_0(\sqrt{\tau^2-\zeta^2})$, $F$ is defined in Eq.~\eqref{eq:iso_murayama}, and $E_{\rm ext}/(\sqrt{\pi}M)$ equals $1$ between the charges and $0$ elsewhere. The second term is the induced field $E_{\rm ind}$. The remaining observables are local functions of these fields. After the subtraction of the vacuum, they are
\begin{align}
& \Sigma = \frac{e^{\gamma}M}{2\pi}\left[1-\cos\!\left(\frac{2\sqrt{\pi}E_{\rm ind}}{M}\right)\right] \,, \qquad T^{\rm hop} = \frac{\pi}{2}\left[\rho^2+(j^1)^2\right] \,, \qquad T^{01} = \pi\,\rho\,j^1 \nonumber \\
& T^{00} = T^{\rm hop} + \frac{E^2}{2M^2} \,, \qquad T^{11} = T^{\rm hop} - \frac{E^2}{2M^2} \,,
\label{eq:obs_exact}
\end{align}
where $\gamma$ is the Euler constant and $e^{\gamma}M/(2\pi)$ is the magnitude of the chiral condensate of the massless Schwinger model~\cite{Sachs:1991en,Banuls:2016lkq}. The chiral condensate is a nonlinear function of the induced field, so it tests the lattice results beyond the linear response that determines $\rho$, $j^1$, and $E$. Table~\ref{tab:obs_defs} lists where each observable is defined on the lattice and the units in which it is compared with Eqs.~\eqref{eq:j1_E_exact} and~\eqref{eq:obs_exact}.

\begin{table}
\centering
\label{tab:obs_defs}
\begin{tabular}{lllll}
\hline\hline
Observable & On & Lattice operator & Units & Continuum \\
\hline
$j^1$ & links & $J_n$, Eq.~\eqref{eq:j1_lat} & $M a_t$ & Eq.~\eqref{eq:j1_E_exact} \\
$E$ & links & ${E}^{\rm imp}_n$, Eq.~\eqref{eq:E_imp} & $\hat g$ & Eq.~\eqref{eq:j1_E_exact} \\
$E^2$ & links & $({E}^2)^{\rm imp}_n$, Eq.~\eqref{eq:E2_T11_imp} & $\hat g^2$ & $E^2/(\pi M^2)$ \\
$\Sigma$ & sites & $\Sigma_n$, Eq.~\eqref{eq:Sigma_lat} & $e^\gamma Ma_x/(2\pi)$ & Eq.~\eqref{eq:obs_exact} \\
$T^{00}$ & sites & ${T}^{00}_n$, Eq.~\eqref{eq:T00_T11} & $Ma_x\, Ma_t$ & Eq.~\eqref{eq:obs_exact} \\
$T^{01}$ & sites & ${T}^{01}_n$, Eq.~\eqref{eq:T01_def} & $(M a_t)^2$ & Eq.~\eqref{eq:obs_exact} \\
$T^{11}$ & sites & ${T}^{11,{\rm imp}}_n$, Eq.~\eqref{eq:E2_T11_imp} & $Ma_x\, Ma_t$ & Eq.~\eqref{eq:obs_exact} \\
$T^{\rm hop}$ & sites & ${T}^{\rm hop}_n$ & $Ma_x\, Ma_t$ & Eq.~\eqref{eq:obs_exact} \\
\hline\hline
\end{tabular}
\caption{The observables of this appendix. The second column gives where the lattice operator is defined and the third gives its definition. The fourth column gives the units of the comparison, with the lattice operators in lattice units and $Ma_x$ and $Ma_t$ determined from the dispersion relation in Section~\ref{sec:scale}. The last column gives the continuum expression in units with $M=1$.}
\end{table}

\subsection{Results}
\label{sec:obs_results}
\begin{figure}
\centering
\includegraphics[width=\linewidth]{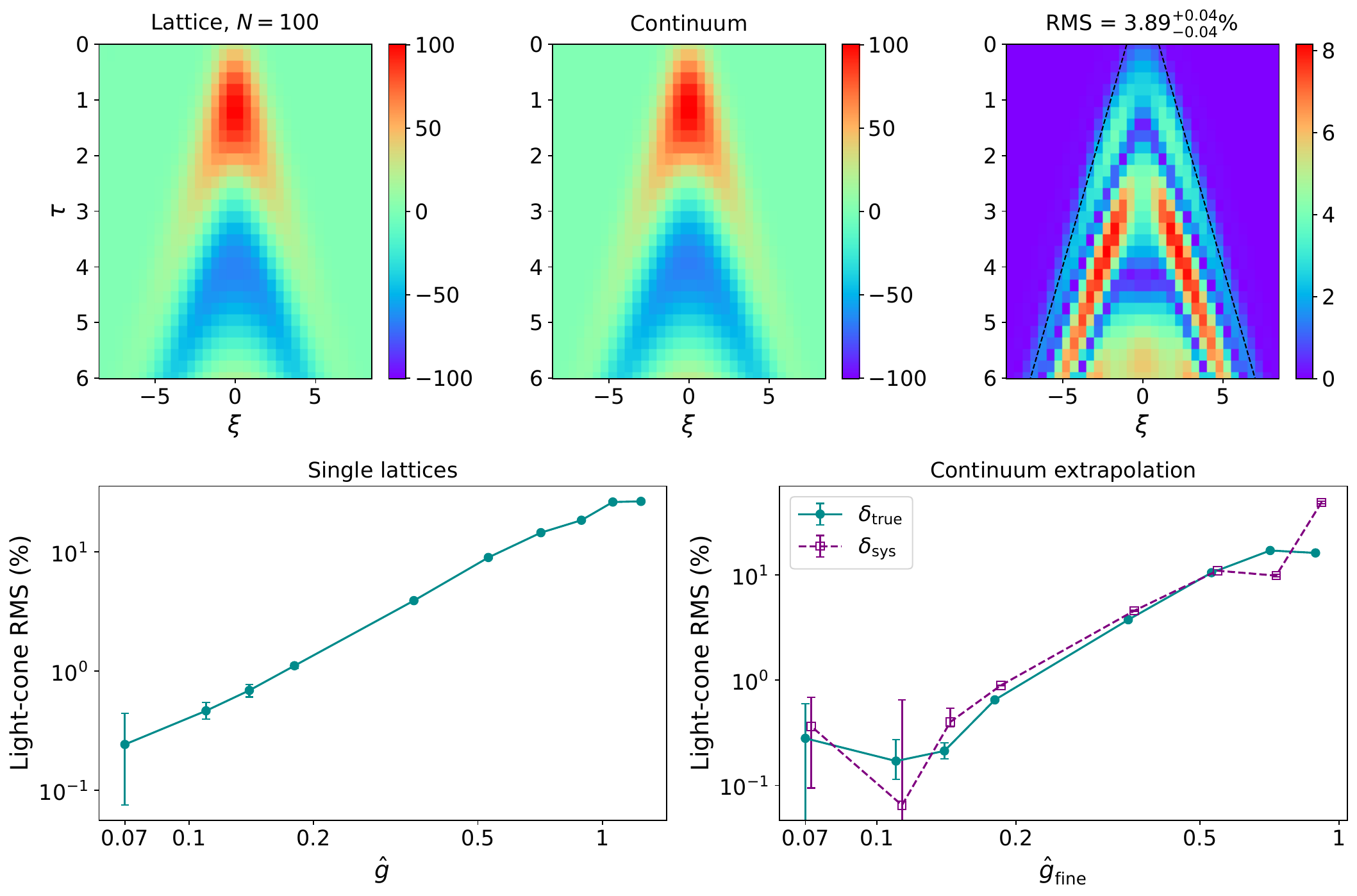}
\caption{$j^1$ at $\xi_{\rm c}=1$ and $d\hat t=0.2$ in the $ML=20$ volume, smeared with $(\sigma_\xi,\sigma_\tau)=(0.5,0.5)$, in $\%$ of its own peak. Top: the $N=100$ lattice, the identically smeared continuum solution, and their absolute difference, with the boundary of the light cones dashed. Bottom left: light-cone RMS error of each lattice alone. Bottom right: $\delta_{\rm true}$ and $\delta_{\rm sys}$ per three-member window. The error axes are logarithmic. The error bars show the uncertainty from the scale setting defined in Appendix~\ref{sec:dt}.}
\label{fig:seg_j1}
\end{figure}

\begin{figure}
\centering
\includegraphics[width=\linewidth]{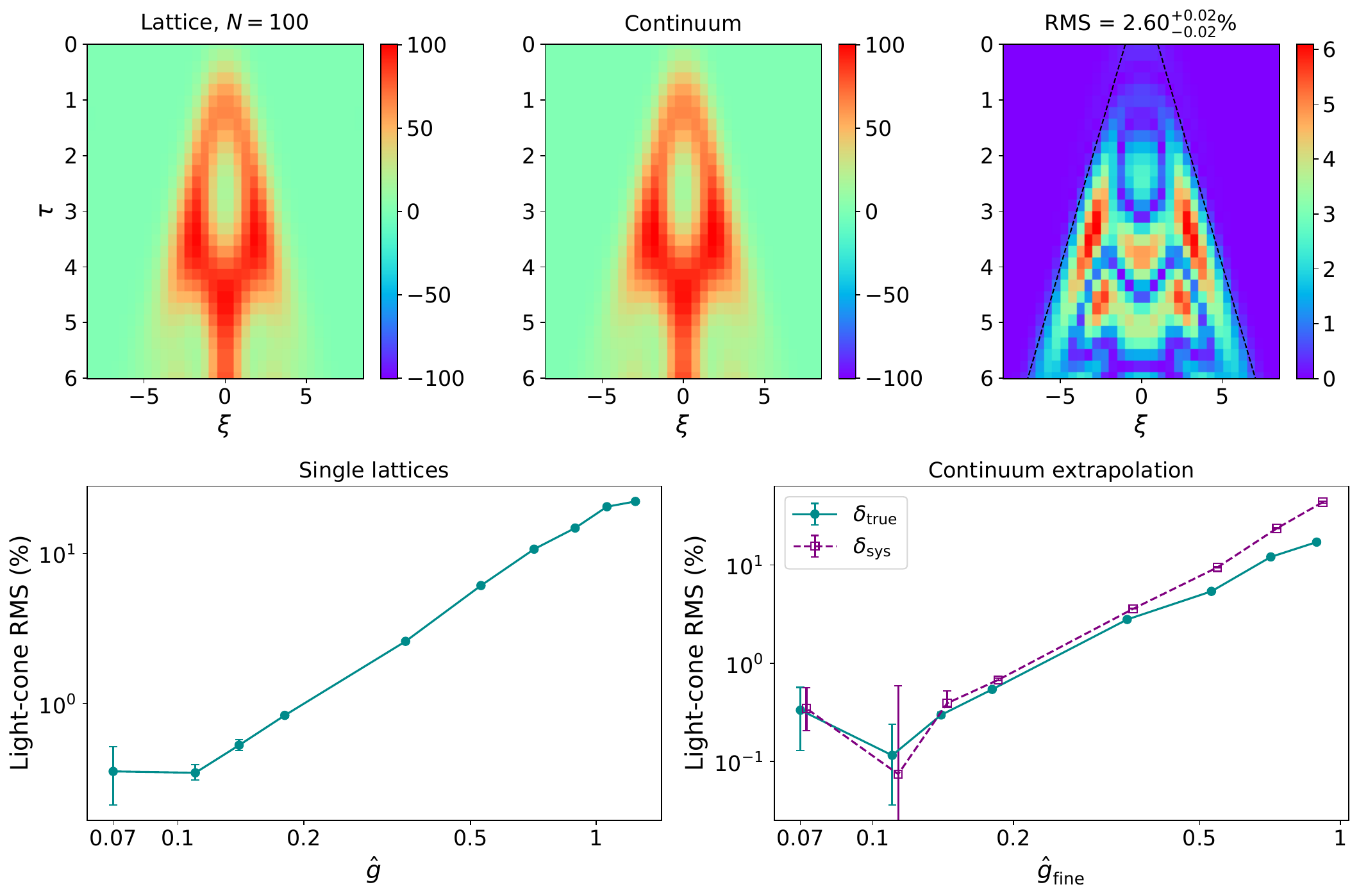}
\caption{The same as Fig.~\ref{fig:seg_j1} for $\Sigma$.}
\label{fig:seg_Sigma}
\end{figure}

\begin{figure}
\centering
\includegraphics[width=\linewidth]{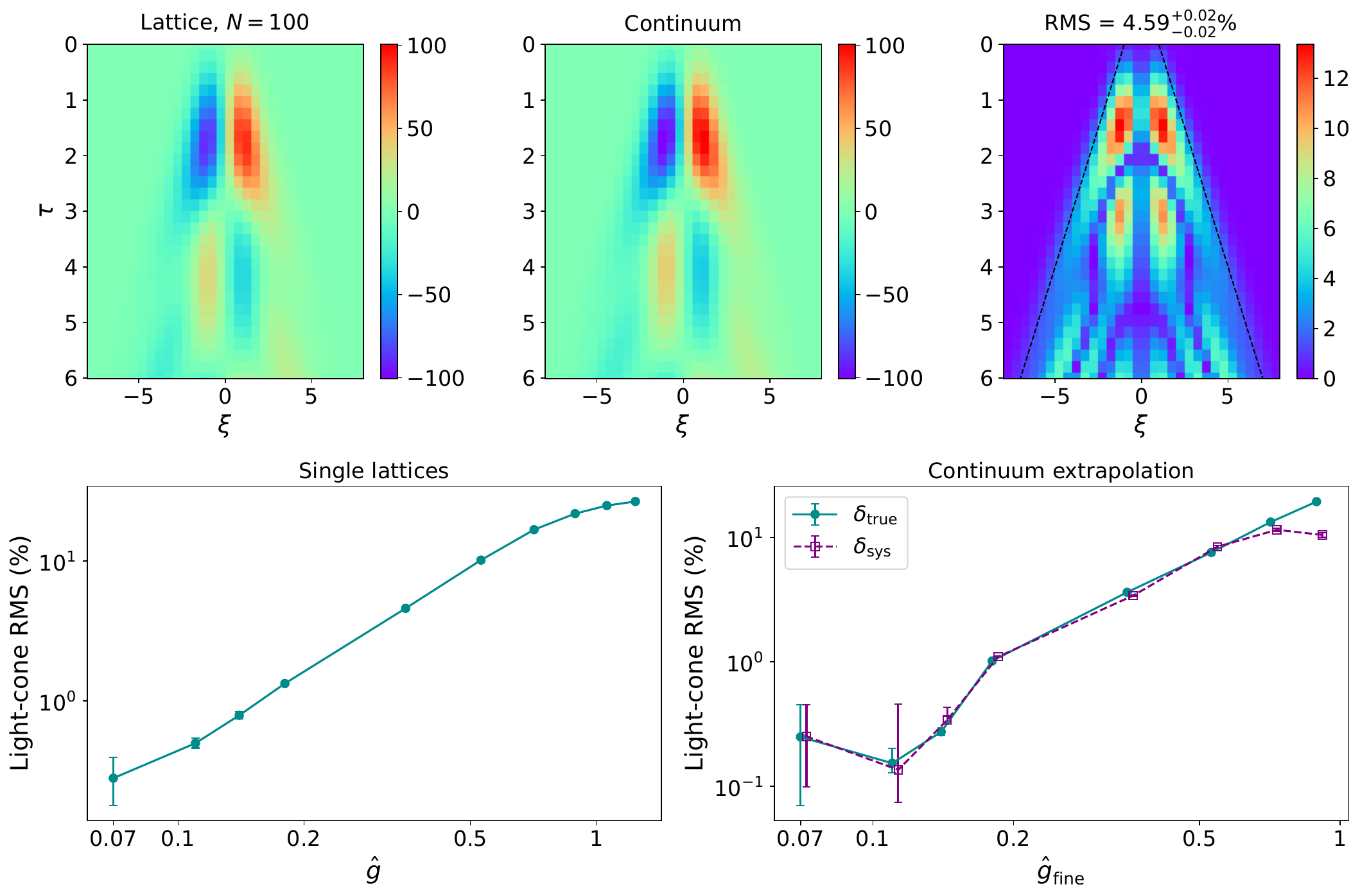}
\caption{The same as Fig.~\ref{fig:seg_j1} for $T^{01}$.}
\label{fig:seg_T01}
\end{figure}

\begin{figure}
\centering
\includegraphics[width=\linewidth]{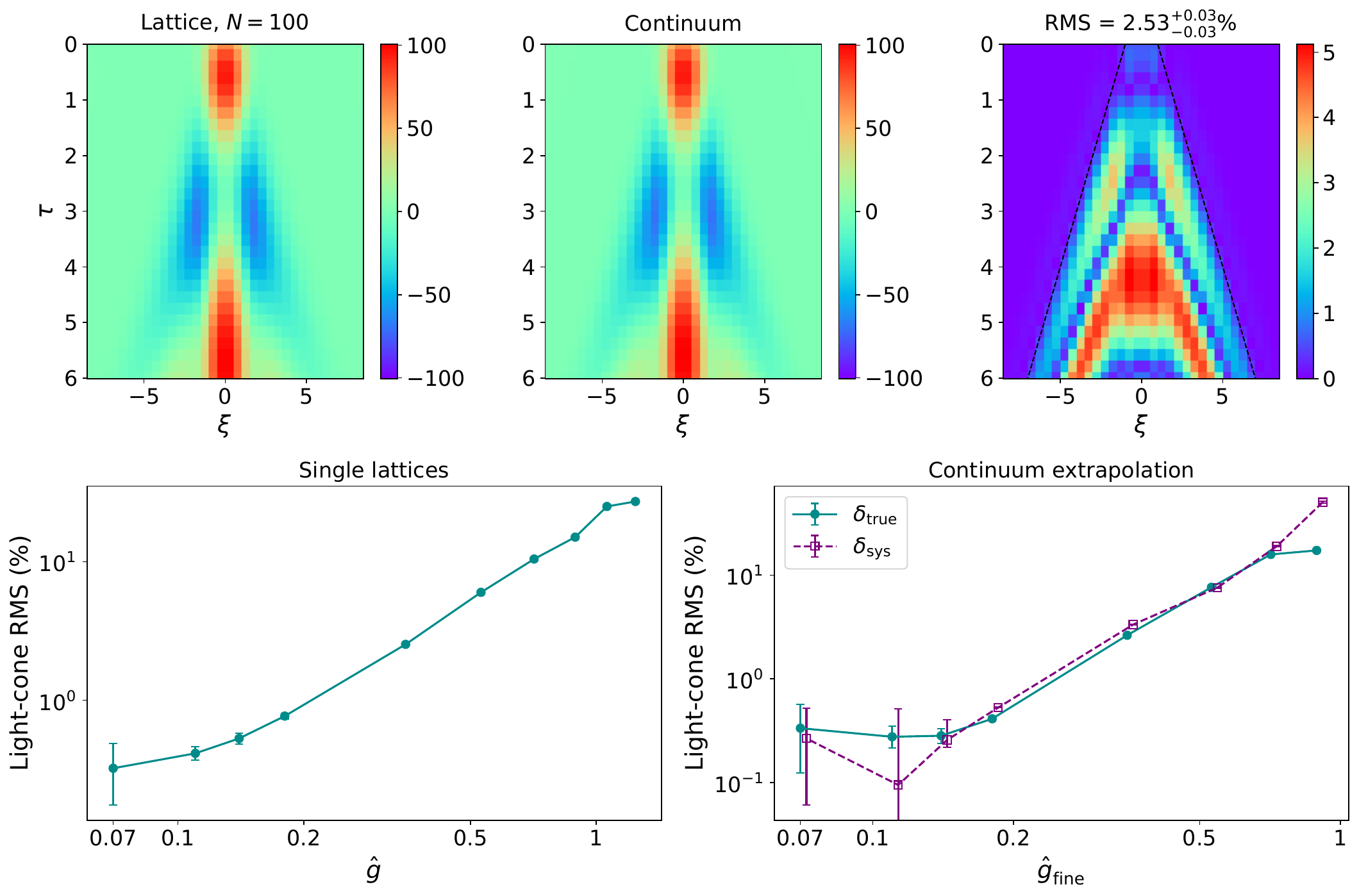}
\caption{The same as Fig.~\ref{fig:seg_j1} for $E$, computed with the improved operator ${E}^{\rm imp}_n$.}
\label{fig:seg_E_imp}
\end{figure}

\begin{figure}
\centering
\includegraphics[width=\linewidth]{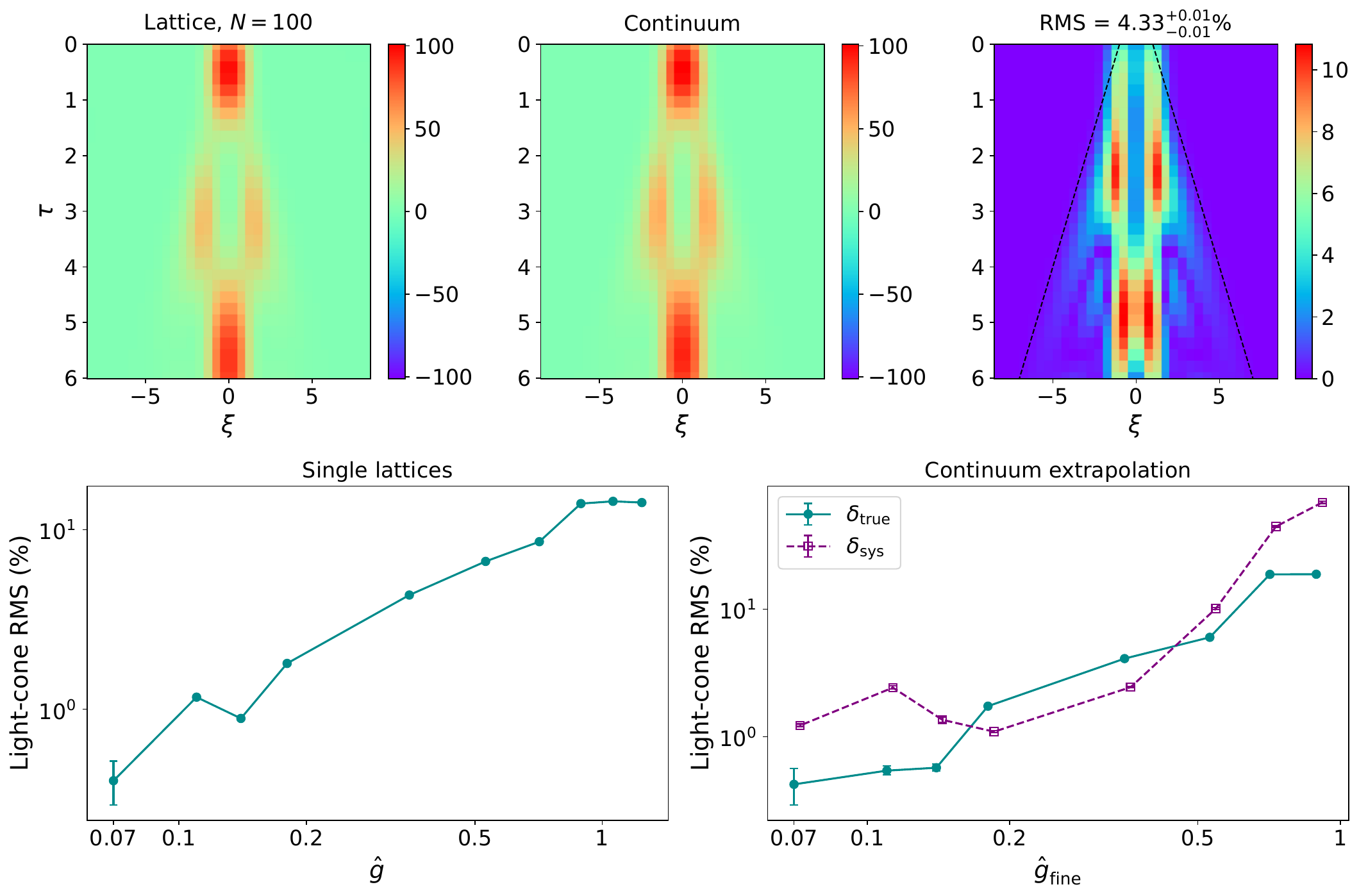}
\caption{The same as Fig.~\ref{fig:seg_j1} for $E^2$, computed with the improved operator $({E}^2)^{\rm imp}_n$.}
\label{fig:seg_E2_imp}
\end{figure}

\begin{figure}
\centering
\includegraphics[width=\linewidth]{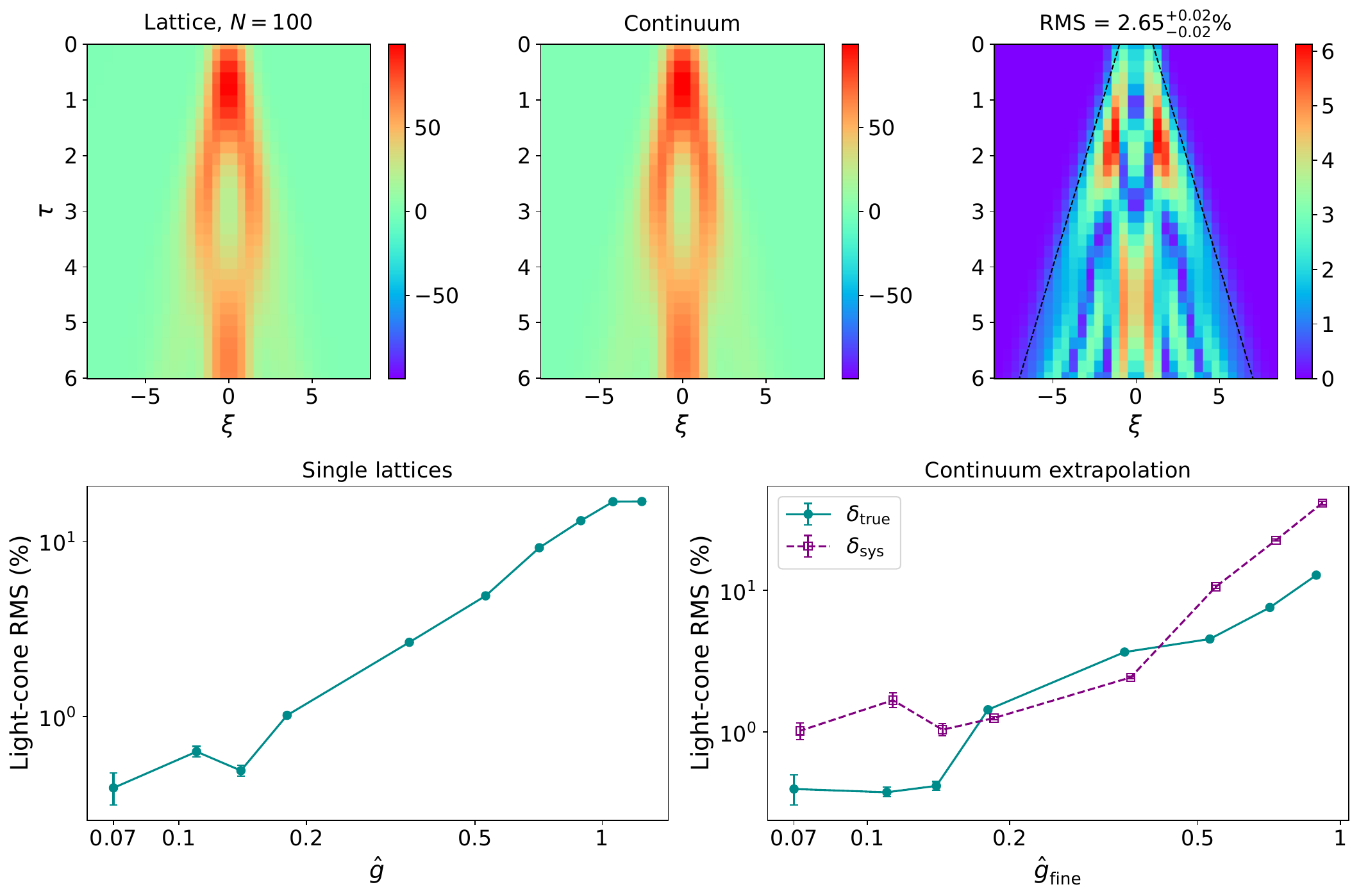}
\caption{The same as Fig.~\ref{fig:seg_j1} for $T^{00}$.}
\label{fig:seg_T00}
\end{figure}

\begin{figure}
\centering
\includegraphics[width=\linewidth]{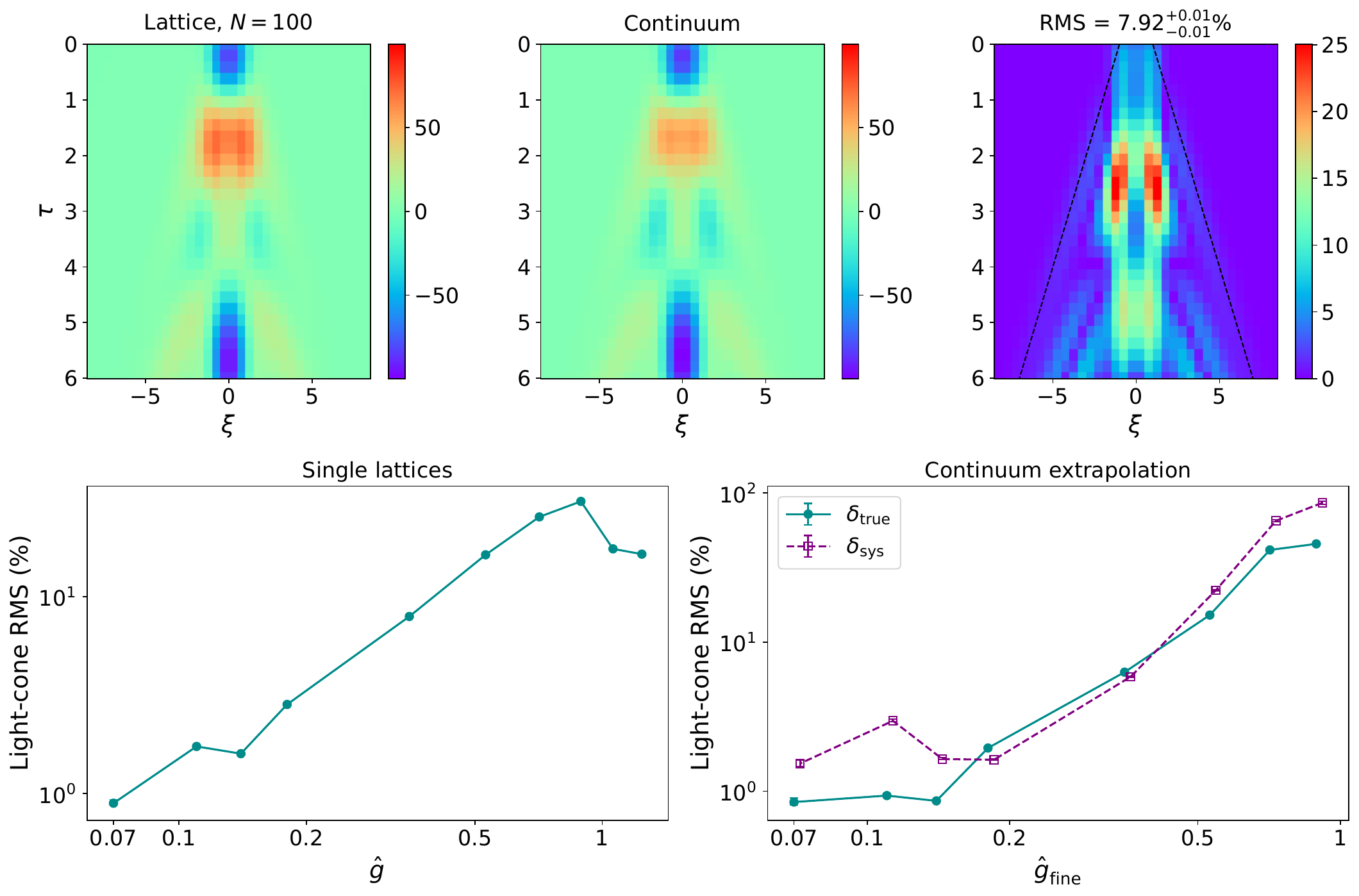}
\caption{The same as Fig.~\ref{fig:seg_j1} for $T^{11}$, computed with the improved operator ${T}^{11,{\rm imp}}_n$.}
\label{fig:seg_T11_imp}
\end{figure}

\begin{figure}
\centering
\includegraphics[width=\linewidth]{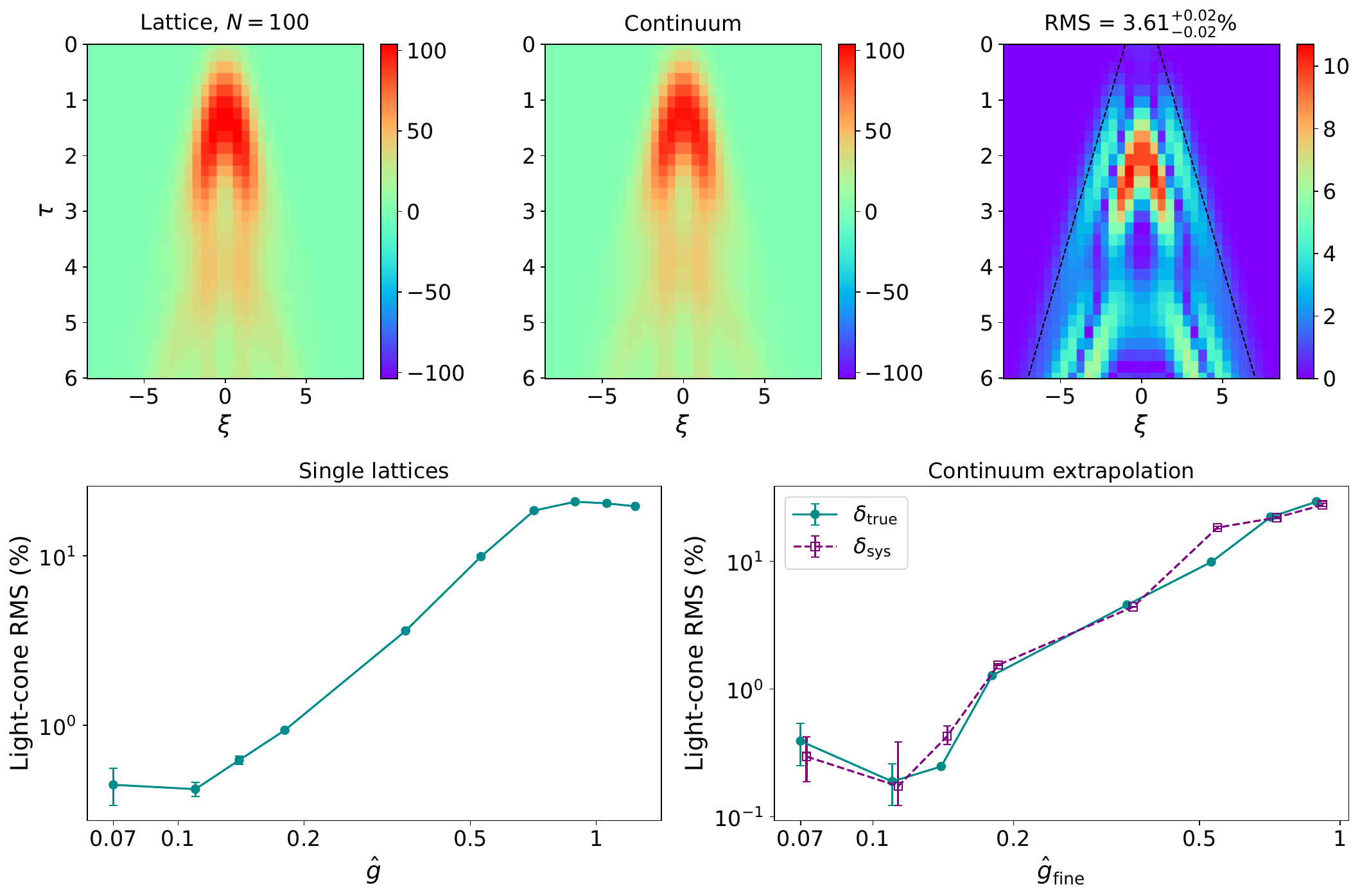}
\caption{The same as Fig.~\ref{fig:seg_j1} for $T^{\rm hop}$.}
\label{fig:seg_hop}
\end{figure}

All results in this appendix are for $\xi_{\rm c}=1$, $d\hat t=0.2$, and the $ML=20$ volume. As for the charge density, every observable is averaged over the two staggering signs, the charge-free evolution is subtracted, the scale of each lattice is the one of Section~\ref{sec:scale}, and the smearing and the scored points of Appendix~\ref{sec:smearing} are applied. The exact solution of each observable is evaluated on the sites or links of the finest lattice on which the observable is defined, and it is used only for the comparison. Since the observables differ in size, each error is given in $\%$ of the peak of its observable, the largest magnitude of the smeared field on the finest lattice. Table~\ref{tab:obs_summary} summarizes the results, and Figs.~\ref{fig:seg_j1}--\ref{fig:seg_hop} show the lattice result on one lattice, the smeared exact solution, and their difference, together with the errors of the single lattices and of the extrapolation in each window.

\begin{table}
\centering
\label{tab:obs_summary}
\begin{tabular}{lccccc}
\hline\hline
Observable & $N=100$ & $N=508$ & $\delta_{\rm true}$ & $\delta_{\rm sys}$ & Covered \\
\hline
$\rho$ & $3.05$ & $0.23$ & $0.19$ & $0.22$ & $6/8$ \\
\hline
$j^1$ & $3.89$ & $0.24$ & $0.28$ & $0.36$ & $6/8$ \\
$T^{01}$ & $4.59$ & $0.28$ & $0.25$ & $0.25$ & $3/8$ \\
\hline
$\Sigma$ & $2.60$ & $0.35$ & $0.33$ & $0.35$ & $7/8$ \\
$T^{\rm hop}$ & $3.61$ & $0.45$ & $0.39$ & $0.30$ & $3/8$ \\
$E$ & $2.53$ & $0.32$ & $0.33$ & $0.27$ & $4/8$ \\
$E^2$ & $4.33$ & $0.40$ & $0.42$ & $1.22$ & $6/8$ \\
$T^{00}$ & $2.65$ & $0.39$ & $0.40$ & $1.02$ & $6/8$ \\
$T^{11}$ & $7.92$ & $0.89$ & $0.85$ & $1.53$ & $6/8$ \\
\hline\hline
\end{tabular}
\caption{Light-cone RMS errors, in $\%$ of the peak of each observable, at $\xi_{\rm c}=1$ and $d\hat t=0.2$ in the $ML=20$ volume, smeared with $(\sigma_\xi,\sigma_\tau)=(0.5,0.5)$. The second and third columns give the error of the $N=100$ ($\hat g=0.35$) and finest ($N=508$, $\hat g=0.07$) lattices alone. The next two columns give $\delta_{\rm true}$ and $\delta_{\rm sys}$ for the finest window, $N=252$, $322$, and $508$. The last column gives the number of the eight windows of three lattices in which $\delta_{\rm sys}\geq\delta_{\rm true}$. The charge density of the main text, in $\%$ of the static peak, is included for comparison. The horizontal rules separate the charge density, the observables whose error decreases steadily with the lattice spacing, and the observables whose error does not.}
\end{table}

The axial current behaves as the charge density (Fig.~\ref{fig:seg_j1}). Its error decreases steadily with the lattice spacing, $\delta_{\rm sys}$ is close to $\delta_{\rm true}$ in the finest window, and it covers $\delta_{\rm true}$ in most windows. For the chiral condensate (Fig.~\ref{fig:seg_Sigma}), $\delta_{\rm sys}$ also agrees with $\delta_{\rm true}$ in the finest window and covers it in most windows, but the error does not decrease from the second-finest to the finest lattice, which is discussed below together with the hopping energy density. The error of the momentum density decreases steadily, and between the $N=100$ and the finest lattices it decreases by the largest factor of all observables (Fig.~\ref{fig:seg_T01}). In the finest window $\delta_{\rm sys}$ agrees with $\delta_{\rm true}$, but it is somewhat smaller than $\delta_{\rm true}$ in most windows.

The electric field, the electric energy density, the energy density, and the pressure contain the external field $E_{\rm ext}$, which is switched on across the whole string at $\tau=0$ and is not screened at early times. For these observables, the error does not decrease regularly with the lattice spacing on the fine lattices, and the irregular part of the error is located between the static charges. For the electric field (Fig.~\ref{fig:seg_E_imp}), the error between the charges decreases more slowly than quadratically with the lattice spacing, while outside the string it continues to decrease. Therefore, the lattices of a window differ by less than their common error, and $\delta_{\rm sys}$ underestimates $\delta_{\rm true}$ in the finest windows. For $E^2$, $T^{00}$, and $T^{11}$ (Figs.~\ref{fig:seg_E2_imp},~\ref{fig:seg_T00}, and~\ref{fig:seg_T11_imp}), one of the fine lattices has a larger error than the next coarser one, with the excess between the charges at early times, and the finest lattice is again the most accurate. This scatter between the lattices makes $\delta_{\rm sys}$ large, so it overestimates $\delta_{\rm true}$. The energy density follows the electric energy density, since its electric part is the largest contribution inside the string. 

The hopping energy density contains no electric field (Fig.~\ref{fig:seg_hop}). On the fine lattices, its error decreases up to the second-finest lattice, and on the finest lattice it does not decrease further. On the finest lattice, the error between the charges at early times increases, while the error outside the string continues to decrease. Since the finest lattice does not follow the dependence on the lattice spacing of the coarser lattices, $\delta_{\rm sys}$ underestimates $\delta_{\rm true}$ in the finest window. An excess of the same kind is present between the charges and at early times for $\Sigma$, and a smaller one for $\rho$, where it is compensated by the decrease of the error outside the string.
When the time smearing is removed and the same points are scored, the behavior of $E$, $E^2$, and $T^{00}$ is unchanged, while for $T^{11}$ the excess of the fine lattice disappears.

\bibliography{papers}

\end{document}